%% file: main.tex
\documentclass[11pt,a4paper]{article}
\pdfoutput=1
\usepackage[T1]{fontenc}
\usepackage{lmodern}
\usepackage[margin=28mm]{geometry}

\NewCommandCopy{\bibbar}{\bar}

\usepackage{amsmath,amssymb}
\AddToHook{env/thebibliography/begin}{\let\bar\bibbar}
\usepackage{array,booktabs,graphicx,microtype,placeins,xcolor,xspace}
\usepackage[nottoc,notlot,notlof]{tocbibind}
\usepackage{hyperref}
\usepackage[numbers,sort&compress]{natbib}
\usepackage{fontawesome5} 

\definecolor{linknavy}{HTML}{1B4F72}
\definecolor{abstractbg}{HTML}{F7F9FB}
\definecolor{rulegray}{HTML}{CBD5E1}

\DeclareUnicodeCharacter{2212}{\ensuremath{-}}
\DeclareUnicodeCharacter{03C4}{\ensuremath{\tau}}

\newcommand{\ATLASllRunII}{ATLAS~$\ell\ell$~Run~2\xspace}
\newcommand{\CMSllRunII}{CMS~$\ell\ell$~Run~2\xspace}
\newcommand{\CMSllRunIII}{CMS~$\ell\ell$~Run~3\xspace}

\newcommand{\ATLASlnuRunII}{ATLAS~$\ell\nu$~Run~2\xspace}
\newcommand{\CMSlnuRunII}{CMS~$\ell\nu$~Run~2\xspace}

\newcommand{\ATLAStautauRunII}{ATLAS~$\tau\tau$~Run~2\xspace}
\newcommand{\CMStaunuRunII}{CMS~$\tau\nu$~Run~2\xspace}

\newcommand{\dysmeftgithub}{\textcolor{black}{\faGithub}~\href{https://github.com/DavidMarzocca/dysmeft}{\texttt{dysmeft}}\xspace}
\newcommand{\dysmeft}{\href{https://github.com/DavidMarzocca/dysmeft}{\texttt{dysmeft}}\xspace}

\hypersetup{colorlinks=true,citecolor=linknavy,urlcolor=linknavy,linkcolor=linknavy,linktocpage=true,
	pdftitle={DYSMEFT: EFT constraints from Drell-Yan tails in the AI era},
	pdfauthor={David Marzocca}}

\begin{document}

\begin{titlepage}
\thispagestyle{empty}
\pagenumbering{Alph}
\vspace*{1.6cm}

{\raggedright\sffamily\bfseries\fontsize{24}{30}\selectfont
DYSMEFT:\\[0.18em]
{\fontsize{18}{24}\selectfont EFT constraints from Drell--Yan tails in the AI era}\par}

\vspace{1.1em}
{\color{linknavy}\hrule height 1.5pt}
\vspace{1.6em}

{\raggedright\large\sffamily\bfseries David Marzocca\par}
\vspace{0.45em}
{\raggedright\small\itshape INFN, Sezione di Trieste, SISSA, Via Bonomea 265, 34136 Trieste, Italy\par}

\vspace{2.8em}

{\noindent\sffamily\bfseries\footnotesize\color{linknavy}\textls[80]{ABSTRACT}\par}
\vspace{0.6em}
{\linespread{1.22}\selectfont\noindent
We present DYSMEFT, a public global likelihood for constraining dimension-six semileptonic SMEFT operators with high-mass Drell--Yan data.
This first release combines seven non-overlapping ATLAS and CMS Run 2 and Run 3 analyses across lepton-flavour-conserving neutral- and charged-current final states with electrons, muons, and taus.
No lepton or quark flavour assumption is imposed.
Thanks to precomputed templates derived using contact interactions in the mass basis, the package reconstructs the full quadratic SMEFT dependence in each bin in either the up- or down-aligned quark basis, using the unitary CKM matrix.
PDF uncertainties are described via the full dependence on the PDF set's Hessian parameters, allowing for joint profiling with experimental systematics.
This setup allows for a fast evaluation of the global likelihood without the need to perform computationally intensive integrations or Monte Carlo simulations.
The package, which includes detailed documentation, is structured primarily for agentic AI usage, but also allows for interactive use.
We illustrate possible applications with a few examples: oblique parameters, flavour-universal and third-generation fits, and a study of the dielectron CMS Run 2 excess.\par}

\vspace{1.8em}

\noindent
{\setlength{\fboxsep}{5.5pt}\setlength{\fboxrule}{0.6pt}%
\fcolorbox{rulegray}{abstractbg}{\,\textcolor{black}{\faGithub}~\href{https://github.com/DavidMarzocca/dysmeft}{\texttt{dysmeft}}\,}}

\vfill
\end{titlepage}

\pagenumbering{arabic}
\setcounter{page}{2}

{\color{rulegray}\hrule height 0.8pt}
\vspace{-0.2em}
\tableofcontents
\vspace{1.4em}
{\color{rulegray}\hrule height 0.8pt}

\newpage
\section{Introduction}
\label{sec:intro}

High-mass Drell--Yan (DY) production at the Large Hadron Collider (LHC), in both neutral-current (NC, $pp \to \ell^+\ell^-$) and charged-current (CC, $pp \to \ell\nu$) channels with $\ell = e, \mu, \tau$, probes short-distance interactions between quarks and leptons in experimentally clean final states with well-controlled Standard Model (SM) predictions.
If new particles lie at a mass scale $\Lambda$ above the partonic centre-of-mass energies $\sqrt{\hat{s}}$ reached in the collision, their virtual effects are parametrised in the Standard Model Effective Field Theory (SMEFT) by local operators suppressed by powers of $\Lambda$, which we write in the dimension-six Warsaw basis~\cite{Buchmuller:1985jz,Grzadkowski:2010es} (see Refs.~\cite{Brivio:2017vri,Isidori:2023pyp} for reviews).
Well above the electroweak gauge-boson masses, SM production proceeds through $s$-channel photon, $Z$, or $W$ exchange whose propagator falls as $1/\hat{s}$, whereas a dimension-six four-fermion contact interaction carries a coupling proportional to $1/\Lambda^2$ in place of the propagator.
Relative to the SM differential cross section, the interference between SM and dimension-six amplitudes therefore grows quadratically with the partonic energy ($\propto \hat{s}/\Lambda^2$), while the squared dimension-six contribution grows quartically ($\propto \hat{s}^2/\Lambda^4$).
Because this energy growth concentrates sensitivity in the high invariant-mass and transverse-mass tails, LHC DY measurements place bounds on semileptonic operators that complement electroweak precision tests and low-energy flavour observables~\cite{Cirigliano:2012ab,deBlas:2013qqa,Farina:2016rws,Greljo:2017vvb,Alioli:2017nzr,Greljo:2018tzh,Fuentes-Martin:2020lea,Angelescu:2020uug,Torre:2020aiz,Panico:2021vav,Crivellin:2021rbf,Crivellin:2021bkd,Allwicher:2022gkm,Greljo:2022jac}.

The same multi-TeV tails depend on the proton structure in a weakly constrained kinematic regime.
Producing a lepton pair of squared invariant mass $\hat{s}$ requires initial-state partons carrying longitudinal momentum fractions $x_1$ and $x_2$ satisfying $x_1 x_2 = \hat{s}/s$, where $\sqrt{s}$ is the hadronic centre-of-mass energy.
At large $x$, experimental constraints on the quark and antiquark parton distribution functions (PDFs) become sparse, so the uncertainties on the $q\bar{q}$ parton luminosities grow rapidly at large invariant masses, precisely where SMEFT contributions are largest.
Because both large-$x$ PDF shifts and non-resonant contact interactions distort the spectrum smoothly, PDF variations can mimic or partly obscure a new-physics effect.
A related issue arises if the input PDF set already includes high-mass DY data fitted under the SM hypothesis: new-physics contributions in those tails can be absorbed into the fitted parton densities, and reusing the same events in a SMEFT fit leads to double counting.
Studies of this interplay in deep-inelastic scattering~\cite{Carrazza:2019sec} and in high-mass DY~\cite{Greljo:2021kvv,Iranipour:2022iak,Hammou:2023heg,Cole:2026eex,Marzocca:2026jfw} find that profiling PDF uncertainties broadens single-operator constraints on current data by up to $\mathcal{O}(20\%)$, depending on the quark-flavour and chiral structure of the operator~\cite{Marzocca:2026jfw}.
At the High-Luminosity LHC (HL-LHC), where statistical errors shrink, the broadening can reach $\mathcal{O}(100\%)$ for first-generation quark operators~\cite{Marzocca:2026jfw}, and global SM PDF fits that incorporate future high-mass tails can absorb new-physics signals into the large-$x$ distributions~\cite{Hammou:2023heg}.

Multiple high-mass DY datasets are now available across channels, kinematic observables, and experiments, and combining them improves both the SMEFT reach and the separation from proton-structure effects.
Independent datasets from ATLAS and CMS at $\sqrt{s}=13$ and $13.6~\mathrm{TeV}$ increase the statistical weight in the sparsely populated multi-TeV bins and bring distinct detector calibrations and systematic uncertainties.
In the massless-fermion limit, CC interference with the SM isolates the left-handed $SU(2)_L$-triplet four-fermion operator.
Adding CC data therefore improves the sensitivity along the loosely constrained direction of the NC fit in the singlet--triplet plane.
Angular and charge-resolved observables add further discrimination.
Splitting dilepton counts by the sign of the Collins--Soper scattering angle separates same-chirality from opposite-chirality currents and reduces correlations between contact interactions and large-$x$ quark densities~\cite{Marzocca:2026jfw}, while charge-separated CC spectra distinguish $u\bar{d}$- from $d\bar{u}$-initiated scattering.
Because all of these processes probe the same proton, their PDF uncertainties are correlated and should be modelled jointly in a single global likelihood rather than treated as independent in each analysis.

\newpage
The goal of this work is to build a public global SMEFT likelihood combining non-overlapping ATLAS and CMS high-mass DY analyses across NC and CC final states, with proton PDF uncertainties profiled jointly with the Wilson coefficients.
Existing public tools address complementary scopes.
HighPT~\cite{Allwicher:2022mcg} (see also Ref.~\cite{Allwicher:2022gkm}) is based on Wolfram Mathematica and recasts LHC Run~2 NC, CC, and lepton-flavour-violating (LFV) DY searches across general flavour structures, as well as explicit mediator models, without profiling a shared proton-PDF nuisance vector across datasets.
Conversely, SIMUnet~\cite{Costantini:2024xae} performs full simultaneous neural-network determinations of PDFs and SMEFT coefficients within a global PDF fit, including analyses combining NC and CC high-mass DY data with electroweak and low-energy observables~\cite{Cole:2026yzy}.
This approach removes the restriction to a fixed PDF prior, at the cost of repeating a global PDF fit for each chosen subset of operators.
Following the two-stage Hessian strategy of Ref.~\cite{Marzocca:2026jfw}, DYSMEFT embeds a public Hessian PDF parametrisation directly inside a reusable multi-dataset DY likelihood.
Our approach retains the full bilinear two-beam PDF contraction and all mixed PDF--SMEFT terms, while keeping the entire tree-level dimension-six semileptonic operator space open so that any operator structure and flavour hypothesis can be imposed at evaluation time without rerunning a global PDF fit.

This first release implements seven non-overlapping ATLAS and CMS datasets across lepton-flavour-conserving (LFC) final states without $b$-tagged signal categories, summarised in Table~\ref{tab:datasets}.
The selection combines five reconstructed counting searches (modelled with Poisson likelihoods) and two unfolded differential cross-section measurements (modelled with multivariate Gaussian likelihoods), covering light leptons ($e, \mu$) and hadronically decaying $\tau$ leptons ($\tau_{\mathrm{had}}$).
Since the visible-momentum acceptance in hadronic $\tau$ decays depends strongly on the $\tau$ polarisation, both third-generation analyses use showered templates with helicity-resolved $\tau$ decays.
Dedicated LFV NC searches ($e\mu$, $e\tau$, $\mu\tau$), $b$-tagged dilepton categories~\cite{ATLAS:2021mla,CMS:2025tlo} (see Refs.~\cite{Abdullah:2017oqj,Afik:2018nlr,Afik:2019htr,Greljo:2022jac} for phenomenological studies motivated by $B$-meson decay anomalies), and additional datasets are left to future updates.

\begin{table}[tbp]
  \centering
  \vspace{4pt}
  \small
  \renewcommand{\arraystretch}{1.18}
  \setlength{\tabcolsep}{0pt}
  \begin{tabular*}{\textwidth}{@{\extracolsep{\fill}}llcclcrl@{}}
    \toprule
    Final state & Analysis &
      \begin{tabular}{@{}c@{}}$\sqrt{s}$\\[-2pt]{\footnotesize [TeV]}\end{tabular} &
      \begin{tabular}{@{}c@{}}$\mathcal{L}$\\[-2pt]{\footnotesize [$\mathrm{fb}^{-1}$]}\end{tabular} &
      Observable & Type & Bins & \multicolumn{1}{c@{}}{Ref.} \\
    \midrule
    \multicolumn{8}{@{}l}{\emph{Neutral-current channels}} \\[2pt]
    $e^+e^-,\,\mu^+\mu^-$ & \CMSllRunII & 13 & $136.8/139.7^\ast$ &
      $m_{\ell\ell},\,\mathrm{sgn}(\cos\theta^\ast_{\mathrm{CS}})$ & Counting & 24 & \cite{CMS:2021ctt} \\
     & \ATLASllRunII & 13 & 139 &
      $m_{\ell\ell}$ & Counting & 130 & \cite{ATLAS:2020yat} \\
     & \CMSllRunIII & 13.6 & 283 &
      $m_{\ell\ell}$ & Counting & 116 & \cite{CMS:2026xoc} \\
    \addlinespace[3pt]
    $\tau_{\mathrm{had}}\tau_{\mathrm{had}}$ & \ATLAStautauRunII & 13 & 140 &
      $m_{\mathrm{vis}}$ & Unfolded & 13 & \cite{ATLAS:2025oiy} \\
    \midrule
    \multicolumn{8}{@{}l}{\emph{Charged-current channels}} \\[2pt]
    $e\nu,\,\mu\nu$ & \ATLASlnuRunII & 13 & 140 &
      $m_T$ ($\ell^\pm$) & Unfolded & 48 & \cite{ATLAS:2025hhn} \\
     & \CMSlnuRunII & 13 & 138 &
      $m_T$ & Counting & 38 & \cite{CMS:2022krd} \\
    \addlinespace[3pt]
    $\tau_{\mathrm{had}}\nu$ & \CMStaunuRunII & 13 & 138 &
      $m_T$ (by year) & Counting & 52 & \cite{CMS:2022ncp} \\
    \bottomrule
  \end{tabular*}
  \vspace{4pt}

  \parbox{\textwidth}{\footnotesize
  $^\ast\,$Integrated luminosity for $e^+e^-$/$\mu^+\mu^-$.}
  \caption{High-mass DY datasets included in the first release of DYSMEFT, grouped by final state (see Appendix~\ref{app:experiments} for details).}
  \label{tab:datasets}
\end{table}

The likelihood includes all ten dimension-six semileptonic four-fermion operator classes of the Warsaw basis that contribute to DY production at tree level, covering vector, scalar, and tensor structures with arbitrary complex Wilson coefficients.
By default, the prediction retains the complete linear and quadratic dependence on the Wilson coefficients, including scalar--tensor interference. A linear-only truncation is available as an option.
Cross-section templates are precomputed once in mass-basis contact coordinates, so no flavour symmetry is built into the stored likelihood tables.
Both quark- and lepton-flavour-violating coefficients are retained: off-diagonal quark couplings enter NC and CC production directly, while LFV couplings already enter the CC channels because the neutrino flavour is unobserved and summed incoherently over the three massless eigenstates.
At evaluation time, the package maps the Warsaw-basis coefficients onto the mass-basis contacts for the user's choice of up- or down-aligned left-handed quark doublets using the unitary Cabibbo--Kobayashi--Maskawa (CKM) matrix.
Its three mixing angles and CP-violating phase enter both the SMEFT matching and the SM charged current.
They are fixed to the Particle Data Group (PDG) global-fit central values~\cite{ParticleDataGroup:2026mpi} by default and can optionally be profiled within their quoted uncertainties.

For the proton structure, DYSMEFT implements uncertainties using two public five-flavour Hessian PDF sets: PDF4LHC21\_40~\cite{PDF4LHCWorkingGroup:2022cjn} (40 symmetric eigenvectors at the 68\% confidence level, default) and a symmetrised version of CT18NNLO~\cite{Hou:2019efy} (29 eigenvectors rescaled from the 90\% to the 68\% confidence level).
Neither set includes $13$ or $13.6~\mathrm{TeV}$ DY data, so no collision event enters both the PDF prior and our likelihood.
Furthermore, CT18NNLO excludes Run~1 LHC high-mass DY measurements altogether and thus offers a cross-check against possible absorption of new physics into the prior.
In any selected combination of datasets, all analyses share one PDF nuisance vector constrained by a single Gaussian penalty, while retaining their own independent experimental nuisance parameters.

The public DYSMEFT distribution (the Python package \dysmeftgithub) constructs the complete combined log-likelihood from bundled experimental inputs, precomputed templates, and nuisance models, so evaluating a fit requires neither event generation nor an external PDF library.
Current artificial-intelligence (AI) coding tools speed up the extraction, checking, and maintenance of experimental recasts as new LHC datasets appear, while keeping each numerical input traced to its public source.
They can also configure and run custom phenomenological scans directly when a numerical tool provides explicit context.
Accordingly, the public repository is designed for both human users and AI agents.
Each dataset includes a machine-readable metadata card and a self-contained guide documenting its sources, binning, array layout, nuisance model, and approximations.
Top-level guides state the physics and software conventions, a command-line interface returns structured JSON output alongside the Python library, and standalone worked examples illustrate and test common types of fits.

The remainder of the paper is organised as follows.
Section~\ref{sec:framework} describes the SMEFT and Hessian PDF parametrisation of high-mass DY cross sections and the bin-by-bin rescaling prescription.
Section~\ref{sec:statistics} presents the Poisson and Gaussian likelihoods and the treatment of systematic, PDF, and CKM nuisance parameters.
Section~\ref{sec:tool} documents the public \texttt{dysmeft} package, and Section~\ref{sec:examples} illustrates its use on representative phenomenological fits, including a detailed comparison of the high-mass dielectron spectra across ATLAS and CMS.
We conclude and collect a wishlist for future experimental data releases in Section~\ref{sec:conclusion}.
Two appendices collect the reference material.
Appendix~\ref{app:theory} summarises the electroweak inputs, CKM parametrisation, tree-level contact-interaction matching, and Hessian PDF implementation.
Appendix~\ref{app:experiments} includes the details on the recast of each of the seven experimental datasets, recording its public inputs, uncertainty model, and approximations, and separating internal checks of the amplitudes and templates from comparisons against benchmarks published by the collaboration, where available.

\newpage
\section{SMEFT and PDF dependence in Drell--Yan}
\label{sec:framework}

We parametrise the high-mass DY prediction in each experimental bin $I$ by combining the collaboration's nominal SM expectation with a leading-order (LO) rescaling ratio that encodes the joint dependence on dimension-six SMEFT Wilson coefficients, proton PDF nuisance parameters, and CKM mixing parameters \cite{Greljo:2017vvb}.
This framework extends the NC, flavour-diagonal construction of Ref.~\cite{Marzocca:2026jfw} to both NC and CC channels, the full set of complex tree-level semileptonic operators including scalar, tensor, and flavour-violating interactions, and variable CKM inputs.

\subsection{SMEFT operators and mass-basis contact interactions}
\label{sec:smeft-contacts}

Assuming lepton-number conservation, the leading short-distance deviations from the SM arise at dimension six in the Warsaw basis~\cite{Grzadkowski:2010es}, $\mathcal{L}_{\mathrm{SMEFT}} = \mathcal{L}_{\mathrm{SM}} + \sum_{x,p,r,s,t} C_x^{[prst]} O_x^{[prst]}$, with an implicit Hermitian conjugate for non-self-conjugate operators.
We absorb the inverse squared heavy scale $\Lambda^{-2}$ into the Wilson coefficients $C_x^{[prst]}$, expressed in units of $\mathrm{TeV}^{-2}$ and quoted at the nominal reference scale $\mu_0 = 2~\mathrm{TeV}$.

\begin{table}[t]
 \centering
 \begin{tabular}{@{}ll@{}}
 \toprule
 Operator & Definition \\
 \midrule
 $O_{\ell q}^{(1)}$ &
 $(\bar\ell_p\gamma_\mu\ell_r)(\bar q_s\gamma^\mu q_t)$\\
 $O_{\ell q}^{(3)}$ &
 $(\bar\ell_p\gamma_\mu\tau^I\ell_r)(\bar q_s\gamma^\mu\tau^I q_t)$\\
 $O_{\ell u}$ &
 $(\bar\ell_p\gamma_\mu\ell_r)(\bar u_s\gamma^\mu u_t)$\\
 $O_{\ell d}$ &
 $(\bar\ell_p\gamma_\mu\ell_r)(\bar d_s\gamma^\mu d_t)$\\
 $O_{qe}$ &
 $(\bar q_p\gamma_\mu q_r)(\bar e_s\gamma^\mu e_t)$\\
 $O_{eu}$ &
 $(\bar e_p\gamma_\mu e_r)(\bar u_s\gamma^\mu u_t)$\\
 $O_{ed}$ &
 $(\bar e_p\gamma_\mu e_r)(\bar d_s\gamma^\mu d_t)$\\
 \midrule
 $O_{\ell edq}$ &
 $(\bar\ell_p^{\,a}e_r)(\bar d_s q_t^{\,a})$\\
 $O_{\ell equ}^{(1)}$ &
 $(\bar\ell_p^{\,a}e_r)\epsilon_{ab}(\bar q_s^{\,b}u_t)$\\
 $O_{\ell equ}^{(3)}$ &
 $(\bar\ell_p^{\,a}\sigma_{\mu\nu}e_r)\epsilon_{ab}
   (\bar q_s^{\,b}\sigma^{\mu\nu}u_t)$\\
 \bottomrule
 \end{tabular}
 \caption{Semileptonic four-fermion operators of the Warsaw basis~\cite{Grzadkowski:2010es}.
 Each row carries flavour indices $[prst]$ in the order of its fields.
 Colour is contracted within the quark bilinear.}
 \label{tab:warsaw}
\end{table}

Among all dimension-six operators, we retain only the ten semileptonic four-fermion classes that enter $q\bar{q} \to \ell^+\ell^-$ and $q\bar{q}' \to \ell\nu$ at tree level: seven Hermitian vector classes ($O_{\ell q}^{(1)}$, $O_{\ell q}^{(3)}$, $O_{\ell u}$, $O_{\ell d}$, $O_{qe}$, $O_{eu}$, and $O_{ed}$) and three non-Hermitian scalar and tensor classes ($O_{\ell edq}$, $O_{\ell equ}^{(1)}$, and $O_{\ell equ}^{(3)}$), defined explicitly in Table~\ref{tab:warsaw}.
In our notation, $\ell,q$ are left-handed doublets and $e,u,d$ are right-handed singlets.
We use Pauli matrices $\tau^I$, $\epsilon_{12}=+1$, $\sigma_{\mu\nu}=\tfrac{i}{2}[\gamma_\mu,\gamma_\nu]$, and $P_{L,R}=(1\mp\gamma_5)/2$.
We work in the charged-lepton mass basis with three massless left-handed neutrinos.

Other dimension-six operators produce much smaller distortions in the multi-TeV tails and are set to zero~\cite{Farina:2016rws,Greljo:2017vvb,Allwicher:2022gkm}.
Operators that shift electroweak gauge-boson couplings to fermions, such as Higgs--fermion current operators, or modify electroweak input parameters enter through the same $s$-channel $\gamma$, $Z$, or $W$ propagators as the SM.
Their relative correction stays flat at high energy, being proportional to $v^2/\Lambda^2$, where $v \simeq 246~\mathrm{GeV}$ is the electroweak vacuum expectation value, and is already tightly constrained by $Z$- and $W$-pole precision data.
Electroweak dipole operators flip fermion chirality, so their interference with the SM vanishes in the massless-fermion limit; their amplitude grows only linearly with energy ($\propto v\sqrt{\hat{s}}/\Lambda^2$), yielding a squared contribution relative to the SM proportional to $v^2\hat{s}/\Lambda^4$ rather than $\hat{s}^2/\Lambda^4$. Electron and muon dipole operators are tightly restricted by low-energy and pole observables. However, the best sensitivity to the $\tau$ dipole arises at the LHC, from photon-induced $\tau\tau$ production~\cite{CMS:2024qjo,ATLAS:2025oiy}.
Purely bosonic higher-derivative terms equivalent to the universal $W$ and $Y$ parameters are already mapped into combinations of the seven vector semileptonic classes in the Warsaw basis, while four-quark and gluonic operators enter DY only beyond tree level.
None of the retained semileptonic operators shifts the $G_\mu$-scheme inputs at tree level.

With flavour indices $p,r,s,t \in \{1,2,3\}$ ordered as the fields in each operator, so that $O_{qe}^{[prst]}$ carries quark indices first, the seven vector classes satisfy Hermiticity, $C_x^{[prst]} = (C_x^{[rpts]})^*$.
All coefficients are kept in the analysis, including imaginary parts when allowed.
This amounts to a total of $846$ independent real combinations across all lepton flavours (and $546$ entering the lepton-flavour-conserving NC and inclusive CC final states included here), when couplings involving right-handed top quarks and the nine pure left-handed top-quark combinations are neglected, since no top quark appears in the initial state of the five-flavour proton scheme.

Because the hard amplitude is linear in the dimension-six couplings, $\mathcal{A} = \mathcal{A}_{\mathrm{SM}} + \mathcal{A}_6$, squaring it yields a quadratic polynomial consisting of the SM rate, the SM--SMEFT interference at order $\Lambda^{-2}$, and the dimension-six square at order $\Lambda^{-4}$.
This amplitude-level truncation omits interference between the SM and dimension-eight operators, which enters formally at the same order $\Lambda^{-4}$ in SM-allowed channels.
Nevertheless, keeping $|\mathcal{A}_6|^2$ is essential for channels with no tree-level SM interference in the massless-fermion limit (scalar, tensor, quark-flavour-violating NC, and LFV CC transitions), preserves positivity of the partonic cross section, and gives a closer approximation to explicit heavy-mediator models in high-mass DY than a strictly linear truncation~\cite{Contino:2016jqw,Farina:2016rws,Allwicher:2022gkm,Marzocca:2026jfw}.
We adopt the linear-plus-quadratic prediction as the default and provide the linear-only truncation as an option.

Rather than computing cross-section templates directly in terms of weak-basis Warsaw coefficients, we express the partonic amplitudes in terms of complex mass-basis four-fermion contact couplings $\boldsymbol{\varepsilon}$, written explicitly in Appendix~\ref{app:contacts}.
Working in the mass basis decouples the phase-space and parton-luminosity integrals from both the weak quark-doublet basis and the CKM matrix $V$, allowing the templates to be generated once.
In the massless-fermion limit, evaluated with the central PDF member ($\boldsymbol{\lambda} = \mathbf{0}$), the LO DY cross section in bin $I$ takes the form
\begin{equation}
  \sigma^{I,(0)}_{\mathrm{DY}}(\boldsymbol{\varepsilon}, V)
  = S^{I}_{00}(V)
    + \sum_{a} \operatorname{Re}\!\left[\tilde{L}^{I}_{a,00}(V)\,\varepsilon_a\right]
    + \sum_{a,b} \tilde{Q}^{I}_{ab,00}\,\varepsilon_a \varepsilon_b^* ~,
  \label{eq:smeft_bin_xsec}
\end{equation}
where $V$ is the CKM matrix, $S^{I}_{00}(V)$ is the central LO SM cross section in bin $I$, the index $a$ runs over the mass-basis contact couplings (per external flavour combination and Lorentz--chirality structure), and $\tilde{Q}^{I}_{ab,00}$ is real and symmetric.
Several interference selection rules simplify Eq.~\eqref{eq:smeft_bin_xsec} for massless external fermions:
\begin{itemize}
  \item \emph{SM--SMEFT interference} ($\tilde{L}^{I}_{a,00} \neq 0$) occurs only for vector couplings with the same external flavours and chiralities as the SM exchange: flavour-diagonal NC couplings ($q_i\bar{q}_i \to \ell_p^-\ell_p^+$, which are strictly real by Hermiticity) and lepton-diagonal CC left-handed vector couplings ($u_j\bar{d}_i \to \nu_p \ell_p^+$ and its conjugate).
  In NC, both $S^{I}_{00}$ and $\tilde{L}^{I}_{a,00}$ are independent of $V$.
  In CC, off-diagonal quark pairs $(d_i, u_j)$ also interfere with the CKM-suppressed SM amplitude.
  The SM CC amplitude is complex because of both the CP-violating phase of the CKM element $V_{ji}$ and the finite $W$-boson width $\Gamma_W$ in the propagator, so $\tilde{L}^{I}_{a,00}(V)$ is complex in general: the dispersive part of the propagator yields a term proportional to $\operatorname{Re}(V_{ji}\varepsilon_V^{ppij})$ (which already couples to $\operatorname{Im}(\varepsilon_V^{ppij})$ whenever $V_{ji}$ has a non-zero phase), while the absorptive $\Gamma_W$ term contributes proportionally to $\operatorname{Im}(V_{ji}\varepsilon_V^{ppij})$ with opposite signs for $\ell^+\nu$ and $\ell^-\bar{\nu}$.
  \item \emph{Contact--contact interference} ($\tilde{Q}^{I}_{ab,00} \neq 0$ for $a \neq b$) vanishes between different external flavours and between different chiralities.
  The only non-zero off-diagonal entries pair scalar and tensor couplings with identical external flavours and chiralities, namely $(\varepsilon_S^u, \varepsilon_T^u)$ in up-type NC and $(\varepsilon_{S_R}, \varepsilon_T)$ in CC, producing terms proportional to $\operatorname{Re}(\varepsilon_S \varepsilon_T^*)$.
  Their angular dependence is odd in the cosine of the partonic scattering angle and cancels in angle-symmetric distributions, but survives forward--backward binning such as the Collins--Soper hemispheres of \CMSllRunII; we retain them in all templates.
  \item \emph{Unobserved neutrino flavours:} in CC bins, we sum the squared amplitudes incoherently over the three massless left-handed neutrino states.
  LFV couplings ($p \neq r$) therefore contribute at quadratic order without interfering with the SM, and the Pontecorvo--Maki--Nakagawa--Sakata (PMNS) matrix cancels from every observable.
\end{itemize}
In the CC templates, the CKM factors $|V_{ji}|^2$ in $S^{I}_{00}(V)$ and $V_{ji}$ in $\tilde{L}^{I}_{a,00}(V)$ are stripped off and the integrals are stored separately for each of the six $(d,s,b)\times(u,c)$ quark pairs, so the archived templates contain no CKM dependence at all.

To evaluate the cross section in the Warsaw basis, we map the complex array $\mathbf{C}$ onto $\boldsymbol{\varepsilon}(\mathbf{C}, V)$ by rotating the left-handed quark doublets $q_s = ((U_u)_{sj} u_{Lj},\, (U_d)_{si} d_{Li})^T$ with $U_u^\dagger U_d = V$, Eq.~\eqref{eq:doublets}, keeping charged leptons and right-handed quarks in their mass bases.
The user specifies either the \emph{down-aligned} basis $(U_u, U_d) = (V^\dagger, \mathbf{1})$ or the \emph{up-aligned} basis $(U_u, U_d) = (\mathbf{1}, V)$, summing over all three weak generations before restricting incoming mass eigenstates to $u, c$ and $d, s, b$.
Physical predictions are invariant under the unitary rotation relating the two bases, although a single non-zero weak-basis coefficient induces distinct quark-mixing patterns depending on the choice.
The full tree-level matching relations are collected in Eqs.~\eqref{eq:nc-vector-match}, \eqref{eq:nc-scalar-match}, and~\eqref{eq:cc-matching}.
We parametrise the unitary CKM matrix $V$ in the standard PDG convention with three mixing angles ($\sin\theta_{12}$, $\sin\theta_{13}$, $\sin\theta_{23}$) and one CP-violating phase ($\delta$), using the global-fit values and uncertainties of Ref.~\cite{ParticleDataGroup:2026mpi} (Eqs.~\eqref{eq:ckm} and~\eqref{eq:ckm-inputs}).
The same $V$ enters both the SMEFT matching and the SM charged current.
Possible non-energy-enhanced SMEFT corrections to the low-energy observables entering the CKM fit are neglected.

\subsection{Hessian PDF parametrisation and bilinear templates}
\label{sec:pdf-hessian}

To profile proton structure uncertainties jointly with the SMEFT couplings in a standalone likelihood, we adopt the two-stage Hessian method of Ref.~\cite{Marzocca:2026jfw}.
For each parton species $p$ in the five-flavour scheme, a generic PDF configuration is expanded linearly around its central density $f^{(0)}_p(x,\mu_F)$ in terms of $N_{\mathrm{eig}}$ orthogonal Hessian eigenvector shifts $\delta f^{(\alpha)}_p(x,\mu_F)$,
\begin{equation}
  f_p(x,\mu_F;\boldsymbol{\lambda})
  = f^{(0)}_p(x,\mu_F)
    + \sum_{\alpha=1}^{N_{\mathrm{eig}}}
      \lambda_\alpha\,\delta f^{(\alpha)}_p(x,\mu_F) ~,
  \label{eq:pdf_hessian_description}
\end{equation}
where $\mu_F$ is the factorisation scale (set to $\mu_F = \sqrt{\hat{s}}$ at LO) and $\boldsymbol{\lambda} = (\lambda_1, \dots, \lambda_{N_{\mathrm{eig}}})$ are dimensionless nuisance parameters assigned independent standard-normal priors.
Using a fixed Hessian prior avoids repeating a global PDF fit for each SMEFT hypothesis, at the cost of restricting variations to the Gaussian uncertainty space of the prior fit: it cannot capture strongly non-linear rearrangements of the parton densities if added data were to dominate their determination.
For current high-mass DY data, which provide moderate additional constraints at large $x$, see Fig.~\ref{fig:pdf-posterior} in Appendix~\ref{app:pdfs}, this representation accurately captures the dominant PDF broadening seen in full simultaneous fits~\cite{Marzocca:2026jfw}.

While Ref.~\cite{Marzocca:2026jfw} employed a private PDF baseline excluding high-mass DY data~\cite{Greljo:2021kvv}, a reproducible public likelihood requires publicly distributed grids with positive central cross sections across all bins.
We implement two five-flavour PDF sets from LHAPDF6~\cite{Buckley:2014ana}, both with $\alpha_s(m_Z) = 0.118$: the symmetric Hessian combination PDF4LHC21\_40~\cite{PDF4LHCWorkingGroup:2022cjn} ($N_{\mathrm{eig}} = 40$)
and a symmetrised version of CT18NNLO~\cite{Hou:2019efy} ($N_{\mathrm{eig}} = 29$), see Appendix~\ref{app:pdfs} for details.

None of the three equal-weight inputs to PDF4LHC21\_40 (CT18$'$, MSHT20, and NNPDF3.1$'$) contains $13$ or $13.6~\mathrm{TeV}$ DY data, so no collision event enters both the PDF prior and our likelihood.
Among those inputs, MSHT20 (and marginally NNPDF3.1$'$) incorporates Run~1 NC high-mass DY measurements at $\sqrt{s}=7$ and $8~\mathrm{TeV}$ up to $m_{\ell\ell} = 1.5~\mathrm{TeV}$.
Instead, CT18NNLO omits all LHC high-mass DY datasets and therefore serves as a direct cross-check against potential absorption of new physics into the Run~1 prior.
In cases where an experimental release separates systematic sources, we drop the collaboration's own DY PDF uncertainty so that proton uncertainties enter once through Eq.~\eqref{eq:pdf_hessian_description}.
Instead, where only a total background covariance is published, any inseparable PDF component stays inside the experimental covariance, see Section~\ref{sec:statistics} and Appendix~\ref{app:experiments}.

Because every hadronic DY cross section convolves the product of two PDFs, one from each colliding proton, substituting Eq.~\eqref{eq:pdf_hessian_description} gives an exact quadratic dependence on $\boldsymbol{\lambda}$:
\begin{equation}
  \sigma^{I}_{\mathrm{DY}}(\mathbf{C}, \boldsymbol{\lambda}, V)
  = \sum_{A,B=0}^{N_{\mathrm{eig}}} u_A u_B \,
    \sigma^{I}_{\mathrm{DY}, AB}(\mathbf{C}, V) ~,
  \qquad
  u_0 = 1, \quad u_\alpha = \lambda_\alpha ~,
  \label{eq:pdf_bilinear}
\end{equation}
where $A, B \in \{0, 1, \dots, N_{\mathrm{eig}}\}$ label the central member ($0$) and the Hessian eigenvector shifts ($\alpha, \beta = 1, \dots, N_{\mathrm{eig}}$), and $\sigma^{I}_{\mathrm{DY}, AB}$ is symmetrised under $A \leftrightarrow B$.
For each pair $(A,B)$, the matrix entry has the same quadratic structure in the mass-basis couplings as Eq.~\eqref{eq:smeft_bin_xsec}, with signed precomputed kernels $S^{I}_{AB}(V)$, $\tilde{L}^{I}_{a,AB}(V)$, and $\tilde{Q}^{I}_{ab,AB}$ evaluated by convolving the hard kernels with $f^{(A)}_p(x_1,\mu_F) f^{(B)}_{p'}(x_2,\mu_F)$ (with $f^{(\alpha)}_p \equiv \delta f^{(\alpha)}_p$ for $\alpha \ge 1$).
Because the tree-level matching $\boldsymbol{\varepsilon}(\mathbf{C}, V)$ of Eqs.~\eqref{eq:nc-vector-match}, \eqref{eq:nc-scalar-match}, and~\eqref{eq:cc-matching} is strictly $\mathbb{C}$-linear in all tensor entries $C_x^{[prst]}$ (never involving $C_x^*$), substituting it yields the Warsaw-basis polynomial
\begin{equation}
  \sigma^{I}_{\mathrm{DY}, AB}(\mathbf{C}, V)
  = S^{I}_{AB}(V)
    + \sum_{x} \operatorname{Re}\!\left[L^{I}_{x, AB}(V)\, C_x\right]
    + \sum_{x,y} Q^{I}_{xy, AB}(V)\, C_x C_y^* ~,
  \label{eq:DY_xsec_coefficients}
\end{equation}
where $x$ and $y$ run over the operator classes and flavour indices $[prst]$, subject to Hermiticity for the seven vector classes, and the matrix $Q^{I}_{xy, AB}(V)$ is Hermitian, $Q^{I}_{yx, AB} = (Q^{I}_{xy, AB})^*$, guaranteeing a real cross section for arbitrary complex Wilson coefficients and CKM phase.
Equation~\eqref{eq:DY_xsec_coefficients} directly generalises the NC, flavour-diagonal expansion of Ref.~\cite{Marzocca:2026jfw}, reducing to it for real, flavour-diagonal vector couplings.
Keeping the full double sum in Eq.~\eqref{eq:pdf_bilinear} retains both the bilinear SM PDF terms and all mixed PDF--SMEFT terms.
In practice, the stored templates hold the compact mass-basis matrices ($S^{I}_{AB}$, $\tilde{L}^{I}_{a,AB}$, and $\tilde{Q}^{I}_{ab,AB}$).
At each trial point $(\mathbf{C}, \boldsymbol{\lambda}, V)$, the code evaluates $\boldsymbol{\varepsilon}(\mathbf{C}, V)$, contracts it with the mass-basis kernels, dropping $\tilde{Q}^{I}_{ab,AB}$ in linear-only mode, and performs the bilinear contraction with $u_A u_B$.

\subsection{Bin-by-bin rescaling and theoretical approximations}
\label{sec:bin-rescaling}

Before applying dataset-specific experimental nuisance variations, the predicted expectation $M_I$ in bin $I$ (an event yield for the five counting searches, or a bin-integrated fiducial cross section for the two unfolded measurements) is obtained by rescaling only the nominal SM Drell--Yan component $M_I^{\mathrm{DY}}$ and adding the unrescaled remainder $M_I^{\mathrm{other}}$,
\begin{equation}
  M_I(\mathbf{C}, \boldsymbol{\lambda}, V)
  = R_I(\mathbf{C}, \boldsymbol{\lambda}, V)\, M_I^{\mathrm{DY}}
    + M_I^{\mathrm{other}} ~,
  \qquad
  R_I(\mathbf{C}, \boldsymbol{\lambda}, V)
  = \frac{\max\!\big(0,\, \sigma^{I}_{\mathrm{DY}}(\mathbf{C}, \boldsymbol{\lambda}, V)\big)}
         {\sigma^{I}_{\mathrm{DY}}(\mathbf{0}, \mathbf{0}, V_{\mathrm{ref}})} ~.
  \label{eq:bin-ratio}
\end{equation}
Here $M_I^{\mathrm{other}}$ collects non-DY backgrounds such as top-quark and diboson production, multijets,  misidentified leptons, and NC DY in CC searches.
For the unfolded \ATLASlnuRunII signal measurement, $M_I^{\mathrm{other}} = 0$.
The denominator $\sigma^{I}_{\mathrm{DY}}(\mathbf{0}, \mathbf{0}, V_{\mathrm{ref}}) = S^{I}_{00}(V_{\mathrm{ref}})$ is the LO SM DY rate computed with the central replica of the same PDF set and, in CC, with the fixed PDG reference CKM matrix $V_{\mathrm{ref}}$ even when $V$ is varied or profiled in the numerator, representing the CKM input underlying the collaboration's SM prediction.
At the nominal SM point $(\mathbf{0}, \mathbf{0}, V_{\mathrm{ref}})$, $R_I = 1$ identically; the denominator is strictly positive in every bin for both public PDF sets.

Although central SM cross sections are positive everywhere, the Hessian shifts $\delta f^{(\alpha)}_p$ are signed, so large excursions of $\boldsymbol{\lambda}$ at high $x$ (or linear-only SM--SMEFT interference at large couplings) can drive the unconstrained polynomial $\sigma^{I}_{\mathrm{DY}}$ negative in sparse tail bins.
To avoid spurious cancellations or truncation artefacts, we preserve all signs while summing partonic channels, SMEFT orders, PDF terms, and any detector migration matrix, and apply the positivity floor $\max(0, \cdot)$ once to the inclusive DY rate in each final analysis bin $I$.
A bin whose numerator clips to zero remains active in the likelihood with vanishing DY expectation and intact $M_I^{\mathrm{other}}$ and nuisance responses.
Clipping is a modelling prescription: it introduces derivative discontinuities and flat boundaries where $\sigma^{I}_{\mathrm{DY}} \le 0$, which the profiling code tracks explicitly.

All templates $\sigma^{I}_{\mathrm{DY}}$ are calculated at LO in quantum chromodynamics (QCD) in the $G_\mu$ scheme with fixed $W$ and $Z$ widths, see Appendix~\ref{app:theory}, using two complementary methods matched to the final state:
\begin{itemize}
  \item \emph{Light-lepton datasets ($e, \mu$):} for \CMSllRunII, \ATLASllRunII, \CMSllRunIII, \ATLASlnuRunII, and \CMSlnuRunII, the massless Born differential cross sections are integrated semi-analytically over each fiducial selection and convolved with the PDF grid.
  For \ATLASllRunII and \CMSllRunIII, where narrow reconstructed mass bins make resolution smearing important, the signed truth-level spectra are folded with each collaboration's published conditional selection efficiency and mass response into both numerator and denominator of Eq.~\eqref{eq:bin-ratio} before imposing positivity.
  \item \emph{Hadronic-$\tau$ datasets:} for \ATLAStautauRunII and \CMStaunuRunII, unobserved decay neutrinos shift the reconstructed visible or transverse mass $m_T$, and the kinematic acceptance depends strongly on the parent $\tau$ polarisation.
  We therefore generate five-flavour hard events with \textsc{MadGraph5\_aMC@NLO}~3.5.3~\cite{Alwall:2014hca} using a dedicated mass-basis contact-interaction UFO model, and perform showering, hadronisation, and helicity-resolved $\tau$ decays in \textsc{Pythia}~8.312~\cite{Bierlich:2022pfr}.
\end{itemize}

The rescaling prescription in Eq.~\eqref{eq:bin-ratio} relies on three additional theoretical approximations.
First, rescaling $M_I^{\mathrm{DY}}$ by the LO ratio $R_I$ retains the higher-order QCD and electroweak corrections included in each collaboration's nominal SM prediction, assuming that they factorise from the SMEFT and PDF deformations.
In particular, differences between next-to-leading-order (NLO) QCD corrections to scalar or tensor currents and to vector currents, as well as chirality-dependent electroweak Sudakov logarithms at multi-TeV energies, are not modelled separately.
Second, detector efficiency and resolution effects beyond the explicit folding applied to \ATLASllRunII and \CMSllRunIII (and particle-level showering in the $\tau$ channels) are assumed to cancel in $R_I$; checks of mass-resolution effects for \CMSllRunII and \CMSlnuRunII are reported in Appendix~\ref{app:experiments}, together with any unresolved photon-induced or $\tau \to \ell$ feed-down included inside $M_I^{\mathrm{DY}}$.
Third, we neglect renormalisation-group running of the Wilson coefficients between the characteristic energies of different bins, quoting bounds at $\mu_0 = 2~\mathrm{TeV}$.
Across the energy range dominating sensitivity, from $1.5$ to $4~\mathrm{TeV}$, one-loop QCD running leaves vector coefficients unchanged and shifts scalar and tensor coefficients by roughly $5\%$ and $2\%$, respectively~\cite{Gonzalez-Alonso:2017iyc}.
The nominal bin predictions $M_I$ in Eq.~\eqref{eq:bin-ratio} then enter the Poisson and Gaussian likelihoods together with experimental nuisance variations and the shared PDF prior, as described in Section~\ref{sec:statistics}.

\section{Statistics}
\label{sec:statistics}

In each bin $I$, the nominal prediction $M_I(\mathbf{C}, \boldsymbol{\lambda}, V)$ of Eq.~\eqref{eq:bin-ratio} is deformed by a vector $\boldsymbol{\xi}$ of dataset-specific experimental and theory (except PDF) nuisance parameters, yielding the shifted prediction $\mu_I(\mathbf{C}, \boldsymbol{\lambda}, \boldsymbol{\xi}, V)$ that enters the data term.
The likelihood is constructed differently for binned counting searches and unfolded differential cross-section measurements.

\subsection{Binned counting searches}
\label{sec:stat-counting}

The five counting analyses, see Table~\ref{tab:datasets}, report observed event counts $n_I$ in each bin.
Assuming statistically independent bins, we model the likelihood for each bin with a Poisson distribution:
\begin{equation}
  \chi^2_{\mathrm{count}}
  = - 2 \ln \mathcal{L} = 2 \sum_{I} \left[\mu_I - n_I + n_I \ln\!\left(\frac{n_I}{\mu_I}\right)\right] ~,
  \label{eq:poisson-deviance}
\end{equation}
where $\mu_I = \mu_I(\mathbf{C}, \boldsymbol{\lambda}, \boldsymbol{\xi}, V)$ is the expected event yield in bin $I$.
Empty bins contribute as $2\mu_I$, corresponding to $n_I \ln n_I \to 0$.

Correlated systematic uncertainties enter through independent standard-normal nuisance parameters $\xi_k \sim \mathcal{N}(0,1)$ acting as multiplicative log-normal factors, in one of two forms depending on the published material (details in Appendix~\ref{app:experiments}):
\begin{itemize}
  \item \emph{Process-specific nuisance sources} (\ATLASllRunII, \CMSllRunIII, and \CMSlnuRunII): writing the nominal bin yield as a sum over process components, such as the rescaled DY and the different background sources, $M_I(\mathbf{C}, \boldsymbol{\lambda}, V) = \sum_{c} M_{I,c}(\mathbf{C}, \boldsymbol{\lambda}, V)$, the shifted expectation is
  \begin{equation}
    \mu_I(\mathbf{C}, \boldsymbol{\lambda}, \boldsymbol{\xi}, V)
    = \sum_{c} M_{I,c}(\mathbf{C}, \boldsymbol{\lambda}, V)\,
      \exp\!\left(\sum_{k} K_{I,ck}\,\xi_k\right) ~,
    \label{eq:counting-mu}
  \end{equation}
  where $K_{I,ck}$ is the log-rate shift of component $c$ in bin $I$ produced by a $+1\sigma$ variation of source $k$.
  Collaboration DY PDF variations are excluded from $K_{I,ck}$ so that proton PDF uncertainties act only through $\boldsymbol{\lambda}$.
  For \ATLASllRunII, the folded DY theory responses depend on the reference spectrum and follow the chosen PDF set.
  \item \emph{Total background covariance} (\CMSllRunII and \CMStaunuRunII): when a collaboration publishes only a yield covariance matrix $\mathcal{V}_{IJ}$ for the summed SM background $M_I^{\mathrm{SM}} = M_I^{\mathrm{DY}} + M_I^{\mathrm{other}}$, excluding data Poisson statistics, we map it to the latent Gaussian covariance matrix
  \begin{equation}
    \Sigma_{IJ}
    = \ln\!\left(1 + \frac{\mathcal{V}_{IJ}}{M_I^{\mathrm{SM}} M_J^{\mathrm{SM}}}\right) ~,
    \qquad
    \Sigma = K K^T ~,
    \label{eq:lognormal-cov}
  \end{equation}
  checking that every matrix ratio exceeds $-1$ and that $\Sigma$ is positive semidefinite.
  Here $K$ is the lower-triangular Cholesky factor of $\Sigma$, see also \cite{Marzocca:2026jfw}.
  The expected yield then takes the single-component form of Eq.~\eqref{eq:counting-mu}, $\mu_I = M_I(\mathbf{C}, \boldsymbol{\lambda}, V)\,\exp\!\bigl[(K\boldsymbol{\xi})_I\bigr]$, with as many nuisance coordinates as bins.
  Because $\mathcal{V}_{IJ}$ does not resolve individual sources, its internal SM PDF uncertainty cannot be subtracted and stays in the covariance alongside $\boldsymbol{\lambda}$.
\end{itemize}
Setting $\boldsymbol{\xi} = \mathbf{0}$ recovers the nominal yield $\mu_I = M_I$ in both models.
For the total background, Eq.~\eqref{eq:lognormal-cov} matches the relative covariance at the nominal SM point, $\mathrm{Cov}_{\xi}(\mu_I,\mu_J)/(\langle\mu_I\rangle_{\xi}\langle\mu_J\rangle_{\xi}) = \mathcal{V}_{IJ}/(M_I^{\mathrm{SM}} M_J^{\mathrm{SM}})$.\footnote{The package also provides the additive variant \mbox{$\mu_I = M_I + \sum_c M_{I,c}^{\mathrm{SM}}\bigl[\exp\!\bigl(\sum_k K_{I,ck}\xi_k\bigr) - 1\bigr]$} used in Ref.~\cite{Marzocca:2026jfw}. Both forms agree at the central SM point $(\mathbf{0}, \mathbf{0}, V_{\mathrm{ref}})$, but the additive form leaves effective field theory (EFT) enhancements of the DY yield without fractional systematic scaling and is disabled by default.}

\subsection{Unfolded cross-section measurements}
\label{sec:stat-unfolded}

The two unfolded analyses among those in Table~\ref{tab:datasets} report bin-integrated fiducial cross sections $\sigma_I^{\mathrm{obs}}$ together with their statistical covariance matrix $\Sigma_{\mathrm{stat}}$.
We evaluate each unfolded dataset with a multivariate Gaussian statistic,
\begin{equation}
  \chi^2_{\mathrm{unfolded}}
  = \sum_{I,J} \bigl(\sigma_I^{\mathrm{obs}} - \mu_I\bigr)
    \bigl(\Sigma_{\mathrm{stat}}^{-1}\bigr)_{IJ}
    \bigl(\sigma_J^{\mathrm{obs}} - \mu_J\bigr) ~,
  \label{eq:gaussian-chi2}
\end{equation}
computed numerically via the Cholesky factorisation of $\Sigma_{\mathrm{stat}} = K_{\mathrm{stat}} K_{\mathrm{stat}}^T$.

Systematic and non-PDF theory uncertainties enter explicitly through independent standard-normal nuisance parameters $\xi_k \sim \mathcal{N}(0,1)$. We preserve asymmetric source variations and omit the collaborations' DY PDF uncertainties.
Splitting the sources into multiplicative relative modes ($k \in \mathcal{R}$) and additive modes in cross-section units ($k \in \mathcal{A}$), the default shifted prediction reads
\begin{equation}
  \mu_I(\mathbf{C}, \boldsymbol{\lambda}, \boldsymbol{\xi}, V)
  = M_I(\mathbf{C}, \boldsymbol{\lambda}, V)\,\exp\!\bigl[\delta_I(\boldsymbol{\xi})\bigr]
    + \sum_{k \in \mathcal{A}} \Delta_{Ik}\,\xi_k ~,
  \label{eq:gaussian-mu}
\end{equation}
where $\Delta_{Ik}$ is the $+1\sigma$ cross-section shift of bin $I$ from source $k$.
The multiplicative relative modes are built with a function $\delta_I(\boldsymbol{\xi})$ that reproduces exactly the $1\sigma^\pm_k$ asymmetric shifts for each source $k \in \mathcal{R}$ and interpolates continuously in between, see Eq.~\eqref{eq:asym-interp} in Appendix~\ref{app:atlas-lnu-run2} for its definition.

\subsection{Global likelihood and profiling}
\label{sec:stat-inference}

For any selection of independent counting and unfolded analyses to be combined, $\mathcal{D} = \mathcal{D}_{\mathrm{count}} \cup \mathcal{D}_{\mathrm{unfolded}}$, the global test statistic sums the corresponding data terms and Gaussian nuisance penalties:
\begin{equation}
  \chi^2(\mathbf{C}, \boldsymbol{\lambda}, \boldsymbol{\xi}, V)
  = \sum_{d \in \mathcal{D}_{\mathrm{count}}} \chi^{2,(d)}_{\mathrm{count}}
     + \sum_{d \in \mathcal{D}_{\mathrm{unfolded}}} \chi^{2,(d)}_{\mathrm{unfolded}}
 + \sum_{\alpha=1}^{N_{\mathrm{eig}}} \lambda_\alpha^2
     + \sum_{d \in \mathcal{D}} \sum_{k=1}^{N_{\mathrm{exp}}^{(d)}}
       \bigl(\xi_k^{(d)}\bigr)^2 ~.
  \label{eq:total-chi2}
\end{equation}
Here $\boldsymbol{\xi}^{(d)}$ denotes the experimental nuisance vector of dataset $d$.
Since no cross-analysis experimental correlations are published among these releases, the vectors $\boldsymbol{\xi}^{(d)}$ are treated as independent between datasets.
Instead, a single proton PDF vector $\boldsymbol{\lambda}$ enters the rescaling ratios $R_I$ of every dataset in $\mathcal{D}$, and its Gaussian penalty term is counted once.
If any of the CKM parameters are also allowed to float we add the corresponding split-Gaussian prior as in Eq.~\eqref{eq:ckm-prior}.

At each trial point $\mathbf{C}$ in Wilson-coefficient space (for a chosen quark basis and EFT truncation), we obtain the profiled statistic by minimising Eq.~\eqref{eq:total-chi2} over all enabled nuisance groups,
\begin{equation}
  \chi^2_{\mathrm{prof}}(\mathbf{C})
  = \min_{\boldsymbol{\lambda},\,\boldsymbol{\xi},\,\{V\}}
    \chi^2(\mathbf{C}, \boldsymbol{\lambda}, \boldsymbol{\xi}, V) ~,
  \qquad
  \Delta\chi^2(\mathbf{C})
  = \chi^2_{\mathrm{prof}}(\mathbf{C}) - \chi^2_{\mathrm{prof}}(\hat{\mathbf{C}}) ~,
  \label{eq:profile-chi2}
\end{equation}
where $\{V\}$ denotes the optional subset of floating CKM parameters.
Any disabled nuisance group is kept fixed at its nominal value ($\boldsymbol{\lambda} = \mathbf{0}$, $\boldsymbol{\xi} = \mathbf{0}$, or $V = V_{\mathrm{ref}}$), and $\hat{\mathbf{C}}$ minimises $\chi^2_{\mathrm{prof}}$ over the parameters of interest.
Confidence intervals and two-dimensional contours are determined from $\Delta\chi^2$ using Wilks' theorem~\cite{Wilks:1938dza}: for example, the asymptotic $68\%$ and $95\%$~CL thresholds are $\Delta\chi^2 = 1.00$ and $3.84$ in one dimension, and $\Delta\chi^2 = 2.30$ and $5.99$ in two dimensions.

\section{Public tool}
\label{sec:tool}

The framework developed in Sections~\ref{sec:framework} and~\ref{sec:statistics} is distributed as a self-contained public Python package, \dysmeftgithub.
It includes all seven dataset modules alongside the shared numerical SM inputs, precomputed mass-basis templates for both supported PDF sets, likelihood code, documentation, tests, and worked examples, so evaluating or profiling the global likelihood requires neither Monte Carlo event generation nor a local LHAPDF installation.

Internally, \texttt{dysmeft} separates the expensive cross-section integration (performed offline once per analysis and PDF set) from the weak-basis SMEFT matching and statistical evaluation (performed at runtime).
Each analysis resides in its own folder under \texttt{data/<analysis\_id>/} containing five files:
\begin{itemize}
  \item \texttt{card.yaml}: machine-readable metadata declaring the analysis identifier, publication and HEPData references, centre-of-mass energy, channel type (\texttt{nc} or \texttt{cc}), likelihood type (\texttt{poisson} or \texttt{gaussian}), overlap group, bin ordering, list of modelling approximations, and SHA-256 checksums of the bundled numerical archives;
  \item \texttt{yields.npz} (counting searches) or \texttt{measurements.npz} (unfolded measurements): observed data, nominal DY and non-DY expectations, and the published covariance matrix or process-resolved systematic response arrays;
  \item \texttt{PDF4LHC21\_40.npz} and \texttt{CT18NNLO\_sym.npz}: signed bin-by-bin template matrices ($S^{I}_{AB}$, $\tilde{L}^{I}_{a,AB}$, and $\tilde{Q}^{I}_{ab,AB}$) stored in mass-basis contact coordinates, with CKM factors stripped per initial quark pair in CC channels, any reference-dependent folded DY theory responses, and SHA-256 fingerprints of the source LHAPDF grids;
  \item \texttt{README.md}: a self-contained guide describing the data sources, binning, array conventions, uncertainty model, approximations, and a minimal consistency check against the installed files.
\end{itemize}
Shared SM constants and PDG CKM parameters (with their marginal uncertainties) are stored in \texttt{config/sm\_inputs.yaml}, while \texttt{config/likelihood\_card.yaml} holds the default combination settings.
No flavour symmetry is hardcoded anywhere in the core or templates. Any model or flavour hypothesis is imposed solely when mapping scan parameters onto \texttt{Coefficients}.
All numerical evaluations run in double-precision (\texttt{float64}) JAX, providing exact automatic differentiation for nuisance profiling and optional outer CKM minimisation.

\begin{table}[tbp]
  \centering
  \footnotesize
  \renewcommand{\arraystretch}{1.18}
  \setlength{\tabcolsep}{0pt}
  \begin{tabular*}{\textwidth}{@{\extracolsep{\fill}}lll@{}}
    \toprule
    Field & Allowed values (default) & Role \\
    \midrule
    \texttt{basis} & \texttt{"down"}, \texttt{"up"} (req.) &
      Quark-doublet alignment in the Warsaw basis \\
    \texttt{analyses} & Tuple of IDs (all seven) &
      Non-overlapping subset of datasets to combine \\
    \texttt{pdf\_set} & \texttt{"PDF4LHC21\_40"}, \texttt{"CT18NNLO\_sym"} &
      Shared PDF Hessian (def.\ \texttt{PDF4LHC21\_40}) \\
    \texttt{eft\_terms} & \texttt{"quadratic"}, \texttt{"linear"} &
      $|\mathcal{A}_{\mathrm{SM}}+\mathcal{A}_6|^2$ (def.) or linear term only \\
    \texttt{profile\_pdf} & Boolean (\texttt{true}) &
      Profile shared $\boldsymbol{\lambda}$ or fix $\boldsymbol{\lambda}=\mathbf{0}$ \\
    \texttt{profile\_experimental} & Boolean (\texttt{true}) &
      Profile dataset nuisances $\boldsymbol{\xi}$ or fix $\boldsymbol{\xi}=\mathbf{0}$ \\
    \texttt{experimental\_model} & \texttt{"multiplicative"}, \texttt{"additive"} &
      Log-normal factor (def.) or additive SM shift \\
    \texttt{ckm} & Mapping / \texttt{CKMInputs} (PDG~2026) &
      Override $(\sin\theta_{12},\sin\theta_{13},\sin\theta_{23},\delta)$ \\
    \texttt{profile\_ckm} & Subset of CKM names (empty) &
      CKM parameters profiled via Eq.~\eqref{eq:ckm-prior} \\
    \texttt{ckm\_uncertainty} & Mapping (PDG~2026 marginal) &
      Prior widths for floated CKM parameters \\
    \bottomrule
  \end{tabular*}
  \caption{Configuration fields of the \texttt{dysmeft} likelihood card (\texttt{Card} / \texttt{likelihood\_card.yaml}).}
  \label{tab:card-options}
\end{table}

The package requires Python~3.11 or newer and installs via standard \texttt{pip} metadata, with lightweight core dependencies and optional extras for plotting (\texttt{plots}), Wilson-coefficient basis exchange (\texttt{wcxf}), and the test suite (\texttt{test}).
Table~\ref{tab:card-options} summarises the likelihood card fields.
The Python API requires the quark basis explicitly and exposes fixed-nuisance evaluation (\texttt{evaluate}), full nuisance profiling (\texttt{profile}), single- and two-coefficient scans (\texttt{scan\_1d}, \texttt{scan\_2d}, supporting both real and imaginary parts), and arbitrary affine one- and two-dimensional scans (\texttt{scan\_line}, \texttt{scan\_plane}) for correlated directions such as universal oblique parameters or flavour-symmetric combinations.
With fixed CKM parameters, affine scans reconstruct the signed bin kernels from three template evaluations per line or six per plane and check the quadratic interpolation at two further points.
If the CKM parameters float, we recompute the kernels at each trial value.
The \texttt{scan\_plane} routine can enlarge the scan window and recheck the minimum and selected contour vertices with fresh Warsaw-basis nuisance fits.
A companion module, \texttt{dysmeft.plots}, renders saved scan outputs without refitting.

For WCxf import and export~\cite{Aebischer:2017ugx}, the \texttt{Coefficients} class maps \texttt{basis="down"} to \texttt{"Warsaw"} and \texttt{basis="up"} to \texttt{"Warsaw up"}.
It converts between $\mathrm{GeV}^{-2}$ (WCxf) and $\mathrm{TeV}^{-2}$ (\texttt{dysmeft}) while preserving the input scale.
Any running to $2~\mathrm{TeV}$ must be performed separately, for example with \texttt{wilson}~\cite{Aebischer:2018bkb}.

The package also provides a \texttt{dysmeft} command-line interface to list and inspect the available datasets and Wilson coefficients, evaluate or profile the likelihood at a given point, and run one- or two-dimensional coefficient scans directly from the shell, with all output formatted as JSON. A detailed guide of included commands and options is available in the package documentation.
Every evaluation, profile fit, and scan also returns a \texttt{metadata} entry so that any output can be traced back to its inputs.
Extensive documentation and YAML cards allow both human users and AI coding agents to have complete and unambiguous context without inspecting internal source code.
AI agents can be asked to download, install locally, and get acquainted with the package by providing them with this paper or a link to the GitHub repo. Then, they can be asked to derive the desired result using the provided likelihoods, such as, for example, 1D or 2D constraints for any given combination of SMEFT coefficients using any subset of analyses. This has been tested successfully with many of the large AI models, but it has been proven sufficient to use the much smaller local models such as Qwen4~35B and Muse Glimmer 1.5.

\section{Illustrative phenomenological results}
\label{sec:examples}

To illustrate the capabilities of \dysmeft and the interplay among Drell--Yan channels, we present four examples based on the self-contained scripts shipped in the \texttt{examples/} directory of the public distribution. An exception is the detailed study of the CMS Run 2 dielectron excess: while the $\Delta \chi^2$ plot can be recovered from the public tool, the dedicated study in terms of a constructive $LL$ contact-interaction requires a dedicated fit of ATLAS data.
All these analyses are performed in the down-aligned flavour basis and include both linear and quadratic dimension-six terms.
The default PDF set, PDF4LHC21\_40, is used and the corresponding shared uncertainties are profiled, as well as dataset-specific experimental nuisances.
The CKM parameters remain fixed at their PDG~2026 central values.

\subsection{Universal oblique parameters \texorpdfstring{$(W, Y)$}{(W, Y)}}
\label{sec:ex-wy}

\begin{figure}[t]
  \centering
  \includegraphics[width=0.75\linewidth]{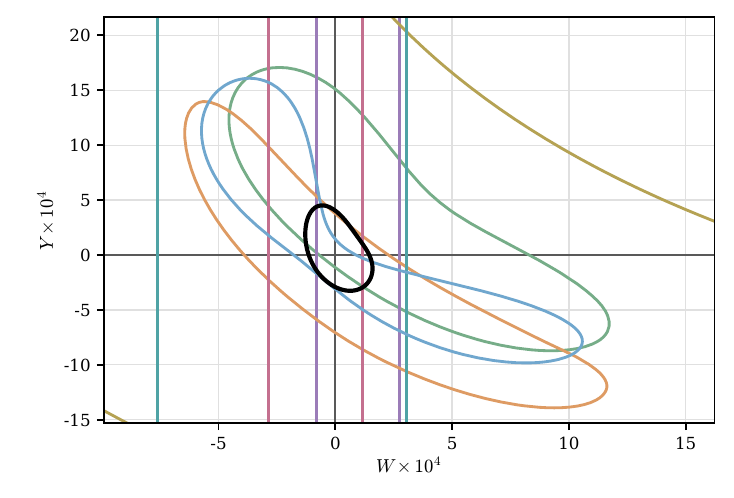}\\
  \includegraphics[scale=0.75]{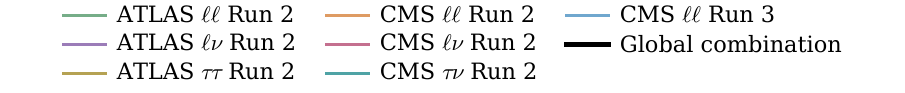}
  \caption{Observed $95\%$~CL contours in the $(W,Y)$ plane for each of the seven analyses and their global combination.}
  \label{fig:wy}
\end{figure}

Heavy flavour-universal new physics modifying the electroweak gauge-boson self-energies with a four-derivative term (dimension six) is described by the dimensionless oblique parameters $W$ and $Y$~\cite{Barbieri:2004qk}.
These two parameters contribute to high-mass DY tails with energy-growing terms \cite{Farina:2016rws} and, in the Warsaw basis, they map onto generation-diagonal, flavour-universal coefficients ($p, i \in \{1,2,3\}$) as
\begin{equation}
  C_{\ell q}^{(3)[ppii]} = -\frac{g^2 W}{4 m_W^2} ~,
  \qquad
  C_{ff'}^{[ppii]} = -\frac{g'^2 Y}{m_W^2}\, h_f h_{f'} ~,
  \label{eq:wy-matching}
\end{equation}
where $g'^2 = g^2 s_W^2/(1-s_W^2)$, $m_W$ is expressed in $\mathrm{TeV}$, and the second relation applies to $O_{\ell q}^{(1)}$, $O_{\ell u}$, $O_{\ell d}$, $O_{eu}$, and $O_{ed}$ (and with transposed index pairs, $C_{qe}^{[iipp]}$, for $O_{qe}$), with hypercharges $h_\ell = -1/2$, $h_e = -1$, $h_q = 1/6$, $h_u = 2/3$, and $h_d = -1/3$.
Figure~\ref{fig:wy} displays the observed $95\%$~CL contours for each of the seven individual analyses (coloured curves) alongside their global combination (thick black curve), computed with \texttt{scan\_plane}.

Figure~\ref{fig:wy} shows the complementarity between NC and CC tails.
The three light-lepton NC searches enclose elongated diagonal contours, with a weakly constrained direction oriented roughly along $W + Y \approx 0$, whereas \ATLAStautauRunII is much less sensitive.
Since $Y$ couples exclusively to hypercharge currents that do not mediate $W$-boson exchange, all three CC analyses are strictly flat in $Y$ and yield vertical bands in $W$, with \ATLASlnuRunII and \CMSlnuRunII slicing directly across the NC degeneracy and \CMStaunuRunII forming a broader band.
Combining all seven datasets lifts the diagonal NC direction and leaves a compact allowed region centred closely on the SM.

\subsection{Lepton-flavour-universal singlet and triplet operators}
\label{sec:ex-lfu}

\begin{figure}[tbp]
  \centering
    \includegraphics[width=0.8\linewidth]{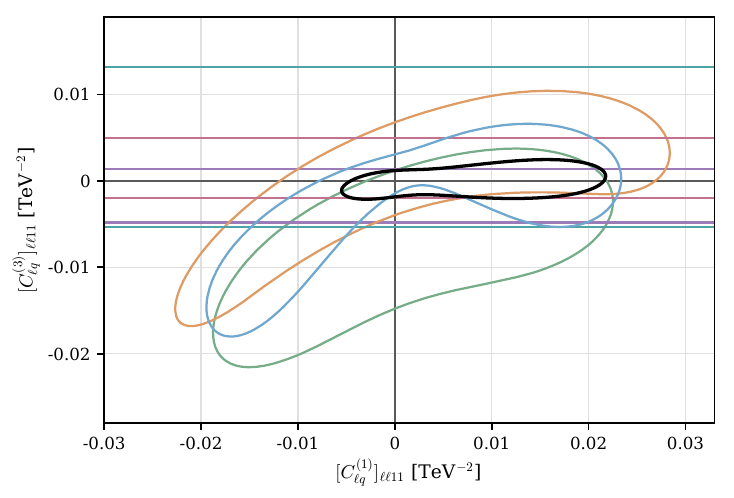}
  \includegraphics[scale=0.75]{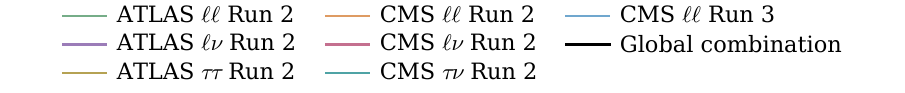}
  \caption{Observed lepton-flavour-universal singlet--triplet $95\%$~CL contours for the seven analyses and their global combination.}
  \label{fig:lfu}
\end{figure}

The second example varies two independent real Warsaw-basis coefficients coupled to first-generation left-handed quarks equally across all three lepton flavours, $C_{\ell q}^{(1)[\ell\ell 11]}$ and $C_{\ell q}^{(3)[\ell\ell 11]}$.
Figure~\ref{fig:lfu} shows the resulting observed $95\%$~CL contours for the individual analyses together with the seven-analysis global combination.

In the down basis, down-type NC production probes $C_{\ell q}^{(1)} + C_{\ell q}^{(3)}$ whereas up-type NC production probes $C_{\ell q}^{(1)} - C_{\ell q}^{(3)}$ (up to the CKM rotation of $u_L$), leaving broad, tilted loops for the three light-lepton NC searches (the \ATLAStautauRunII boundary lies outside the plotted window).
Instead, CC production depends solely on the electroweak triplet $C_{\ell q}^{(3)[\ell\ell 11]}$ and selects horizontal bands, tightest for \ATLASlnuRunII and \CMSlnuRunII.
In the combined fit we profile the common PDF directions jointly with the experimental nuisances of all seven analyses.
The combination constrains $C_{\ell q}^{(3)[\ell\ell 11]}$ tightly around zero and narrows the allowed region in both directions.
The SM lies inside the combined $95\%$~CL contour.

\subsection{Third-generation singlet--triplet and scalar--tensor fits}
\label{sec:ex-tau}

\begin{figure}[t]
  \centering
  \includegraphics{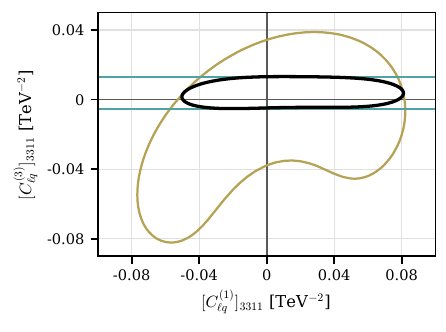}\hfill
  \includegraphics{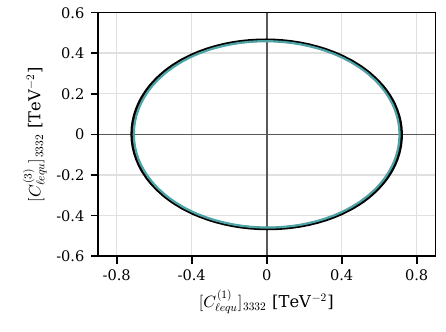}\par\smallskip
  \includegraphics[scale=0.8]{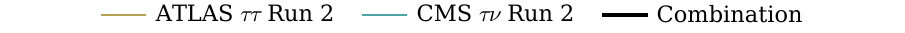}
  \caption{Observed $95\%$~CL contours from the two $\tau$ analyses and their combination.
  The left panel shows the first-generation quark singlet--triplet plane and the right panel the $bc\tau\nu$ scalar--tensor plane.}
  \label{fig:tau-rdst}
\end{figure}

To illustrate how \texttt{dysmeft} operates on a dedicated subset of datasets, Fig.~\ref{fig:tau-rdst} combines only \ATLAStautauRunII and \CMStaunuRunII in two third-generation operator planes.

In the left panel (\texttt{TAU} example), we vary the real coefficients $C_{\ell q}^{(1)[3311]}$ and $C_{\ell q}^{(3)[3311]}$ coupling $\tau$ leptons to first-generation left-handed quarks.
\ATLAStautauRunII closes the allowed region in both directions, whereas \CMStaunuRunII is sensitive only to the triplet operator and imposes a substantially narrower horizontal band.
Their combination preserves the tight CC bound on $C_{\ell q}^{(3)[3311]}$ while using the NC measurement to close the singlet direction $C_{\ell q}^{(1)[3311]}$, leaving the SM well within the $95\%$~CL region.

In the right panel (\texttt{RD\_ST} example), we vary the real scalar and tensor coefficients $C_{\ell equ}^{(1)[3332]}$ and $C_{\ell equ}^{(3)[3332]}$, which contribute directly to $b \to c\tau^-\bar\nu_\tau$ transitions and test heavy new-physics explanations of $R(D^{(\ast)})$ measurements~\cite{Greljo:2018tzh}.
In the down basis these operators induce $b\bar c \to \tau^-\bar\nu_\tau$ and its charge conjugate without CKM suppression, whereas the NC amplitudes for $c\bar c \to \tau^+\tau^-$ and $u\bar c \to \tau^+\tau^-$ are suppressed by $V_{cb}$ and $V_{ub}$, respectively.
Consequently, \CMStaunuRunII provides virtually the entire bound: the \ATLAStautauRunII boundary lies far outside the plotted window, and the combined contour nearly overlaps the CC-only ellipse.
Because scalar and tensor amplitudes do not interfere with the massless SM, the likelihood is invariant under the simultaneous sign flip $(C_{\ell equ}^{(1)[3332]}, C_{\ell equ}^{(3)[3332]}) \to (-C_{\ell equ}^{(1)[3332]}, -C_{\ell equ}^{(3)[3332]})$, producing an origin-symmetric allowed region (with two degenerate minima) that contains the SM.
As noted in Section~\ref{sec:bin-rescaling}, these constraints hold at $\mu_0 = 2~\mathrm{TeV}$; when evolved down to $\mu = m_b$ for low-energy $b \to c\tau^-\bar\nu_\tau$ comparisons, QCD renormalisation-group running enhances the scalar coupling and suppresses the tensor one~\cite{Gonzalez-Alonso:2017iyc}.

\subsection{High-mass dielectron spectra and comparison with ATLAS limits}
\label{sec:ex-ee}

\begin{figure}[t]
  \centering
  \includegraphics{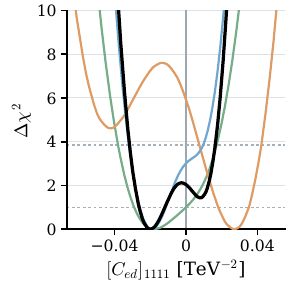}\hfill
  \includegraphics{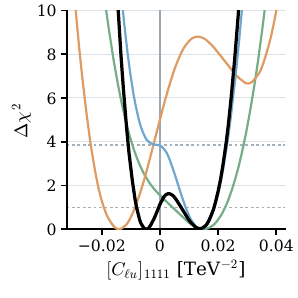}\hfill
  \includegraphics{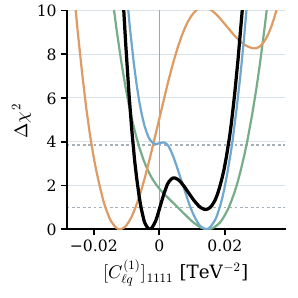}\par\smallskip
  \includegraphics[scale=0.8]{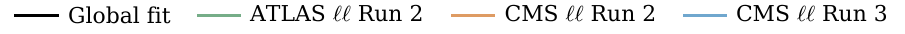}
  \caption{Observed one-parameter profiled $\Delta\chi^2$ curves for $C_{ed}^{[1111]}$ (left), $C_{\ell u}^{[1111]}$ (centre), and $C_{\ell q}^{(1)[1111]}$ (right) from the three standalone dilepton analyses and the five-analysis light-lepton combination.
  Horizontal dotted lines mark the asymptotic $68\%$ and $95\%$~CL thresholds.}
  \label{fig:ee-profiles}
\end{figure}

As a fourth example, we compare the high-mass dielectron excess in \CMSllRunII with the spectra from \ATLASllRunII and \CMSllRunIII.
We scan the $26$ Warsaw coefficients with two electron indices and flavour-diagonal quark indices, varying one real coefficient at a time.
In each dilepton analysis we retain the $\mu^+\mu^-$ bins alongside the $e^+e^-$ bins to constrain shared experimental and PDF nuisances.
The global fit combines these three analyses with \ATLASlnuRunII and \CMSlnuRunII, which further constrain the proton PDFs even for purely neutral-current operators.
We then compare our full-spectrum fits with the published ATLAS contact-interaction limits.

Figure~\ref{fig:ee-profiles} shows the resulting profiled $\Delta\chi^2$ curves for three representative first-generation operators: $C_{ed}^{[1111]}$, $C_{\ell u}^{[1111]}$, and $C_{\ell q}^{(1)[1111]}$ (plots for all remaining flavour-diagonal electron coefficients are in \texttt{examples/ee\_operators/}).
Each $\Delta \chi^2$ curve is offset to its own minimum.

In \CMSllRunII{} (orange curves), $34$ dielectron events were observed between $1.9$ and $3.5~\mathrm{TeV}$, compared with a nominal SM prediction of $20.6$ events.
This excess drives the preference for nonzero coefficients in all three panels, with $\Delta\chi^2_{\mathrm{SM}}$ ranging from $5.0$ to $5.9$, above the $95\%$~CL threshold.
In each panel, \ATLASllRunII and \CMSllRunIII prefer the \emph{opposite} sign, with smaller values of $\Delta\chi^2_{\mathrm{SM}}$ than \CMSllRunII.
The same sign opposition between \CMSllRunII on one side and \ATLASllRunII and \CMSllRunIII on the other holds also for the other first-generation $e^+e^-$ vector coefficients.
In the global fit, these opposing pulls partially offset one another, yielding two competing local minima.
In all three panels, and for all $26$ scanned electron coefficients, the SM lies inside the combined $95\%$~CL interval.

\begin{figure}[tbp]
  \centering
  \includegraphics[width=0.85\linewidth,trim=0 12bp 0 0,clip]{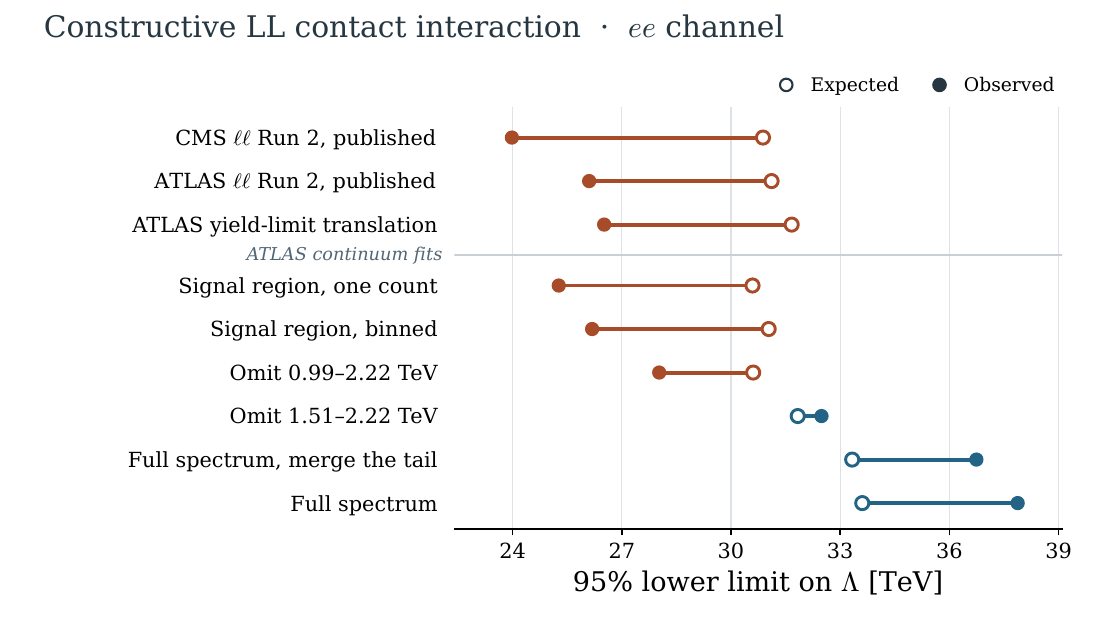}
  \caption{Observed and expected $95\%$ lower limits on $\Lambda$ for the constructive $LL$ dielectron interaction.
  The first two rows show the published \href{https://doi.org/10.17182/hepdata.101186.v2/t30}{CMS} (Bayesian) and \href{https://doi.org/10.17182/hepdata.94786.v1/t3}{ATLAS} ($\mathrm{CL}_s$) limits.
  In the third we convert the \href{https://doi.org/10.17182/hepdata.94786.v1/t2}{ATLAS event limits} to bounds on $\Lambda$ using our folded signal yields (Fig.~\ref{fig:atlas-ll-run2-sr}).
  The six continuum fits use fixed-sign asymptotic $\mathrm{CL}_s$ with SM Asimov expectations.
  In the rows labelled ``Signal region'' the EFT contribution enters only above $2.22~\mathrm{TeV}$.}
  \label{fig:ee-ll-limits}
\end{figure}

In Run~3, CMS observed $48$ dielectron events between $1.9$ and $3.4~\mathrm{TeV}$ and $2$ between $3.4$ and $6~\mathrm{TeV}$, compared with nominal SM predictions of $52.9$ and $1.18$ events, respectively.
The highest-mass event, at $5.216~\mathrm{TeV}$, falls in a bin where only $0.011$ events are expected in the SM.
In all three panels, the preferred sign gives destructive interference with the SM, suppressing the spectrum at intermediate masses, where CMS also observes a deficit below $1.9~\mathrm{TeV}$ ($123$ events against $138$ expected between $1.5$ and $1.9~\mathrm{TeV}$).
At higher masses the squared contact amplitude grows faster than the interference relative to the SM and produces an enhancement in the tail.
The opposite sign would enhance the spectrum in both regions.
Removing the bin containing the $5.216~\mathrm{TeV}$ event and refitting reduces $\Delta\chi^2_{\mathrm{SM}}$ from $3.0$--$3.9$ to $1.0$--$1.1$, without changing the preferred signs.

In its Run~2 search for constructively interfering contact interactions~\cite{ATLAS:2020yat}, ATLAS observed $19$ dielectron events between $2.20$ and $6~\mathrm{TeV}$ against a background of $12.35\pm1.85$ extrapolated from the $0.28$--$2.20~\mathrm{TeV}$ control region (\href{https://doi.org/10.17182/hepdata.94786.v1/t1}{HEPData Table~1}).
Of these events, $17$ lie between $2.22$ and $2.79~\mathrm{TeV}$ and $2$ above $2.79~\mathrm{TeV}$, compared with our nominal SM predictions of $11.5$ and $3.45$, respectively.
Just below the excess, between $1.90$ and $2.22~\mathrm{TeV}$, ATLAS observed $12$ events against $21.1$ expected (Fig.~\ref{fig:atlas-ll-run2-spectrum}).

ATLAS tests for a signal with the integrated count above $2.20~\mathrm{TeV}$, allowing for possible signal contamination in the control region.
The excess thus leads to weaker limits than expected for all four chiralities, as in \CMSllRunII~\cite{CMS:2021ctt}.
To isolate the effect of the lower-mass data, we compare the two fits in Fig.~\ref{fig:ee-ll-limits} that retain a single count above $2.22~\mathrm{TeV}$, the first bin edge above the ATLAS threshold.
In both fits we use our approximate likelihood for the ATLAS dielectron spectrum (Appendix~\ref{app:atlas-ll-run2}) and a constructive $LL$ coupling $-4\pi/\Lambda^2$ common to all five quark flavours.
If the lower bins constrain only the nuisances, we obtain $\Lambda>25.3~\mathrm{TeV}$ ($30.6~\mathrm{TeV}$ expected).
The constructive interaction favoured by the excess also raises the yield below threshold, where the SM prediction already exceeds the data.
When we include its contribution there and refit the nuisances, the deficit outweighs the excess and the limit rises to $36.7~\mathrm{TeV}$ ($33.3~\mathrm{TeV}$ expected).
Resolving the tail into mass bins shifts each observed limit by only about $1~\mathrm{TeV}$, whereas omitting the bins between $0.99$ and $2.22~\mathrm{TeV}$ brings the observed limit back below expectation.

With either sign allowed, the fits in Fig.~\ref{fig:ee-profiles} can accommodate both fluctuations.
At all three \ATLASllRunII best fits, destructive interference suppresses the intermediate-mass spectrum while the quadratic term gives a net increase in the integrated yield above $2.22~\mathrm{TeV}$.
Restricting the EFT contribution to the binned ATLAS signal region recovers the \CMSllRunII signs for all seven first-generation vector coefficients.

\FloatBarrier

\section{Conclusion}
\label{sec:conclusion}

We have presented DYSMEFT, a public global SMEFT likelihood combining seven non-overlapping ATLAS and CMS high-mass Drell--Yan analyses across NC and CC final states involving electrons, muons, and $\tau$ leptons, see Table~\ref{tab:datasets}, distributed as the self-contained Python package \dysmeft.
Precomputing leading-order cross-section templates using contact interactions in the mass basis removes any built-in flavour assumption.
During evaluation, the package maps arbitrary complex Wilson coefficients of all ten tree-level dimension-six semileptonic Warsaw-basis classes (including quark- and lepton-flavour-violating coefficients) in either the up- or down-aligned left-handed quark-doublet basis, using the unitary CKM matrix with optional profiling of its four PDG parameters.
Both linear-plus-quadratic (default) and linear-only truncations are supported.
Proton structure uncertainties enter through a single shared Hessian nuisance vector for either PDF4LHC21\_40 or symmetrised CT18NNLO, neither of which contains $13$ or $13.6~\mathrm{TeV}$ DY data.
The hadronic cross section computation retains the complete quadratic PDF variations and all mixed PDF--SMEFT terms.
Including all the required data, cross-section templates, WCxf interoperability, provenance metadata, a JSON command-line interface, and explicit per-dataset documentation, the package supports both interactive use and AI-agent analyses without requiring external event generators or PDF libraries at runtime.
As illustrated in Section~\ref{sec:examples}, combining NC and CC channels breaks electroweak singlet--triplet and $(W,Y)$ degeneracies, dedicated subsets isolate third-generation $\tau$ couplings, and full-spectrum continuum fits resolve why \ATLASllRunII prefers opposite first-generation electron-quark coefficient signs to \CMSllRunII, despite reporting weaker-than-expected single-region constructive contact limits.

Since each dataset ships as an isolated module, the framework can be extended without changing the likelihood core.
Natural additions for subsequent releases are dedicated LFV NC searches ($e\mu$, $e\tau$, $\mu\tau$), analyses with $b$-tagged categories to improve the sensitivity to third-generation quarks, and published Run~3 analyses to replace the preliminary \CMSllRunIII spectrum and add other ATLAS and CMS Run~3 results.

\subsection{Wishlist for experimental data releases}
\label{sec:wishlist}

Implementing and validating the seven recasts in Appendix~\ref{app:experiments} was most direct where the public HEPData record supplied full machine-readable inputs and separated uncertainties (as in the unfolded \ATLASlnuRunII measurement).
Conversely, nearly all non-intrinsic approximations in our modules arose from information absent from the public records rather than from limitations of the recast method itself.
The following items summarise what, if provided routinely on HEPData alongside future high-mass DY publications (and preliminary Run~3 notes once figures are released, as for \CMSllRunIII), would enable faster and more precise global reinterpretations (in line with the community recommendations of Refs.~\cite{LHCReinterpretationForum:2020xtr,Cranmer:2021urp}):

\begin{itemize}
  \item \emph{Tabulated per-process SM predictions, bin edges, and overflow conventions.} Supply exact machine-readable tables of the observed data and every simulated or data-driven SM background component with explicit numerical bin edges (rather than ordinal labels as in HEPData Table~26 of \CMSlnuRunII), matching the exact per-year or per-category binning of the statistical model (in \CMStaunuRunII the process composition is tabulated only for the three-year sum).
  In five of our seven modules, part or all of the DY-versus-background split had to be extracted from vector-graphic stacked plots, running into vertical plotting floors in the sparse multi-TeV tail, as in all $\ell\ell$ analyses.
  Separate processes that scale differently from prompt $q\bar{q}$ DY under semileptonic operators, in particular photon-induced $\ell^+\ell^-$, $\tau\to\ell$ feed-down, and NC DY inside CC searches, and state explicitly whether the terminal bin includes overflow (undocumented in the auxiliary continuum spectra of \ATLASllRunII).

  \item \emph{Signed, source- and process-resolved systematics with PDF uncertainties isolated.} Publish systematic variations decomposed by individual nuisance source and by physics process rather than only as a summed background covariance (as in \CMSllRunII and \CMStaunuRunII), so that fractional uncertainties on the DY process follow EFT deformations consistently.
  Isolate the DY PDF uncertainty from experimental and remaining theory sources, specifying the PDF set and prescription used, so global fits can replace it with one shared proton PDF set without double counting.
  Provide \emph{signed} bin-by-bin shifts, with separate upward and downward columns when asymmetric, rather than unsigned magnitudes, which erase anti-correlations from shape migrations (\ATLAStautauRunII), verify numerical agreement across companion HEPData tables and plotted figures (avoiding discrepancies such as the diagonal mismatch between Tables~37 and~39 of \CMSllRunII or the curve offset in Figure~6 of \ATLAStautauRunII), and include bin-to-bin statistical covariance matrices for unfolded measurements (omitted in \ATLASlnuRunII).
  Releasing the complete binned statistical workspace directly (e.g.\ as a HistFactory/pyhf JSON or Combine file) removes remaining ambiguity in the likelihood construction.

  \item \emph{Detector responses and differential binning preserving tail, angular, and charge information.} For reconstructed counting analyses, tabulate conditional selection efficiencies and truth-to-reconstructed migration matrices per detector category across the full truth mass range populating the tail, including asymmetric high-momentum resolution tails for dimuons (needed for \ATLASllRunII) and muon $m_T$ resolution (absent for \CMSlnuRunII).
  Where acceptance depends on lepton chirality or spin, notably hadronic $\tau$ decays and scalar or tensor currents, publish chirality-separated efficiencies or particle-level unfolded spectra rather than requiring spin-$1$ DY efficiencies to be transferred.
  Finally, retain fine differential spectra across the multi-TeV tail (instead of relying solely on single-bin integrated signal regions, as in the official non-resonant limits of \ATLASllRunII), keep forward--backward angular binning such as the sign of the Collins--Soper angle (\CMSllRunII), preserve lepton-charge separation in CC analyses (as in \ATLASlnuRunII; summed in \CMSlnuRunII and \CMStaunuRunII), and extend differential binning to higher mass before the terminal overflow bin in unfolded $\tau\tau$ measurements (above $635~\mathrm{GeV}$ in \ATLAStautauRunII).

  \item \emph{Self-contained EFT validation benchmarks.} Include at least one representative SMEFT or contact-interaction benchmark, both observed and median expected limits or profiled $\Delta\chi^2$ curves, evaluated on the exact same published binning and fiducial selection, specifying the operator normalisation, sign convention relative to the SM, reference renormalisation scale $\mu_0$, EFT truncation (linear or linear-plus-quadratic), signal PDF set, factorisation scale, generator and model setup, and statistical test or prior.
  Supplementing the limits with a table of expected signal yields per bin at a handful of benchmark coupling values separates differences in hard amplitudes, PDFs, or detector efficiency from differences in the statistical model (avoiding the unresolved model-definition ambiguities encountered in \CMStaunuRunII, the mismatch between unfolded and detector-level $b$-tag selections in \ATLAStautauRunII, and the absence of a continuum EFT benchmark in \CMSllRunIII).
\end{itemize}

\section*{Acknowledgments}

DM thanks the organisers of the \href{https://indico.ijclab.in2p3.fr/event/14191/}{Flavor@LHC Workshop} (Orsay, France) for the interesting discussions and for the invitation to give a talk, the preparation of which spurred the idea for this work.
DM also acknowledges Anthropic, Google, and OpenAI for providing access to their AI models via dedicated plans for scientists, which enabled the concurrent use of several models.

\subsection*{AI disclosure statement}

This project originated as an exploration of the capabilities of publicly available frontier AI models in recasting experimental LHC analyses for phenomenological studies, with the goal of building a useful, community-accessible tool. Accordingly, AI models played a central role throughout this work.

All recasts were performed using either OpenAI's GPT-6.2 Astra or Anthropic's Claude Fable 5.2, and were subsequently cross-reviewed by the other model as well as by Google's Gemini 4 Carbon. 
All results and AI-generated assessments were critically evaluated by the author, who made all final implementation decisions.
Each recast was validated as thoroughly as the publicly available experimental information allowed, using both internal consistency checks and published experimental benchmarks, as detailed in Appendix~\ref{app:experiments}.

The codebase and documentation of the public \dysmeft package were written entirely by these AI models. The manuscript itself was prepared iteratively: the author first wrote a detailed outline for each section, which the AI models expanded into an initial draft. The author then reviewed this draft and made extensive minor and major revisions. The author takes full responsibility for the content of this manuscript, as well as for all code and results presented.

\clearpage

\appendix
\numberwithin{equation}{section}

\input{theory_inputs}

\section{Experimental analyses}
\label{app:experiments}

The seven ATLAS and CMS datasets contribute 421 bins.
Table~\ref{tab:recast-checks} summarises the checks we could perform for each recast and the main limitations of the comparison with the experimental results.
Practical recommendations for future public data releases drawn from these recasts are collected in Section~\ref{sec:wishlist}.

\begin{table}[htbp]
  \centering
  \small
  \setlength{\tabcolsep}{4pt}
  \begin{tabular}{@{}l>{\raggedright\arraybackslash}p{0.36\linewidth}>{\raggedright\arraybackslash}p{0.37\linewidth}@{}}
    \toprule
    Analysis & Validation & Main limitation \\
    \midrule
    \CMSllRunII &
    $23/24$ observed and $22/24$ median expected limits on $\Lambda$ agree with CMS within $10\%$. &
    We increase the diagonal variances to match the published bin errors and infer the DY fractions. \\
    \addlinespace
    \ATLASllRunII &
    From the ATLAS event limits we recover all 32 single-flavour bounds on $\Lambda$ within $5\%$. &
    Lack of published correlated systematics for the continuum spectra, which are reconstructed from the available information. \\
    \addlinespace
    \CMSllRunIII &
    The bin counts agree with the ten individual event masses reported above $3~\mathrm{TeV}$. &
    The inferred continuum uncertainties can affect whether the $95\%$ interval includes the SM. \\
    \addlinespace
    \ATLASlnuRunII &
    The linear EFT excess in the two highest $m_T$ bins of the electron channel agrees with ATLAS within $0.6\%$. &
    Our $95\%$ intervals for $c_{\ell q}^{(3)}$ are $10$--$22\%$ narrower than those of ATLAS. \\
    \addlinespace
    \CMSlnuRunII &
    We reproduce the total background in each bin and check the signal against independent parton-level samples. &
    Our interval for the oblique parameter $W$ is wider and our expected $W'$ limits are stronger than those of CMS. \\
    \addlinespace
    \ATLAStautauRunII &
    With the ATLAS PDF uncertainty we recover the published SM goodness of fit ($p=0.78$). &
    The systematic shifts are unsigned and the ATLAS EFT fit uses a different observable at detector level. \\
    \addlinespace
    \CMStaunuRunII &
    With CMS efficiencies we recover the expected $W'$ limits at $1$ and $3~\mathrm{TeV}$ to about $4\%$ and $2\%$, respectively. &
    We do not reproduce the CMS limits on the scalar and tensor $cb\tau\nu$ couplings. \\
    \bottomrule
  \end{tabular}
  \caption{Selected summary of checks of the seven recasts.}
  \label{tab:recast-checks}
\end{table}

\input{analyses/CMS_ll_Run2}

\FloatBarrier

\input{analyses/ATLAS_ll_Run2}

\FloatBarrier

\input{analyses/CMS_ll_Run3}

\FloatBarrier

\input{analyses/ATLAS_lnu_Run2}

\FloatBarrier

\input{analyses/CMS_lnu_Run2}

\FloatBarrier

\input{analyses/ATLAS_tautau_Run2}

\FloatBarrier

\input{analyses/CMS_taunu_Run2}

\FloatBarrier

\bibliography{references}
\end{document}

%% file: theory_inputs.tex
\section{Theory inputs}
\label{app:theory}

\subsection{Electroweak parameters and quark mixing}
We evaluate the tree-level hard amplitudes in the $G_\mu$ scheme.
The electroweak inputs are the central values of the 2026 Review of Particle Physics~\cite{ParticleDataGroup:2026mpi},
\begin{align}
 G_F &= 1.1663785\times10^{-5}~\mathrm{GeV}^{-2}, &
 m_Z &= 91.1879~\mathrm{GeV}, & \Gamma_Z &= 2.4955~\mathrm{GeV}, \nonumber\\
 && m_W &= 80.3625~\mathrm{GeV}, & \Gamma_W &= 2.14~\mathrm{GeV}.
 \label{eq:ew-inputs}
\end{align}
They fix $v=(\sqrt{2}G_F)^{-1/2}$, $s_W^2=1-m_W^2/m_Z^2$, $g=2m_W/v$, and $\alpha_{G_\mu}=g^2s_W^2/(4\pi)$.
We use fixed widths in the $W$ and $Z$ propagators.

We take the unitary CKM matrix $V$ in the PDG convention, with up-type rows and down-type columns.
Writing $s_{ij}=\sin\theta_{ij}$, $c_{ij}=\cos\theta_{ij}$ and $z=e^{i\delta}$, this gives
\begin{equation}
 V=\begin{pmatrix}
 c_{12}c_{13} & s_{12}c_{13} & s_{13}z^*\\
 -s_{12}c_{23}-c_{12}s_{23}s_{13}z &
  c_{12}c_{23}-s_{12}s_{23}s_{13}z & s_{23}c_{13}\\
  s_{12}s_{23}-c_{12}c_{23}s_{13}z &
 -c_{12}s_{23}-s_{12}c_{23}s_{13}z & c_{23}c_{13}
 \end{pmatrix}.
 \label{eq:ckm}
\end{equation}
The global fit of the PDG review of quark mixing gives~\cite{ParticleDataGroup:2026mpi}
\begin{align}
 s_{12}&=0.22517\pm0.00068, &
 s_{13}&=0.003763^{+0.000088}_{-0.000083}, \nonumber\\
 s_{23}&=0.04189^{+0.00081}_{-0.00069}, &
 \delta&=(1.154\pm0.025)~\mathrm{rad}.
 \label{eq:ckm-inputs}
\end{align}
We treat these uncertainties as uncorrelated, since correlations are not provided by the PDG.
By default, the four CKM parameters $\boldsymbol{\eta} = (\sin\theta_{12}, \sin\theta_{13}, \sin\theta_{23}, \delta)$ are held fixed at the PDG global-fit central values $\eta_r^{(0)}$ defining $V_{\mathrm{ref}}$.
When any subset $\mathcal{I}_{\mathrm{CKM}}$ of these parameters is floated, each parameter receives an independent split-normal Gaussian penalty using the upper or lower PDG uncertainty $\sigma_r^\pm$ on the corresponding side of its central value,
\begin{equation}
  \chi^2_{\mathrm{CKM}}(V)
  = \sum_{r \in \mathcal{I}_{\mathrm{CKM}}}
    \left(\frac{\eta_r - \eta_r^{(0)}}{\sigma_r(\eta_r)}\right)^2 ~,
  \qquad
  \sigma_r(\eta_r) =
  \begin{cases}
    \sigma_r^+ ~, & \eta_r \ge \eta_r^{(0)} ~, \\
    \sigma_r^- ~, & \eta_r < \eta_r^{(0)} ~,
  \end{cases}
  \label{eq:ckm-prior}
\end{equation}
which is added to the global $\chi^2$ of Eq.~\eqref{eq:total-chi2}.
Because those low-energy constraints are much tighter than the sensitivity of high-mass DY data, floating the CKM parameters shifts SMEFT bounds only slightly, which is why they remain fixed by default.

The same CKM matrix enters the SM charged current and the SMEFT matching to the contact interactions in the mass basis.
Equation~\eqref{eq:bin-ratio} keeps $V_{\mathrm{ref}}$ at the central values even when $V$ varies.
We neglect possible SMEFT corrections to the low-energy observables entering the CKM fit.

\subsection{Contact interactions and tree-level matching}
\label{app:contacts}

In the following expressions $u,d,e$ denote mass-eigenstate Dirac spinors, with chiral projectors displayed explicitly.
To keep the quark-doublet basis arbitrary we introduce two unitary matrices $U_u,U_d$,
\begin{equation}
 q_s=\begin{pmatrix}(U_u)_{sj} \, u_{Lj}\\(U_d)_{si} \, d_{Li}\end{pmatrix},
 \qquad U_u^\dagger U_d=V .
 \label{eq:doublets}
\end{equation}
The down basis has $(U_u,U_d)=(V^\dagger,\mathbf 1)$ and the up basis has $(U_u,U_d)=(\mathbf 1,V)$.
The right-handed quarks are in their mass bases in both cases.
We contract all three weak generations before restricting the incoming mass eigenstates to $u,c$ and $d,s,b$.
For fixed lepton indices $p,r$, write $C_x$ for the quark matrix $(C_x)_{st}=C_x^{[prst]}$, except that $(C_{qe})_{st}=C_{qe}^{[stpr]}$.
Each matching expression below is a matrix equation whose $ij$ component multiplies the indicated current.
All contact coefficients $\varepsilon$ have units of $\mathrm{TeV}^{-2}$.

\paragraph{Neutral currents}
For $q_j\bar q_i\to e_p^- e_r^+$, with $q=u$ or $d$, the four vector contacts multiply
\begin{equation}
 \mathcal L_{\mathrm{NC}}^{V}=
 \sum_{q,p,r,i,j}\ \sum_{X,Y=L,R}
 \varepsilon_{XY}^{q,prij}
 (\bar e_p\gamma_\mu P_Y e_r)(\bar q_i\gamma^\mu P_X q_j).
 \label{eq:nc-vector}
\end{equation}
The first chirality index refers to the quark.
Suppressing $p,r,i,j$, the complete vector matching is
\begin{equation}
 \begin{array}{c|cc}
       & q=u & q=d\\ \hline
 \varepsilon_{LL}^{q}
   &U_u^\dagger(C_{\ell q}^{(1)}-C_{\ell q}^{(3)})U_u
   &U_d^\dagger(C_{\ell q}^{(1)}+C_{\ell q}^{(3)})U_d\\
 \varepsilon_{LR}^{q} & U_u^\dagger C_{qe}U_u & U_d^\dagger C_{qe}U_d\\
 \varepsilon_{RL}^{q} & C_{\ell u} & C_{\ell d}\\
 \varepsilon_{RR}^{q} & C_{eu} & C_{ed}
 \end{array}
 \label{eq:nc-vector-match}
\end{equation}
The scalar and tensor terms, summed over $p,r,i,j$, are
\begin{align}
 \mathcal L_{\mathrm{NC}}^{S,T}={}&
 (\bar e_p P_R e_r)
   \big[\varepsilon_S^{d}\,(\bar d_i P_L d_j)
       +\varepsilon_S^{u}\,(\bar u_i P_R u_j)\big] \nonumber\\
 &+\varepsilon_T^{u}\,(\bar e_p\sigma_{\mu\nu}P_R e_r)
                    (\bar u_i\sigma^{\mu\nu}P_R u_j)+\mathrm{h.c.},\\[2pt]
 \varepsilon_S^{d}={}& C_{\ell edq}U_d,\qquad
 \varepsilon_S^{u}=-U_u^\dagger C_{\ell equ}^{(1)},\qquad
 \varepsilon_T^{u}=-U_u^\dagger C_{\ell equ}^{(3)} .
 \label{eq:nc-scalar-match}
\end{align}
The relative minus sign for the up-quark terms follows from $\epsilon_{21}=-1$.
The conjugate scalar and tensor currents exchange the two flavour labels in each bilinear and reverse both projectors.
Their coefficients are the complex conjugates of the direct coefficients.

For flavour-diagonal external states the SM adds
\begin{equation}
 F^{q,\mathrm{SM}}_{XY}(\hat s)=
 \frac{e_{\mathrm{em}}^2 Q_qQ_e}{\hat s}
 +\frac{g^q_{ZX}g^e_{ZY}}{\hat s-m_Z^2+i m_Z\Gamma_Z},\qquad
 g^f_{ZX}=\frac{2m_Z}{v}(T^3_{fX}-Q_fs_W^2)
\end{equation}
to $\varepsilon^q_{XY}$, with $e_{\mathrm{em}}^2=4\pi\alpha_{G_\mu}$.
This fixes the sign of the SM--contact interference for the $+C_xO_x$ convention.

\paragraph{Charged currents}
For $u_j\bar d_i\to\nu_p e_r^+$ we take
\begin{align}
 \mathcal L_{\mathrm{CC}}={}&
 \varepsilon_V\,(\bar\nu_p\gamma_\mu P_L e_r)(\bar d_i\gamma^\mu P_L u_j)
 \nonumber\\
 &+(\bar\nu_p P_R e_r)
       \big[\varepsilon_{S_L}(\bar d_i P_L u_j)
           +\varepsilon_{S_R}(\bar d_i P_R u_j)\big] \nonumber\\
 &+\varepsilon_T\,(\bar\nu_p\sigma_{\mu\nu}P_R e_r)
                    (\bar d_i\sigma^{\mu\nu}P_R u_j)+\mathrm{h.c.}
 \label{eq:cc-lagrangian}
\end{align}
with the same implicit flavour sums.
Expanding the two doublets gives
\begin{align}
 \varepsilon_V &= 2U_d^\dagger C_{\ell q}^{(3)} U_u, &
 \varepsilon_{S_L}&=C_{\ell edq}U_u, \nonumber\\
 \varepsilon_{S_R}&=U_d^\dagger C_{\ell equ}^{(1)}, &
 \varepsilon_T&=U_d^\dagger C_{\ell equ}^{(3)} .
 \label{eq:cc-matching}
\end{align}
The SM adds $\delta_{pr} g^2 V_{ji}^*/[2(\hat s-m_W^2+i m_W\Gamma_W)]$ to $\varepsilon_V^{prij}$.
For $d_i\bar u_j\to e_r^-\bar\nu_p$ we conjugate the contacts and the CKM factor, keeping the same sign of the width in the propagator.
A charged-lepton bin sums probabilities over the three neutrino flavours.
Thus $p\ne r$ contributes to the rate even though it cannot interfere with the SM.
Summing over the unobserved neutrino states removes dependence on the PMNS matrix.

In the massless hard-scattering limit the scalar and tensor contacts also enter first at quadratic order.
Where their external flavours and chiralities coincide, the square includes $\operatorname{Re}(\varepsilon_S\varepsilon_T^*)$, with $S=S_R$ for the charged current.
Its angular dependence is odd in the cosine of the partonic scattering angle and can survive the fiducial cuts.
We retain this term and the full complex vector interference in the templates.

\subsection{Parton distribution functions and their posteriors}
\label{app:pdfs}

\begin{figure}[t]
  \centering
  \includegraphics[width=0.9\textwidth]{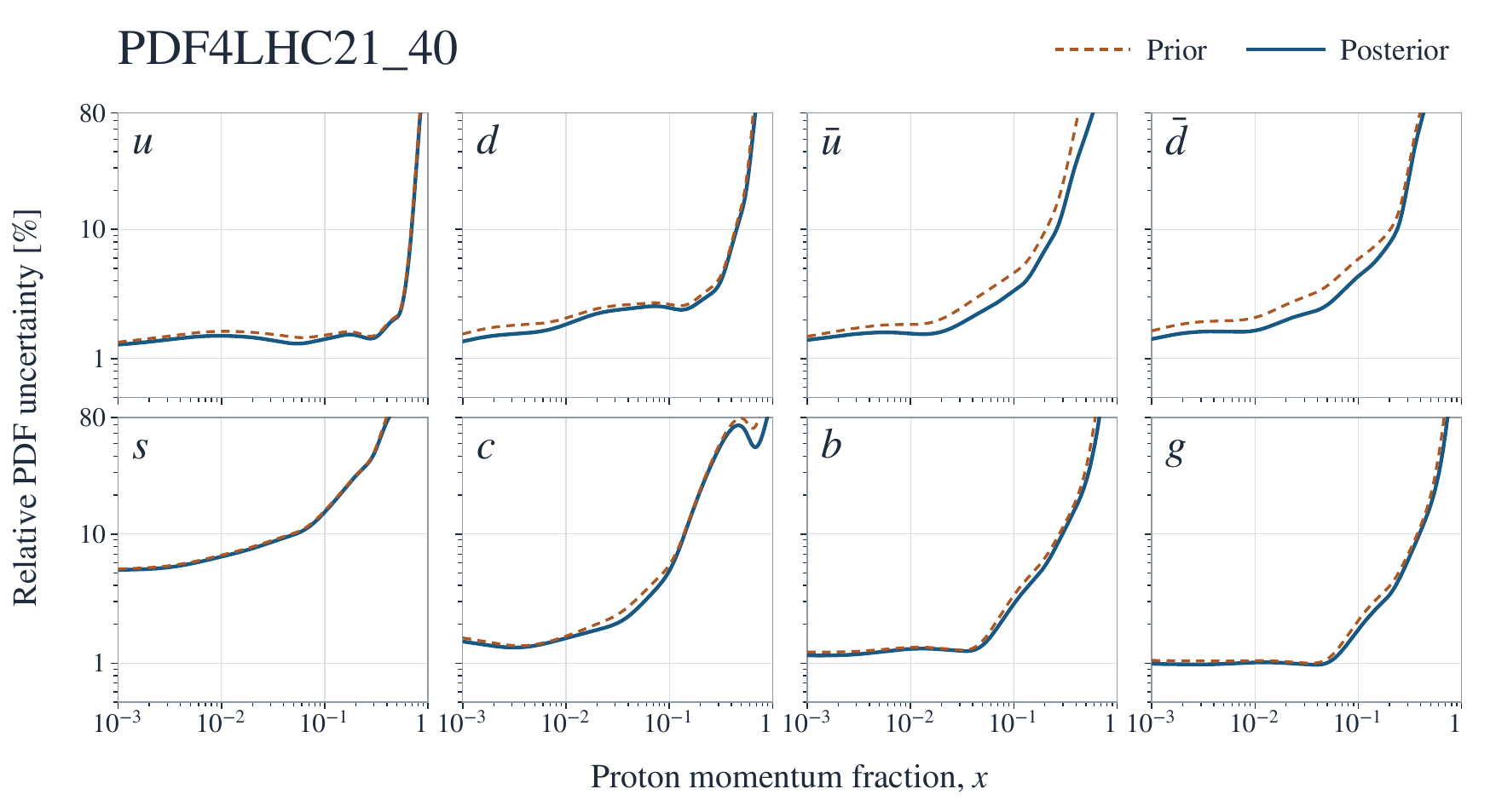}\\ 
  \includegraphics[width=0.9\textwidth]{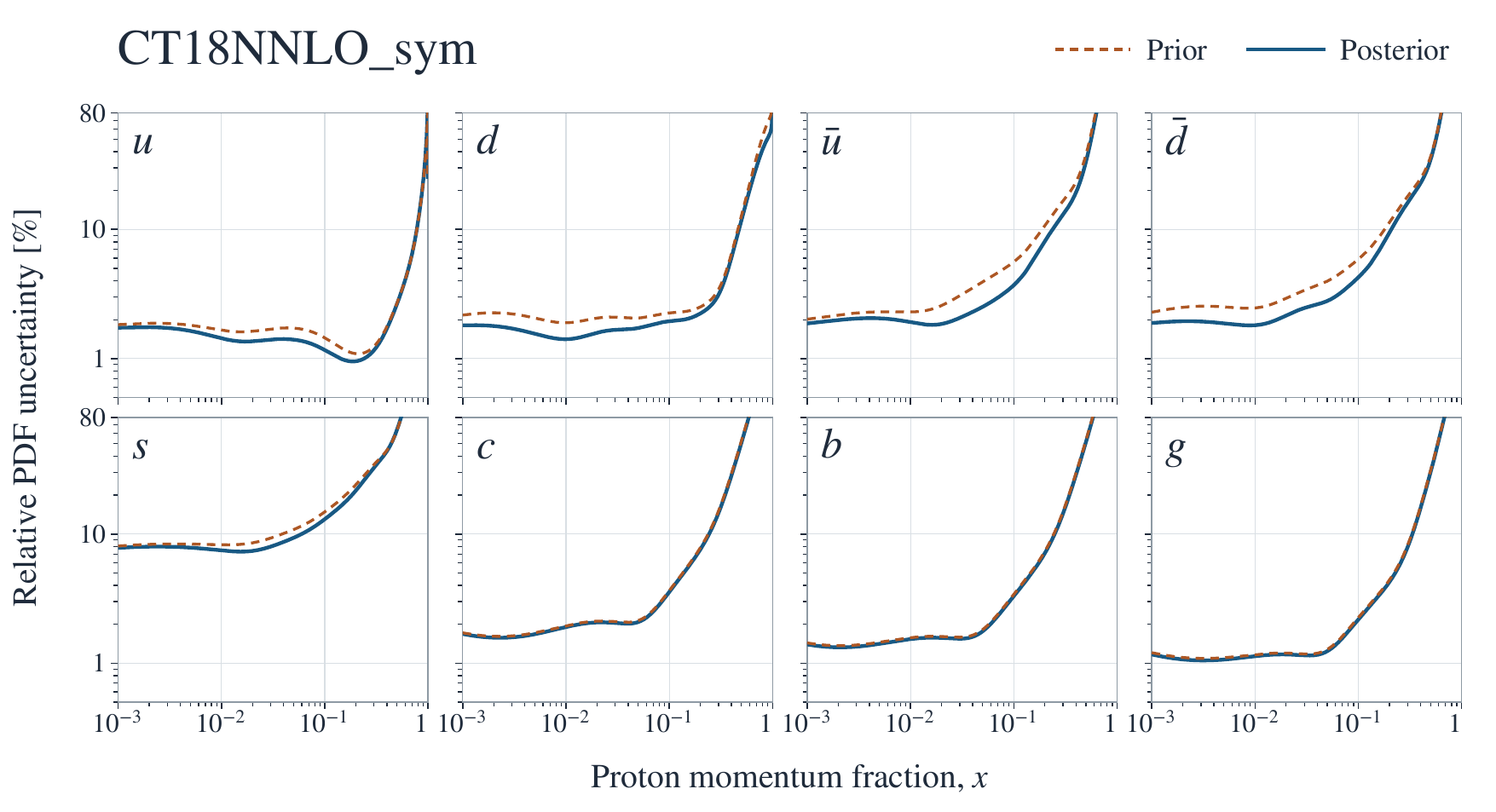}
  \caption{Prior (red dashed) and marginal SM posterior (blue solid) relative one-standard-deviation PDF uncertainties (in percent) at $Q = 1~\mathrm{TeV}$ for eight parton species in PDF4LHC21\_40 (top) and symmetrised CT18NNLO (bottom), computed via Eq.~\eqref{eq:pdf-rel-unc} from the combined observed fit to the five light-lepton DY datasets.}
  \label{fig:pdf-posterior}
\end{figure}

We use five-flavour PDFs from LHAPDF~\cite{Buckley:2014ana} at $\mu_F=\sqrt{\hat s}$.
Our central choice is the 40-direction symmetric Hessian set PDF4LHC21\_40~\cite{PDF4LHCWorkingGroup:2022cjn}.
The alternative uses the 29 eigenvector pairs of CT18NNLO~\cite{Hou:2019efy}.
Both sets use $\alpha_s(m_Z)=0.118$.
For a parton of species $p$, the fluctuation about its central density $f_p^{(0)}(x,\mu_F)$ is
\begin{equation}
 f_p(x,\mu_F;\boldsymbol{\lambda})=f_p^{(0)}(x,\mu_F)
       +\sum_{\alpha=1}^{N_{\mathrm{eig}}} \lambda_\alpha\,\delta f_p^{(\alpha)}(x,\mu_F).
 \label{eq:pdf-hessian}
\end{equation}
For PDF4LHC21\_40 ($N_{\mathrm{eig}}=40$) we take $\delta f_p^{(\alpha)}=f_p^{(\alpha)}-f_p^{(0)}$.
For CT18NNLO ($N_{\mathrm{eig}}=29$) we take $\delta f_p^{(\alpha)}=(f_p^{(\alpha)+}-f_p^{(\alpha)-})/(2\times1.645)$, symmetrising the pair and converting its 90\% interval to one Gaussian standard deviation.
A single penalty $\sum_{\alpha=1}^{N_{\mathrm{eig}}}\lambda_\alpha^2$ enters the combined $-2\ln\mathcal{L}$.
We integrate the product of the two beam densities in Eq.~\eqref{eq:pdf-hessian} for each SM, interference and squared-contact contribution.
The resulting rates include $\lambda_\alpha\lambda_\beta$ terms and all mixed PDF--EFT terms within the chosen truncation.
The charged-current integrals are evaluated for each mass-basis quark pair with its CKM factors stripped off.
Equations~\eqref{eq:nc-vector-match}, \eqref{eq:nc-scalar-match} and \eqref{eq:cc-matching} then allow the same integrals to be used for either choice of Warsaw flavour basis.

To illustrate the constraining power of the implemented data on the two PDF sets within the Hessian parametrisation, Fig.~\ref{fig:pdf-posterior} compares the prior and posterior relative one-standard-deviation uncertainties at $Q = 1~\mathrm{TeV}$ across $10^{-3} \le x \le 1$ for eight parton species ($u, d, \bar{u}, \bar{d}, s, c, b, g$).
The posteriors are computed under the SM hypothesis from the combined observed likelihood of the five light-lepton datasets.
Retaining the full bilinear two-beam PDF dependence and independent standard-normal priors on both $\boldsymbol{\lambda}$ and all dataset-specific experimental nuisances $\boldsymbol{\xi}$, we sample the joint posterior density proportional to $\exp[-\chi^2(\boldsymbol{\lambda},\boldsymbol{\xi})/2]$ using Metropolis-corrected Hamiltonian Monte Carlo.
Marginalising over $\boldsymbol{\xi}$ gives the posterior mean vector $\mathbf{m}$ and covariance matrix $\mathbf{V}$ of $\boldsymbol{\lambda}$.
Writing Eq.~\eqref{eq:pdf-hessian} at fixed $(x, Q)$ as $f_p = f_p^{(0)} + \mathbf{d}_p^{\mathsf{T}}\boldsymbol{\lambda}$ with entries $d_{p,\alpha} = \delta f_p^{(\alpha)}(x, Q)$, the curves show
\begin{equation}
  r_p^{\mathrm{prior}} = 100\,\frac{\|\mathbf{d}_p\|}{|f_p^{(0)}|} ~,
  \qquad
  r_p^{\mathrm{post}} = 100\,\frac{\sqrt{\mathbf{d}_p^{\mathsf{T}}\mathbf{V}\,\mathbf{d}_p}}{|f_p^{(0)} + \mathbf{d}_p^{\mathsf{T}}\mathbf{m}|} ~,
  \label{eq:pdf-rel-unc}
\end{equation}
each normalised to the magnitude of its own mean density.
In both sets the light-lepton DY data reduce most visibly the light-antiquark uncertainties ($\bar{u}$ and $\bar{d}$) at intermediate-to-large momentum fractions, with milder reductions in $u$, $d$, and, transmitted through prior correlations, the remaining sea quarks and the gluon.
At $x = 0.1$, the relative $\bar{u}$ and $\bar{d}$ uncertainties shrink from $4.6\%$ to $3.3\%$ and from $5.9\%$ to $4.3\%$ for PDF4LHC21\_40, and from $5.6\%$ to $3.7\%$ and from $5.9\%$ to $4.3\%$ for symmetrised CT18NNLO.

%% file: analyses/CMS_ll_Run2.tex
\subsection{\texorpdfstring{\CMSllRunII}{CMS ll Run 2}}
\label{app:cms-ll-run2}

The CMS Run~2 search for nonresonant new physics in high-mass dielectron and dimuon final states~\cite{CMS:2021ctt} uses $136.8~\mathrm{fb}^{-1}$ of $e^+e^-$ data and $139.7~\mathrm{fb}^{-1}$ of $\mu^+\mu^-$ data collected at $\sqrt{s}=13~\mathrm{TeV}$.
The contact-interaction dataset resolves both the dilepton invariant mass $m_{\ell\ell}$ and the sign of the Collins--Soper scattering angle $\cos\theta^\ast_{\mathrm{CS}}$ of the negatively charged lepton, with the longitudinal boost of the dilepton system defining the positive axis.
Retaining separate forward ($\cos\theta^\ast_{\mathrm{CS}}\ge0$) and backward ($\cos\theta^\ast_{\mathrm{CS}}<0$) hemispheres alongside the invariant-mass spectrum separates same-chirality ($LL,RR$) from opposite-chirality ($LR,RL$) quark--lepton vector currents, preserves odd angular terms such as scalar--tensor interference, and helps break degeneracies between SMEFT deformations and large-$x$ valence-quark PDFs~\cite{Marzocca:2026jfw}.

\begin{figure}[t]
  \centering
  \CMSllRunII\par\smallskip
  \includegraphics{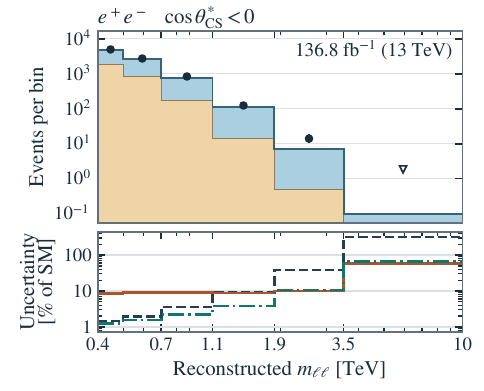}\hfill
  \includegraphics{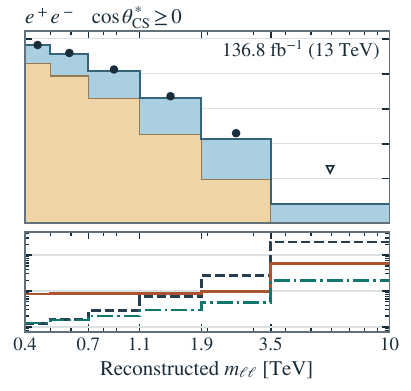}\par\smallskip
  \includegraphics{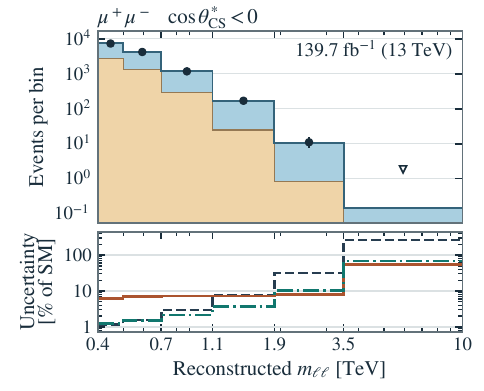}\hfill
  \includegraphics{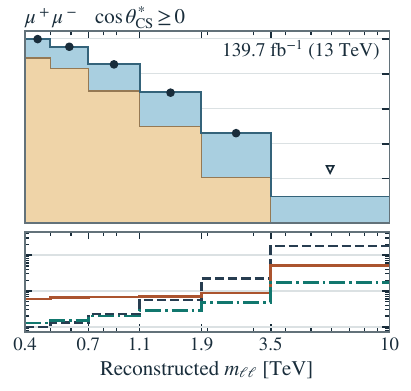}\par\smallskip
  \includegraphics[width=0.8\textwidth]{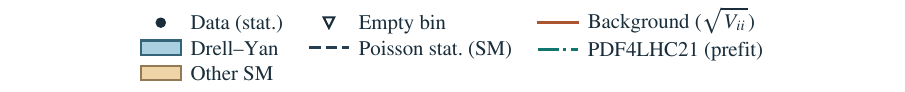}
  \caption{Dielectron (top row) and dimuon (bottom row) invariant-mass spectra in the backward (left) and forward (right) Collins--Soper hemispheres.
  Points show observed counts with statistical errors over the nominal SM stack.
  Open triangles mark the upper endpoint of the central $68.27\%$ Poisson interval for an empty bin.
  Below each spectrum are the prefit Poisson, background covariance and PDF4LHC21\_40 uncertainties as percentages of the SM yield.}
  \label{fig:cms-ll-run2-spectrum}
\end{figure}

In \href{https://www.hepdata.net/record/ins1849964?version=2}{HEPData} Table~37, CMS reports observed counts and total SM background expectations above $m_{\ell\ell}=400~\mathrm{GeV}$ across 144 fine bins split by lepton flavour, data-taking year, detector pseudorapidity category, angular hemisphere, and mass interval.
Following the aggregation strategy of Ref.~\cite{Marzocca:2026jfw}, we sum over the three years and the two detector categories while keeping separate bins for each lepton flavour, each $\cos\theta^\ast_{\mathrm{CS}}$ hemisphere, and the six mass intervals $[0.4,0.5,0.7,1.1,1.9,3.5,10]~\mathrm{TeV}$, yielding 24 bins in total.
All four bins above $3.5~\mathrm{TeV}$ have zero observed counts and are retained in the Poisson likelihood.
The resulting dielectron and dimuon spectra are shown in Fig.~\ref{fig:cms-ll-run2-spectrum}.
Non-Drell--Yan backgrounds are sizeable in the lowest mass bin and become small at high mass, while a mild upward fluctuation is visible in the $1.9$--$3.5~\mathrm{TeV}$ dielectron bins in both hemispheres.
Below $1.9~\mathrm{TeV}$, the background covariance dominates the uncertainty budget, whereas Poisson statistical errors take over at higher masses and prefit PDF uncertainties grow sharply in the tail, especially in the backward hemisphere where valence-quark scattering is suppressed and larger antiquark momentum fractions are probed.

Since Table~37 provides only the total SM yield in each bin, we separate the Drell--Yan contribution from $t\bar t$, $tW$, diboson, multijet, and $\tau^+\tau^-$ backgrounds using the stacked histograms in Figure~3 of Ref.~\cite{CMS:2021ctt}, calibrated against the differential yields in HEPData Tables~5--8.
Only the Drell--Yan component receives the EFT and PDF rescaling factor $R_I$, including any unresolved photon-induced dilepton contribution grouped inside the CMS Drell--Yan histogram.
Because Figure~3 terminates at $6~\mathrm{TeV}$, we apply the $3.5$--$6~\mathrm{TeV}$ composition fractions to the full $3.5$--$10~\mathrm{TeV}$ interval.
Where the non-Drell--Yan background lies below the plotting floor in the highest bins, we set it to zero.
As a cross-check on the dimuon purity, HEPData Tables~9--10 use a slightly different selection and binning and quote a slightly lower dimuon Drell--Yan fraction above $1.8~\mathrm{TeV}$ than Figure~3.
Rescaling our dimuon fractions to match those tables widens tested muon-operator bounds by $2$--$5\%$.

We build the rescaling ratios $R_I$ in Eq.~\eqref{eq:bin-ratio} by integrating the five-flavour Born $\gamma^\ast/Z$ and dimension-six contact cross sections at $\mu_F=m_{\ell\ell}$ within the CMS fiducial acceptance.
Electrons are required to satisfy $p_T>35~\mathrm{GeV}$ and $|\eta|<1.44$ or $1.57<|\eta|<2.5$, with at least one electron in the barrel.
Muons must satisfy $p_T>53~\mathrm{GeV}$, $|\eta|<2.4$, and a three-dimensional opening angle below $\pi-0.02$.
For each mass and pair-rapidity point, the polar-angle moments are integrated analytically over the accepted region in each Collins--Soper hemisphere, summed over both quark-beam assignments, and convolved with the product of the two beam PDFs in Eq.~\eqref{eq:pdf-hessian}.
Applying this fiducial Born ratio directly to the reconstructed CMS Drell--Yan yields relies on two approximations: that higher-order QCD and electroweak corrections factorise from the SMEFT and PDF deformations, and that detector mass migration across the wide bin edges is negligible.
We verified the latter assumption by folding barrel and endcap lepton mass resolutions into both numerator and denominator of $R_I$, which shifts all observed contact-interaction scale limits by less than $1\%$.

Experimental and background modelling uncertainties are supplied in HEPData Table~39 as a $144\times144$ yield covariance matrix $\mathcal{V}$ in events squared.
A direct comparison with Table~37 shows that $\sqrt{\mathcal{V}_{jj}}$ is smaller than the quoted total background uncertainty $s_j$ in nearly all fine bins, by roughly $10\%$ below $3.5~\mathrm{TeV}$ and by about a factor of six in the empty bins above $3.5~\mathrm{TeV}$.
Since CMS does not specify the origin of this difference, we add the positive variance excess as an uncorrelated error in each original bin before applying the aggregation matrix $A$ that sums years and detector categories:
\begin{equation}
  \mathcal{V}_{\mathrm{merged}}
  = A\Bigl[\mathcal{V} + \operatorname{diag}_j\bigl(\max\{0,\,s_j^2 - \mathcal{V}_{jj}\}\bigr)\Bigr]A^T .
  \label{eq:cms-ll-cov}
\end{equation}
In the merged 24 bins, the square root of the added diagonal variance amounts to a few percent of the background below $1.9~\mathrm{TeV}$ and roughly half of the background above $3.5~\mathrm{TeV}$.
To keep predicted Poisson means strictly positive, we factorise the log-normal covariance matrix with entries $\ln[1+(\mathcal{V}_{\mathrm{merged}})_{IJ}/(M_I^{\mathrm{SM}}M_J^{\mathrm{SM}})]$ into 24 independent standard-normal nuisance parameters that act multiplicatively on the total expectation in each bin.
Because Table~39 does not separate individual uncertainty sources, its internal SM PDF component cannot be removed and stays in the likelihood alongside the shared proton PDF Hessian.

We checked the normalisation, kinematic cuts, and Collins--Soper hemisphere assignment of our Born templates against unshowered events generated with \textsc{MadGraph5\_aMC@NLO} 3.5.3~\cite{Alwall:2014hca} across SM, chiral vector, scalar, tensor, scalar--tensor, and quark-flavour-changing contributions, finding agreement within Monte Carlo uncertainties.
Configuring our code to match the 20-bin mask below $3.5~\mathrm{TeV}$, additive experimental shifts, and 80-direction PDF Hessian of the predecessor study~\cite{Marzocca:2026jfw} reproduces its archived fits to numerical precision.

\begin{figure}[t]
  \centering
  \CMSllRunII Validation\par\smallskip
  \includegraphics[width=0.9\linewidth]{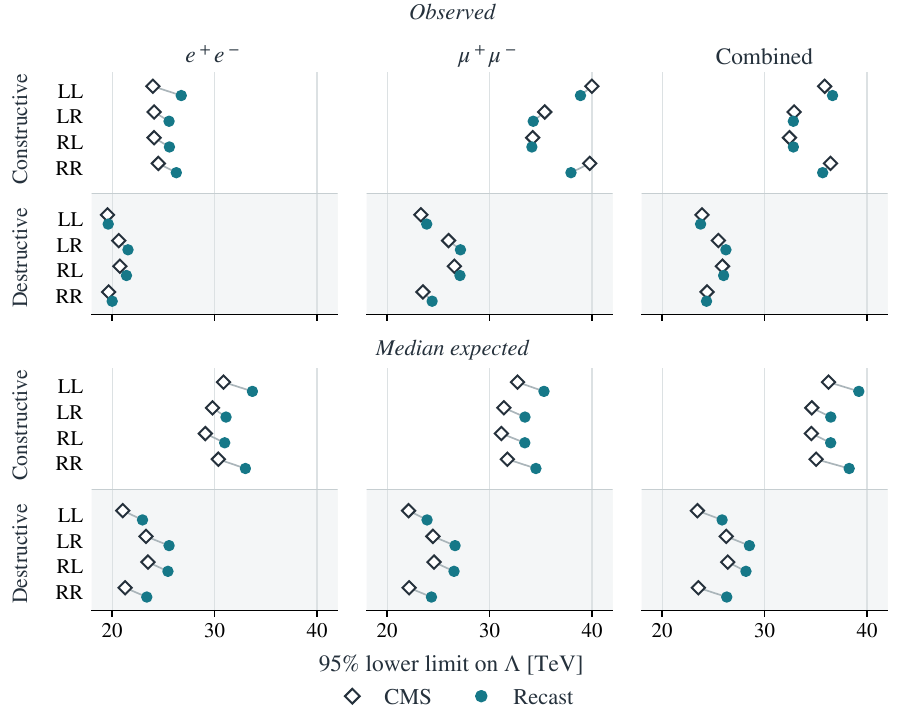}
  \caption{Observed and median expected $95\%$ lower limits on the flavour-universal contact scale $\Lambda$ for four chiralities and both interference signs.
  Open diamonds give the CMS limits~\cite{CMS:2021ctt} and filled circles give our 24-bin Bayesian recast.
  The recast uses a prior uniform in $\Lambda^{-4}$ on each sign branch and takes the expected limit from the median of 255 background-only pseudo-experiments.}
  \label{fig:cms-ll-run2-validation}
\end{figure}

We benchmarked the full 24-bin likelihood against the 24 Bayesian $95\%$ CL lower bounds on flavour-universal contact scales $\Lambda$ published by CMS in HEPData Tables~30--32.
Following the CMS benchmark definition, we turn on one quark-first chirality ($LL,LR,RL,RR$) at a time with a common real coupling $c=\pm4\pi/\Lambda^2$ across all five diagonal quark flavours and equal electron and muon couplings in the combination.
We fix the PDF to central PDF4LHC21\_40 and marginalise the 24 log-normal background nuisances.
CMS specifies a flat prior on the signal cross section but does not detail how it treats interference in defining this prior.
For our recast we assume a prior uniform in $c^2\propto\Lambda^{-4}$ on each sign branch.
Figure~\ref{fig:cms-ll-run2-validation} compares the published CMS bounds with our recast across all 24 observed and 24 median expected cases.
Twenty-three of the 24 observed limits and 22 of the 24 expected limits agree with CMS within $10\%$.
For destructive $ee$ $LL$, where the $1.9$--$3.5~\mathrm{TeV}$ dielectron excess creates a secondary minimum regulated by the empty bin above $3.5~\mathrm{TeV}$, our bound agrees closely with CMS.
The largest observed deviation occurs for constructive $ee$ $LL$, where our limit sits $11.5\%$ above CMS.
Our median expected limits sit systematically $4$--$12\%$ above those of CMS, a smaller offset than when Table~39 is used without the Table~37 diagonal variance.
This uniform offset reflects the different signal constructions: in our ratio method the EFT excess inherits the NNLO QCD and NLO electroweak corrections of the CMS Drell--Yan background, whereas CMS subtracts dedicated leading-order \textsc{Pythia} samples, which omit electroweak Sudakov suppression on the contact terms, and assigns unpublished category-dependent signal systematics.

%% file: analyses/ATLAS_ll_Run2.tex
\subsection{\texorpdfstring{\ATLASllRunII}{ATLAS ll Run 2}}
\label{app:atlas-ll-run2}

The ATLAS Run~2 search for nonresonant new phenomena in high-mass dielectron and dimuon final states~\cite{ATLAS:2020yat} analyses $139~\mathrm{fb}^{-1}$ of $pp$ collisions at $\sqrt{s}=13~\mathrm{TeV}$ and provides an independent neutral-current dataset across the multi-TeV mass tail with distinct detector calibration and resolution characteristics.
In the experimental paper, ATLAS derives its official contact-interaction bounds by counting events inside a single high-mass signal region for each flavour and interference sign, using a background extrapolated from a smooth parametric fit to lower masses.
Although well suited to one-parameter scale limits, a single-bin count discards the spectral shape needed to separate $\Lambda^{-2}$ interference from $\Lambda^{-4}$ squared terms and large-$x$ PDF variations in a multi-operator SMEFT fit.
We therefore reconstruct a fine-binned differential Poisson likelihood directly from the continuum invariant-mass spectra presented in Auxiliary Figures~5 and~6 of Ref.~\cite{ATLAS:2020yat}.

\begin{figure}[t]
  \centering
  \ATLASllRunII\par\smallskip
  \includegraphics{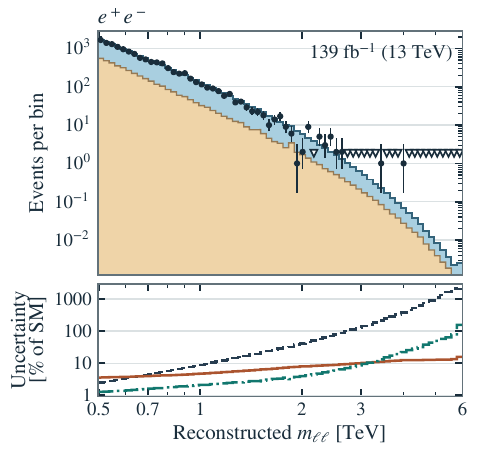}\hfill
  \includegraphics{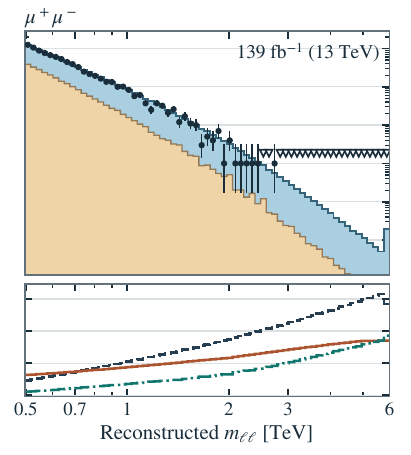}\par\smallskip
  \includegraphics[width=0.9\linewidth]{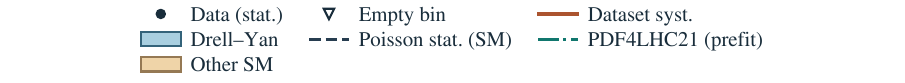}
  \caption{Reconstructed dielectron and dimuon invariant-mass spectra in 65 bins per flavour, starting at $497.07~\mathrm{GeV}$.
  The final bin includes events above the displayed $6~\mathrm{TeV}$ edge.
  Points show observed counts with statistical errors over the nominal SM stack.
  Open triangles give the upper endpoint of the central $68.27\%$ Poisson interval for empty bins.
  The lower panels show the prefit Poisson, dataset-systematic and PDF4LHC21\_40 uncertainties relative to the SM yield.}
  \label{fig:atlas-ll-run2-spectrum}
\end{figure}

We use \href{https://www.hepdata.net/record/ins1802523?version=1}{HEPData} Tables~6 and~7, covering reconstructed masses from $497.07$ to $6000~\mathrm{GeV}$ in 65 bins per lepton flavour.
Electrons are selected with $E_T>30~\mathrm{GeV}$ and $|\eta|<2.47$ excluding the calorimeter transition region $1.37<|\eta|<1.52$, with either charge combination accepted.
Muons must have opposite charges, $p_T>30~\mathrm{GeV}$, $|\eta|<2.5$, and pass the high-$p_T$ quality working point.
The 130 bins include empty tail bins that are retained in the Poisson likelihood.
Since ATLAS does not document the overflow convention of the auxiliary plots, we interpret the terminal simulated bin as containing reconstructed overflow.
By contrast, the dedicated ATLAS counting regions impose an explicit $6~\mathrm{TeV}$ upper cut.
The resulting spectra and prefit uncertainty budgets are displayed in Fig.~\ref{fig:atlas-ll-run2-spectrum}.
Non-Drell--Yan backgrounds drop rapidly at high mass in $\mu^+\mu^-$, where fake muons are negligible, whereas data-driven multijet and $W+\text{jets}$ fakes remain visible into the $e^+e^-$ tail.
Poisson statistical uncertainties dominate at high mass.
Dataset systematics rise much more steeply in $\mu^+\mu^-$ than in $e^+e^-$ because of multi-TeV muon momentum-scale and curvature-resolution uncertainties, while prefit PDF uncertainties surpass the dielectron systematic band at the highest masses.

We obtain the bin-by-bin SM composition from differences of the cumulative histograms in the vector graphics of Auxiliary Figures~5 and~6.
In extreme-tail bins where the total SM expectation drops below the plotting floor, we recover the zero-coupling SM total by fitting the visible constructive and destructive contact-interaction signal-plus-background overlays in each bin as a quadratic polynomial in the signed inverse squared scale $\pm\Lambda^{-2}$.
Tested on visible bins, this interpolation reproduces the plotted SM totals accurately.
Whenever an individual prompt component falls below the floor, we transfer its yield from the companion resonance search on the same $139~\mathrm{fb}^{-1}$ dataset~\cite{ATLAS:2019erb}, whose figures extend to lower yields and agree closely with the continuum stack across visible bins.
Only the Drell--Yan component, which includes any unresolved photon-induced contribution, is rescaled by $R_I$.

Because the 65 bins per flavour are narrow, and because dimuon momentum resolution broadens considerably at multi-TeV energies, parton-level predictions must be folded through the detector acceptance and mass resolution before forming $R_I$.
We integrate the massless five-flavour Born cross sections at $\mu_F=m_{\ell\ell}$ within truth cuts $p_T>30~\mathrm{GeV}$ and $|\eta|<2.5$, summing both angular hemispheres so that odd angular terms such as scalar--tensor interference cancel.
At every PDF displacement, each SM, interference, and dimension-six squared term is multiplied by the spin-1 fiducial efficiency and convolved over truth masses up to $\sqrt{s}=13~\mathrm{TeV}$ with the Gaussian-plus-Crystal-Ball relative mass-response kernels tabulated for the same selection in \href{https://www.hepdata.net/record/ins1725190?version=3}{HEPData} Tables~22--24 of Ref.~\cite{ATLAS:2019erb}.
The relative mass shift is normalised on $[-0.5,0.5]$ for electrons and extended to $[-0.5,1.5]$ for muons to capture upward resolution smearing from the steeply falling Drell--Yan spectrum into the highest bins.
Extending the upper dimuon endpoint further has a negligible effect on the folded SM rates.
Taking the ratio $R_I$ after folding assumes that the spin-1 efficiency and mass response at fixed truth mass apply to all contact currents.

ATLAS does not release a binwise covariance matrix for the continuum spectra, and the control-region extrapolation uncertainties quoted in the paper belong specifically to the single-bin counting fit.
We therefore construct an approximate non-PDF nuisance model from 20 independent multiplicative Gaussian parameters, each shifting its assigned processes coherently across mass.
Common variations cover luminosity, beam energy, and pileup.
Flavour-specific variations cover trigger, identification, isolation, energy and momentum scale, resolution, muon quality, and the $e^+e^-$ fake-lepton rate, drawn from the companion resonance paper~\cite{ATLAS:2019erb} and the earlier $36.1~\mathrm{fb}^{-1}$ ATLAS continuum search~\cite{ATLAS:2017fih}.
Independent QCD scale nuisances act on top and diboson production.
For Drell--Yan, three common theory variations (QCD scales, $\alpha_s$, and electroweak corrections) are folded from truth mass through each channel's detector response using the selected central PDF, while all proton PDF uncertainties enter solely through the shared Hessian vector.

We checked the folded semi-analytic templates against \textsc{MadGraph5\_aMC@NLO} 3.5.3 across SM, vector, scalar, tensor, and complex scalar--tensor benchmarks using the same cuts, PDFs, and detector response, finding agreement to floating-point precision in all bins.
An independent coherent-amplitude test with complex flavour-changing contacts and simultaneous Hessian PDF displacements agrees to the same precision for both public PDF sets.
To validate the experimental recast, we perform two complementary comparisons against the ATLAS contact-interaction bounds, defined with a universal coupling $|c|=4\pi/\Lambda^2$ across the five diagonal quark flavours, separating the signal normalisation from the choice of observable and statistical test.

\begin{figure}[tbp]
  \centering
  \ATLASllRunII{} Validation\par\smallskip
  \includegraphics[width=0.9\linewidth]{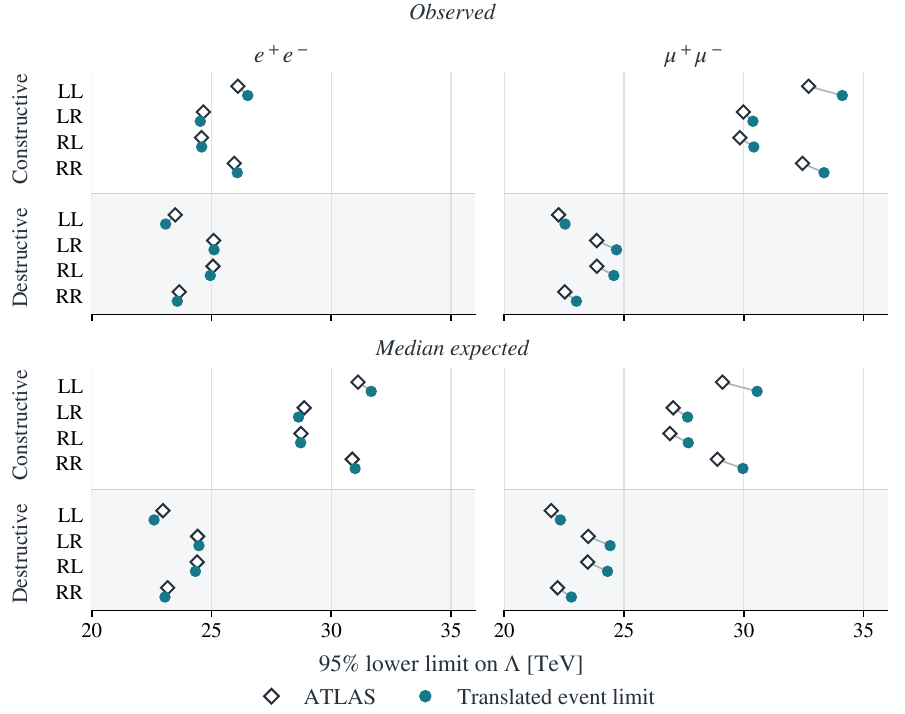}
  \caption{Observed and median expected $95\%$ lower limits on the contact scale $\Lambda$ in the ATLAS dielectron and dimuon signal regions.
  Open diamonds show the published scale limits.
  For the filled circles we invert the ATLAS single-region $\mathrm{CL}_s$ event limits using our folded signal yields up to $6~\mathrm{TeV}$.}
  \label{fig:atlas-ll-run2-sr}
\end{figure}

First, we take ATLAS's published single-region $95\%$ $\mathrm{CL}_s$ upper limits on signal event counts from HEPData Table~2 and invert them into lower bounds on $\Lambda$ using our folded interference-plus-quadratic signal yields integrated over each official signal region up to the $6~\mathrm{TeV}$ ceiling.
As shown in Fig.~\ref{fig:atlas-ll-run2-sr}, all 32 observed and median expected single-flavour translations reproduce the published ATLAS scales in Tables~3--4 to within $5\%$.
This comparison tests the integrated signal yield and cannot validate the normalisation, detector response, and interference sign separately.
For constructive interference, the $\Lambda^{-2}$ and $\Lambda^{-4}$ dependence of the two signal terms translates a given fractional difference in yield into a smaller fractional difference in the scale limit.
For example, at $\Lambda=30~\mathrm{TeV}$ we predict $8.5$ excess dimuon events for constructive $LL$ interference, compared with $7.7$ in Table~5 of Ref.~\cite{ATLAS:2020yat}.

\begin{figure}[t]
  \centering
  \ATLASllRunII{} Validation\par\smallskip
  \includegraphics[width=0.9\linewidth]{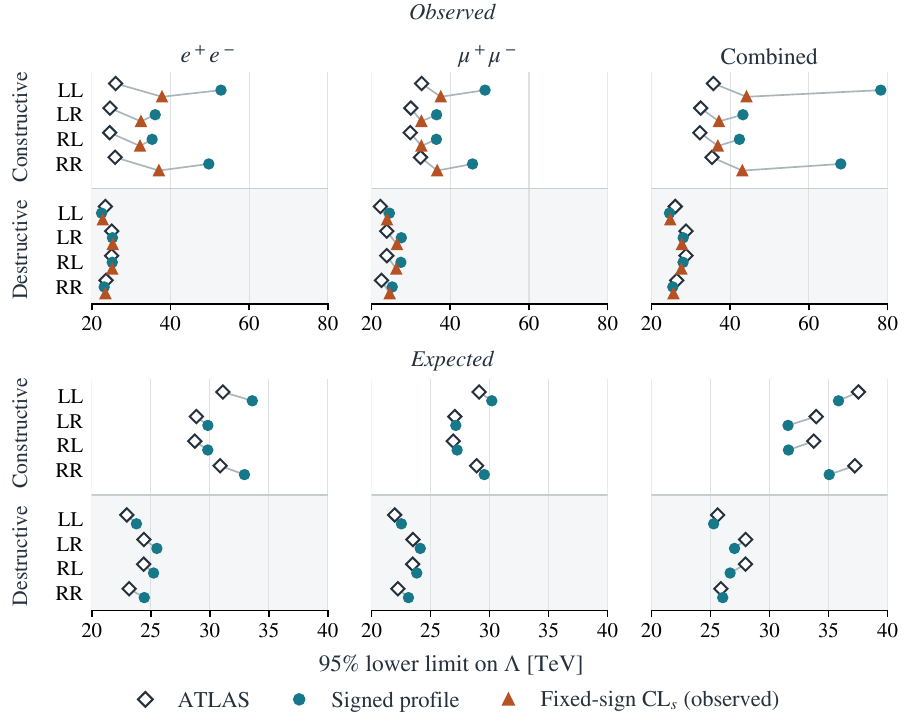}
  \caption{ATLAS single-region contact-scale limits compared with our 130-bin continuum fits.
  Circles show the two-sided signed profile ($\Delta\chi^2=3.84$) and triangles the fixed-sign asymptotic $\mathrm{CL}_s$ limits.
  The lower row compares the ATLAS median expectation with our SM-Asimov limits, for which the two continuum calculations coincide.
  The observed row uses a wider horizontal scale.}
  \label{fig:atlas-ll-run2-continuum}
\end{figure}

Second, we compute contact-scale bounds directly from the 130-bin continuum likelihood, profiling all 20 dataset nuisances and the 40 PDF4LHC21\_40 directions.
Figure~\ref{fig:atlas-ll-run2-continuum} compares these continuum limits with the ATLAS single-region limits across all 24 flavour, chirality, and sign combinations.
On SM-Asimov data, shown in the bottom row, our two-sided profile and fixed-sign asymptotic $\mathrm{CL}_s$ constructions coincide, and all 24 expected bounds agree with the ATLAS toy medians within $10\%$.
Moreover, after the continuum SM fit, the integrated backgrounds in all four ATLAS signal regions agree closely with ATLAS's control-region extrapolations.
On the observed data, shown in the top row, destructive bounds remain close to ATLAS, whereas constructive bounds become significantly stronger, particularly in the two-sided signed profile ($\Delta\chi^2=3.84$).
This difference is expected from the change in observable and test statistic.
The 130-bin spectrum resolves both mild downward fluctuations at intermediate mass and the distribution of events inside each signal region, pulling the unconstrained signed best fit onto the destructive branch below the SM.
Measuring $\Delta\chi^2=3.84$ from that destructive minimum leaves far less room for constructive couplings than a single-bin $\mathrm{CL}_s$ test.

%% file: analyses/CMS_ll_Run3.tex
\subsection{\texorpdfstring{\CMSllRunIII}{CMS ll Run 3}}
\label{app:cms-ll-run3}

The preliminary CMS Run~3 search for high-mass dilepton resonances in Ref.~\cite{CMS:2026xoc} uses $283~\mathrm{fb}^{-1}$ of $pp$ collision data recorded between 2022 and 2025 at $\sqrt{s}=13.6~\mathrm{TeV}$.
Roughly doubling the Run~2 integrated luminosity while increasing the centre-of-mass energy significantly boosts multi-TeV parton luminosities, making this dataset our highest-exposure neutral-current probe of $e^+e^-$ and $\mu^+\mu^-$ contact interactions.
Since the preliminary note targets narrow resonances using local sliding-window fits and releases neither HEPData yield tables nor a continuum background covariance, integrating it into a global SMEFT fit requires reconstructing the binned counts, SM background components, detector migration kernels, and continuum systematic uncertainties from the public figures and auxiliary calibrations.

\begin{figure}[tbp]
  \centering
  \CMSllRunIII\par\smallskip
  \includegraphics{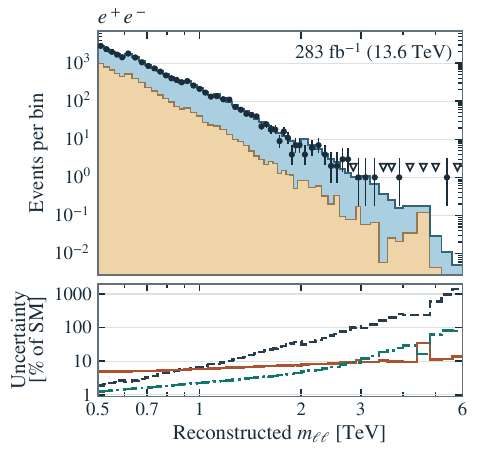}\hfill
  \includegraphics{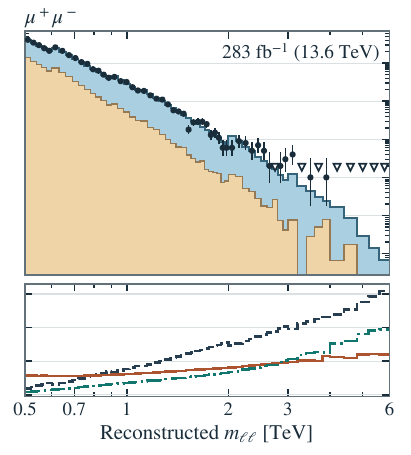}\par\smallskip
  \includegraphics{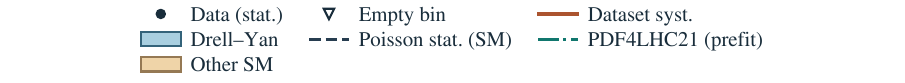}
  \caption{Reconstructed dielectron and dimuon invariant-mass spectra in 58 bins per flavour from $500~\mathrm{GeV}$ to $6~\mathrm{TeV}$.
  The SM stack and observed counts are per bin, so their heights depend on the bin widths. Points carry statistical errors.
  For empty bins, open triangles show the upper endpoint of the central $68.27\%$ Poisson interval.
  The lower panels give the prefit Poisson, dataset-systematic and PDF4LHC21\_40 uncertainties relative to the SM yield.}
  \label{fig:cms-ll-run3-spectrum}
\end{figure}

We extract the inclusive reconstructed dielectron and dimuon mass spectra from Figure~1 of Ref.~\cite{CMS:2026xoc}, retaining all 58 original bins per flavour between $500$ and $6000~\mathrm{GeV}$ and treating the $6~\mathrm{TeV}$ upper edge as finite.
The bin widths widen progressively from $20~\mathrm{GeV}$ at low mass to $400~\mathrm{GeV}$ above $4~\mathrm{TeV}$.
Multiplying the plotted event densities by each bin width recovers integer counts throughout, and empty tail bins are retained in the Poisson likelihood.
The extracted spectra and prefit uncertainty budgets are displayed in Fig.~\ref{fig:cms-ll-run3-spectrum}.
The visible steps in events per bin reflect the changes in bin width, and Drell--Yan strongly dominates the background at high mass.
In the lower panels, dataset systematics grow toward high mass, while Poisson statistical uncertainties dominate above roughly $1~\mathrm{TeV}$ and prefit PDF uncertainties exceed the experimental systematic band in the multi-TeV tail.

Taking differences of the cumulative stacked histograms in Figure~1 separates the SM expectation into three groups: Drell--Yan, top-quark plus diboson production, and jets misidentified as leptons or containing nonprompt leptons.
In high-mass bins where the jet-fake or total non-Drell--Yan yield lies below the plotting floor, we assign the midpoint of the graphically allowed interval while respecting the cumulative total.
The CMS Drell--Yan stack includes unresolved $\tau^+\tau^-$ feed-down and photon-induced production, and is the only component multiplied by the EFT and PDF rescaling factor $R_I$.

To compute $R_I$, we integrate the five-flavour Born cross sections at $\mu_F=m_{\ell\ell}$ over truth masses from $0.25$ to $10~\mathrm{TeV}$ within the CMS fiducial acceptance: $p_T>35~\mathrm{GeV}$ and $|\eta|<1.44$ or $1.57<|\eta|<2.50$ with at least one barrel lepton for electrons, and $p_T>25~\mathrm{GeV}$, $|\eta|<2.4$, and a three-dimensional opening angle below $\pi-0.02$ for muons.
Since the Run~3 spectrum sums over scattering angles, odd angular moments such as scalar--tensor interference cancel.
We extract a mass-dependent conditional selection efficiency by dividing the spin-1 acceptance-times-efficiency curves in Auxiliary Figures~3--4 of Ref.~\cite{CMS:2026xoc} by our central Born fiducial acceptance, assuming equal conditional efficiencies in the barrel--barrel and endcap-containing categories.
Each category's accepted spectrum is then convolved with its Gaussian mass-resolution kernel from Auxiliary Figures~5--6 and summed into the 58 reconstructed bins.
This detector folding is carried out separately for every SM, interference, and dimension-six squared term with both beam PDFs varied, before taking the ratio to the folded central SM prediction.

Process-specific systematic uncertainties are modelled with 18 independent multiplicative Gaussian nuisance parameters, omitting any internal Drell--Yan PDF uncertainty so that proton PDFs enter solely through the shared Hessian prior.
Directly from the PAS calibrations we include a common $10\%$ normalisation uncertainty on top-plus-diboson production, independent $50\%$ normalisation uncertainties on dielectron and dimuon jet fakes, Drell--Yan selection-efficiency uncertainties relative to the $Z$ peak ($4.5\%$ in $e^+e^-$ and $2\%$ in $\mu^+\mu^-$), a common $1.4\%$ luminosity proxy from 2022~\cite{CMS:2024sxz}, and flavour-specific mass-scale and resolution shifts evaluated by refolding the central SM spectrum.
Because continuum SMEFT fits are sensitive to smooth high-mass tilts that cancel in local resonance searches, we supplement these baseline rates with two sets of continuum shape nuisances.
First, four independent efficiency and fake-rate extrapolation modes grow logarithmically from zero at $1.5~\mathrm{TeV}$ to the corresponding baseline flavour uncertainties at $5~\mathrm{TeV}$.
Second, four flavour-correlated Drell--Yan theory modes describe factorisation- and renormalisation-scale tilts, reaching a few percent at $5~\mathrm{TeV}$, together with two projections of a $10\%$ higher-order electroweak and QCD uncertainty across angular hemispheres with correlation $0.5$.
These Drell--Yan shapes and their angular correlation are modelled on the partly overlapping CMS Run~2 and early Run~3 compositeness search~\cite{CMS:2026nad}, where the correlation parameter was calibrated against the published $(W,Y)$ contour.

\begin{figure}[t]
  \centering
  \CMSllRunIII{} Validation\par\smallskip
  \includegraphics[width=0.8\linewidth]{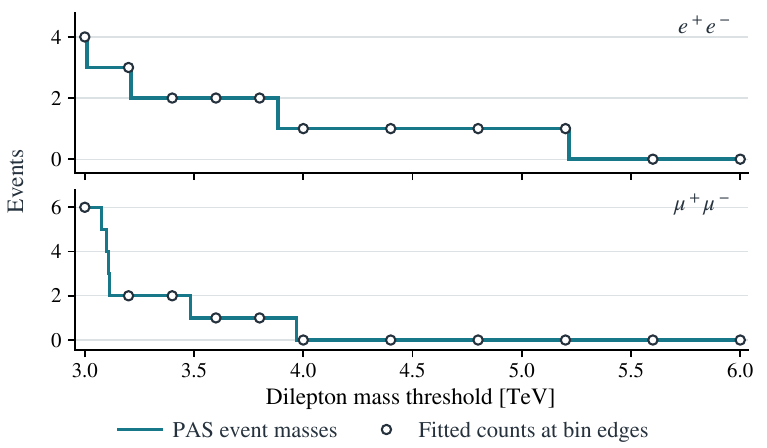}
  \caption{Cumulative dielectron and dimuon counts above a sliding invariant-mass threshold.
  The steps use the ten individual masses listed by CMS in Section~9 of Ref.~\cite{CMS:2026xoc} ($4~e^+e^-$ and $6~\mu^+\mu^-$ events above $3~\mathrm{TeV}$).
  The open circles give the cumulative counts from the fitted spectrum at each native bin edge.}
  \label{fig:cms-ll-run3-tail}
\end{figure}

All populated bins reproduce the plotted integer counts, and the background totals inferred independently from the residual panel agree closely with our stacked expectations.
As illustrated in Fig.~\ref{fig:cms-ll-run3-tail}, the ten individual dilepton event masses listed above $3~\mathrm{TeV}$ in Section~9 of Ref.~\cite{CMS:2026xoc} match the cumulative counts of our fitted histogram at every bin edge from $3$ to $6~\mathrm{TeV}$, including all empty bins.
On the theory side, the quadrature is numerically converged and folded \textsc{MadGraph5\_aMC@NLO} 3.5.3 benchmarks match our semi-analytic templates to floating-point precision across all bins.
Varying the unmeasured endcap-to-barrel efficiency ratio by $\pm15\%$ at fixed inclusive efficiency changes tested EFT-to-SM ratios by at most a few percent.
Since Ref.~\cite{CMS:2026xoc} sets limits exclusively on narrow resonances using local mass-window fits and reports no contact-interaction or other nonresonant bounds, a direct experimental validation of our continuum likelihood against published CMS results is not possible for this dataset.

%% file: analyses/ATLAS_lnu_Run2.tex
\subsection{\texorpdfstring{\ATLASlnuRunII}{ATLAS lnu Run 2}}
\label{app:atlas-lnu-run2}

Charged-current Drell--Yan production ($pp\to \ell^+\nu,\,\ell^-\bar\nu$) adds orthogonal constraining power to neutral-current dilepton tails in a global SMEFT and PDF analysis.
At linear order in dimension-six operators, the high-$m_T$ charged current isolates the left-handed $SU(2)_L$-triplet operator $O_{\ell q}^{(3)}$, improving the sensitivity along the loosely constrained direction of the neutral-current fit in the $(C_{\ell q}^{(1)},C_{\ell q}^{(3)})$ plane.
At quadratic order, it probes scalar ($O_{\ell edq},O_{\ell equ}^{(1)}$) and tensor ($O_{\ell equ}^{(3)}$) interactions as well as lepton-flavour-violating coefficients ($p\ne r$), which enter incoherently when summed over the three unobserved neutrino flavours.
Moreover, measuring $\ell^+\nu$ and $\ell^-\bar\nu$ separately distinguishes $u\bar d$- from $d\bar u$-initiated scattering at large $x$, sharpening flavour-resolved EFT bounds and the in-situ constraint on valence-quark PDFs.

The ATLAS Run~2 measurement~\cite{ATLAS:2025hhn}, based on $140~\mathrm{fb}^{-1}$ at $\sqrt{s}=13~\mathrm{TeV}$, unfolds $e^\pm$ and $\mu^\pm$ differential cross sections to a common Born-level fiducial phase space defined by $p_T^\ell > 65~\mathrm{GeV}$, $p_T^\nu > 85~\mathrm{GeV}$, and $|\eta_\ell| < 2.4$.
From \href{https://www.hepdata.net/record/ins2895869?version=3}{HEPData version~3}, we adopt the four single-differential transverse-mass spectra ($e^+\nu$, $e^-\bar\nu$, $\mu^+\nu$, and $\mu^-\bar\nu$), where $m_T=\sqrt{2p_T^\ell p_T^\nu(1-\cos\Delta\phi_{\ell\nu})}$.
Each channel is binned into 12 intervals from $200~\mathrm{GeV}$ to $5~\mathrm{TeV}$, and integrating the published differential cross sections over each bin yields 48 fiducial cross-section measurements.
ATLAS also releases a two-dimensional $(m_T,|\eta_\ell|)$ distribution, but that measurement stops at $m_T=2~\mathrm{TeV}$.
A blind SM-Asimov comparison including dimension-six squares and profiled PDF4LHC21\_40 confirmed that the reach of the single-differential spectra up to $5~\mathrm{TeV}$ produces $6$--$37\%$ tighter expected $95\%$ bounds across all tested vector, scalar, and tensor directions.

\begin{figure}[t]
  \centering
  \ATLASlnuRunII\par\smallskip
  \includegraphics{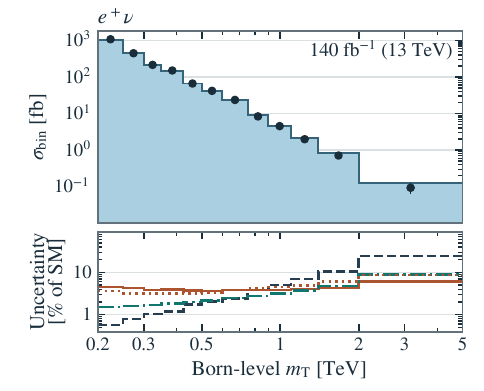}\hfill
  \includegraphics{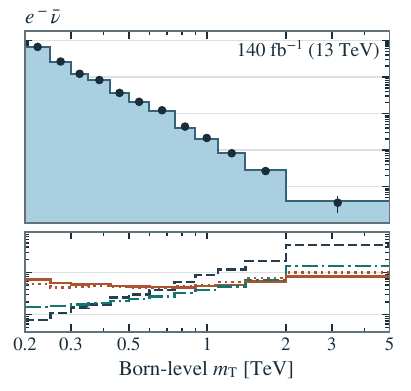}\par\smallskip
  \includegraphics{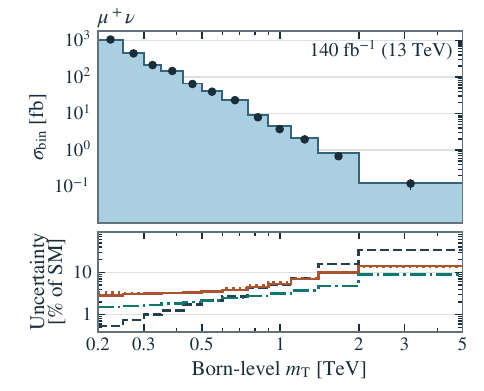}\hfill
  \includegraphics{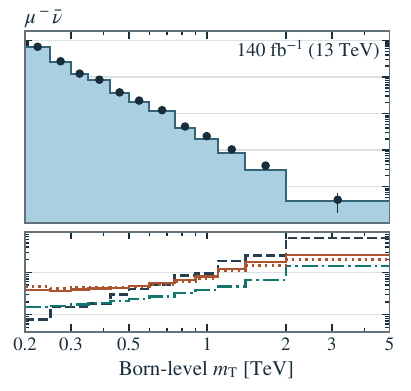}\par\smallskip
  \includegraphics{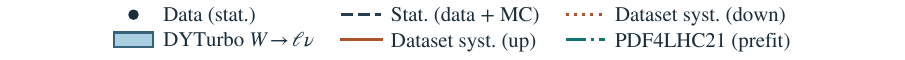}
  \caption{Unfolded Born-level fiducial cross sections for electrons (top row) and muons (bottom row), with $W^+$ on the left and $W^-$ on the right.
  Each channel has 12 transverse-mass bins from $200~\mathrm{GeV}$ to $5~\mathrm{TeV}$.
  Points carry data statistical errors and the steps give the NNLO QCD plus NLO EW \textsc{DYTurbo} prediction.
  Below each spectrum are the prefit statistical (data and MC), upward and downward dataset-systematic, and PDF4LHC21\_40 uncertainties relative to the SM cross section.}
  \label{fig:atlas-lnu-run2-spectrum}
\end{figure}

Figure~\ref{fig:atlas-lnu-run2-spectrum} presents the four unfolded spectra together with their prefit relative uncertainties.
The upper panels illustrate the charge asymmetry at large $x$, where $u\bar d$ production dominates over $d\bar u$.
In the lower panels, asymmetric experimental systematic uncertainties dominate at low $m_T$ and grow noticeably larger in the high-$m_T$ muon tail than in the electron tail due to muon momentum-scale and resolution systematics.
Statistical uncertainties dominate above $1~\mathrm{TeV}$, while prefit PDF uncertainties match or exceed experimental systematics in the electron tail.

Since ATLAS subtracts top-quark, diboson, $Z/\gamma^\ast$, $W\to\tau\nu$ feed-down, and data-driven multijet backgrounds before unfolding, the measured cross sections represent direct $W\to\ell\nu$ production, with that SM background subtraction held fixed as a small approximation.
We take the nominal SM predictions $M_I^{\mathrm{DY}}$ for each charge from the published \textsc{DYTurbo} calculation using CT18NNLO at NNLO in QCD with additive NLO electroweak corrections, which is identical for electrons and muons at Born level, and rescale the entire fiducial cross section in each bin by $R_I$.
To compute $R_I$, we integrate the massless Born cross sections numerically over $m_T$, $|\eta_\ell|$, and partonic scattering angle at $\mu_F=\sqrt{\hat s}$ for both charges and all six $(d,s,b)\times(u,c)$ initial quark pairs.
Factoring the CKM elements out of the stored kernels allows the same integrals to be evaluated in either Warsaw quark basis and with arbitrary CKM values, as described in Appendix~\ref{app:theory}.
Every template retains the signed SM--EFT interference, the dimension-six square including odd-angle scalar--tensor interference, the incoherent sum over all three neutrino flavours, and the full bilinear product of both beam PDFs.
The numerical quadrature is converged across all kernels.

We fit the 48 bin integrals with a multivariate Gaussian likelihood.
Its statistical covariance matrix combines data statistical variances, signal and background Monte Carlo variances, and the numerical uncertainty on the \textsc{DYTurbo} prediction.
The \textsc{DYTurbo} uncertainty is correlated between electron and muon bins of equal charge and $m_T$, whereas bin-to-bin unfolded statistical correlations are not published and are omitted.
Systematic uncertainties are parametrised by 84 independent multiplicative asymmetric Gaussian nuisance parameters.
Eighty of these correspond to the experimental sources published in HEPData, shared across channels or acting specifically on electrons or muons.
A common $0.83\%$ luminosity uncertainty and three \textsc{DYTurbo} theory variations (QCD scales, $\alpha_s$, and the electroweak combination prescription) complete the 84 nuisances.
We exclude the \textsc{DYTurbo} PDF uncertainty.

We divide each published experimental shift by the measured cross section to obtain $\delta_{Ik}^{\mathrm{data},\pm}$ and apply the inverse factor $1 + r_{Ik}^\pm = (1 + \delta_{Ik}^{\mathrm{data},\pm})^{-1}$ to the prediction, where $r_{Ik}^{\pm}$ denotes the fractional shift of the prediction at $\xi_k = \pm 1$.
We interpolate between the log-rate shifts $\rho_{Ik}^\pm = \ln(1 + r_{Ik}^\pm)$ using $\rho_{Ik}^{\mathrm{sym}} = (\rho_{Ik}^+ - \rho_{Ik}^-)/2$ and $\rho_{Ik}^{\mathrm{asym}} = (\rho_{Ik}^+ + \rho_{Ik}^-)/2$.
The cumulative log-rate shift in Eq.~\eqref{eq:gaussian-mu} is then assembled as
\begin{equation}
  \delta_I(\boldsymbol{\xi})
  = \sum_{k \in \mathcal{R}}
    \bigl[\rho_{Ik}^{\mathrm{sym}}\,\xi_k + \rho_{Ik}^{\mathrm{asym}}\,g(\xi_k)\bigr] ~,
  \qquad
  g(\xi) =
  \begin{cases}
    \dfrac{1}{8}\,\xi^2\bigl(15 - 10\xi^2 + 3\xi^4\bigr) ~, & |\xi| \le 1 ~, \\[8pt]
    |\xi| ~, & |\xi| > 1 ~.
  \end{cases}
  \label{eq:asym-interp}
\end{equation}
The function $g(\xi)$ is twice continuously differentiable everywhere, vanishes with zero first derivative at $\xi = 0$, satisfies $g(\pm 1) = 1$, so that $\exp[\delta_I]$ reproduces $1 + r_{Ik}^\pm$ exactly at $\xi_k = \pm 1$, and extrapolates linearly in the log-rate beyond $|\xi_k|=1$.
For symmetric sources ($\rho_{Ik}^- = -\rho_{Ik}^+$), $\rho_{Ik}^{\mathrm{asym}}$ vanishes and the log-rate shift is strictly linear.
For one-sided sources, Eq.~\eqref{eq:asym-interp} smoothly interpolates to zero on the inactive side.

We validated the CKM-stripped Born templates against \textsc{MadGraph5\_aMC@NLO} 3.5.3~\cite{Alwall:2014hca} in two stages.
On shared quadrature nodes and PDFs, all electron-channel subprocesses agree with our semi-analytic templates to floating-point precision across benchmarks testing SM rates, shifted CKM angles, constructive and destructive vector interference, complex CP-odd phases, scalar--tensor angular interference, lepton-flavour-violating neutrino channels, and exact down-to-up quark-basis rotations.
Independently, we generated parton-level LHE event samples spanning both charges at the SM and at a mixed EFT point, both over the full $m_T$ range and enriched in the high-$m_T$ tail.
Subprocess grouping was disabled so that contact-only $\ell_\alpha\nu_\beta$ channels with $\beta\ne\alpha$ retain dedicated integration channels.
Both the total rates and the populated bin yields match our templates within Monte Carlo statistical uncertainties.

\begin{figure}[tbp]
  \centering
  \ATLASlnuRunII{} Validation\par\smallskip
  \includegraphics[width=0.7\linewidth]{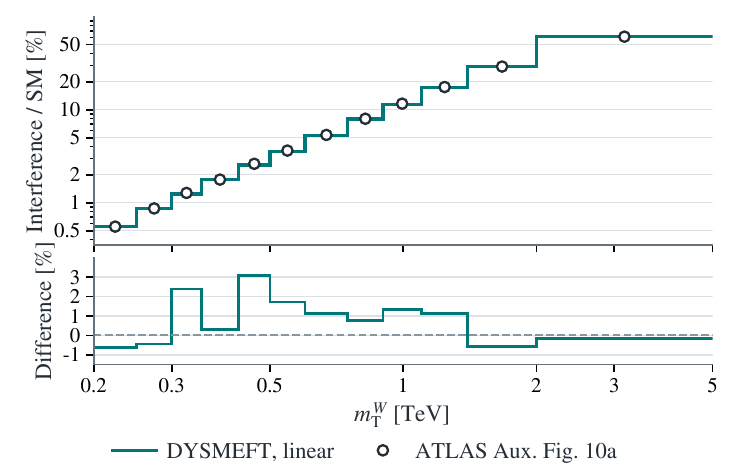}
  \caption{Fractional interference excess $\delta$ in the $13~\mathrm{TeV}$ charge-integrated electron channel at $c_{\ell q}^{(3)}=+0.005~\mathrm{TeV}^{-2}$.
  The steps show our linear LO prediction and the open circles the values from ATLAS Auxiliary Figure~10a.
  The lower panel shows $\delta_{\mathrm{ATLAS}}/\delta_{\mathrm{LO}}-1$ in percent.
  Its magnitude is below $0.6\%$ in both bins above $1.4~\mathrm{TeV}$.}
  \label{fig:atlas-lnu-run2-interference}
\end{figure}

To benchmark the full likelihood against ATLAS's own SMEFT analysis in Table~3, Auxiliary Table~1, and Auxiliary Figure~10a of Ref.~\cite{ATLAS:2025hhn}, we fit the charge-integrated electron, muon, and combined spectra for the $U(3)^5$-symmetric triplet coefficient $C_{\ell q}^{(3)[ppii]}=c_{\ell q}^{(3)}$ in the down basis, profiling all non-PDF nuisances and the 29 symmetrised CT18NNLO Hessian directions.
First, Fig.~\ref{fig:atlas-lnu-run2-interference} compares our linear EFT-to-SM excess at $c_{\ell q}^{(3)}=+0.005~\mathrm{TeV}^{-2}$ in the electron channel against ATLAS Auxiliary Figure~10a.
The fractional excess grows quadratically with $m_T$ and agrees with ATLAS within $3\%$ across the full spectrum and within $0.6\%$ in the two highest bins.
Second, our LO CT18NNLO $90\%$ PDF envelope reproduces $87$--$98\%$ of the published \textsc{DYTurbo} NNLO PDF band across $m_T$.

\begin{figure}[tbp]
  \centering
  \ATLASlnuRunII{} Validation\par\smallskip
  {\itshape CT18NNLO PDFs at $90\%$ CL\par}\smallskip
  \includegraphics{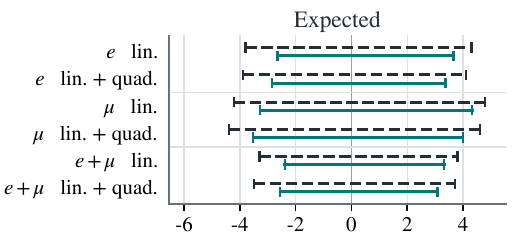}\hfill
  \includegraphics{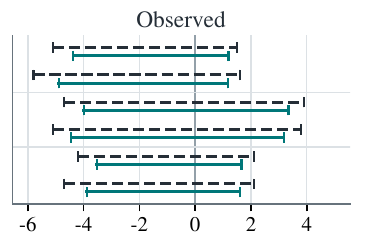}\par\smallskip
  {\itshape CT18NNLO PDFs at $68\%$ CL\par}\smallskip
  \includegraphics{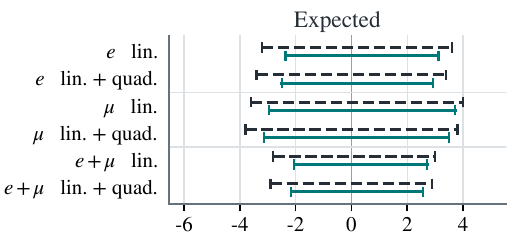}\hfill
  \includegraphics{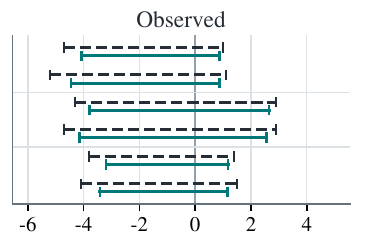}\par\smallskip
  $c_{\ell q}^{(3)}\ [10^{-3}\,\mathrm{TeV}^{-2}]$\par\smallskip
  \includegraphics{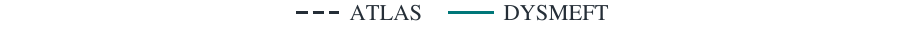}
  \caption{Expected (left) and observed (right) $95\%$ confidence intervals for the $U(3)^5$-symmetric triplet coefficient $c_{\ell q}^{(3)}$ using $140~\mathrm{fb}^{-1}$ at $13~\mathrm{TeV}$.
  Each panel compares the published ATLAS intervals with our recast in the electron, muon and combined channels for linear and linear-plus-quadratic EFT predictions.
  The two rows assign different confidence levels to the CT18NNLO PDF uncertainties.}
  \label{fig:atlas-lnu-run2-intervals}
\end{figure}

Figure~\ref{fig:atlas-lnu-run2-intervals} summarises all 24 interval comparisons against ATLAS Table~3 and Auxiliary Table~1, spanning electron, muon, and combined fits, $90\%$ and $68\%$ CL CT18NNLO PDF uncertainty conventions, linear and linear-plus-quadratic EFT truncations, and both expected and observed data.
Our reconstructed fits match every sign, channel hierarchy, linear-versus-quadratic stability, and negative observed pull, while giving $95\%$ interval widths systematically $10$--$22\%$ narrower than ATLAS.
Diagnostic checks confirm that in-situ PDF profiling reduces the effective PDF shift similarly in both fits, reproducing the scaling between the $90\%$ and $68\%$ PDF conventions.
They also indicate that the residual width gap arises from slightly larger NNLO $qg$-channel PDF variations at moderate $m_T$ together with the internal ATLAS fitter's treatment of one-sided electroweak and asymmetric CT18NNLO error members, whose individual NNLO eigenvector shapes are not published in HEPData.

%% file: analyses/CMS_lnu_Run2.tex
\subsection{\texorpdfstring{\CMSlnuRunII}{CMS lnu Run 2}}
\label{app:cms-lnu-run2}

The CMS Run~2 search for new physics in the single-lepton plus missing-transverse-momentum final state~\cite{CMS:2022krd}, based on $138~\mathrm{fb}^{-1}$ of $pp$ collisions at $\sqrt{s}=13~\mathrm{TeV}$, complements the unfolded ATLAS charged-current measurement by probing reconstructed transverse-mass tails up to $m_T=7~\mathrm{TeV}$ with exact Poisson statistics in the sparse multi-TeV regime.
Events are required to contain an isolated electron or muon recoiling against missing transverse momentum with $0.4 < p_T^\ell/p_T^{\mathrm{miss}} < 1.5$ and $\Delta\phi(\ell,\vec p_T^{\,\mathrm{miss}}) > 2.5$, together with a veto on any second lepton above $25~\mathrm{GeV}$.
In the muon channel, CMS also vetoes events with more than five jets or a $b$-tagged leading jet.
Although CMS publishes distributions in $p_T^\ell$ and $p_T^{\mathrm{miss}}$ alongside the transverse mass $m_T=\sqrt{2p_T^\ell p_T^{\mathrm{miss}}(1-\cos\Delta\phi)}$, a blind SM-Asimov comparison showed that expected $95\%$ SMEFT interval widths agree across the three observables to within $9\%$.
We therefore retain $m_T$, the observable used in the CMS statistical fit and the one least sensitive to hadronic recoil.

\begin{figure}[t]
  \centering
  \CMSlnuRunII\par\smallskip
  \includegraphics{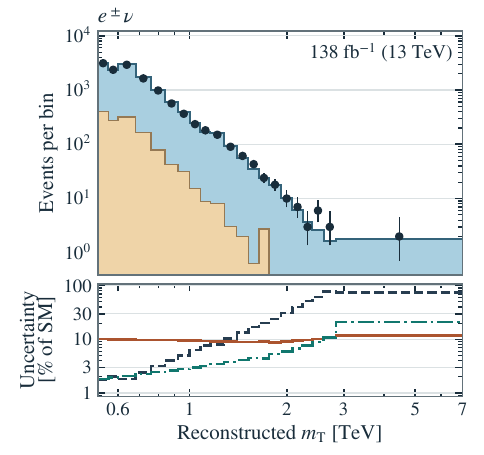}\hfill
  \includegraphics{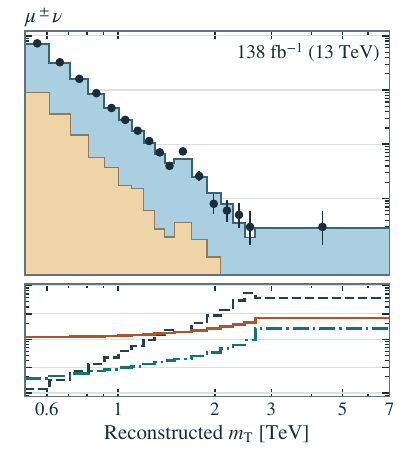}\par\smallskip
  \includegraphics{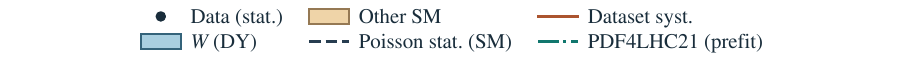}
  \caption{Reconstructed transverse-mass spectra summed over charges and Run~2 years.
  The electron selection uses 21 bins from $520~\mathrm{GeV}$ and the muon selection uses 17 bins from $513.1~\mathrm{GeV}$, both up to $7~\mathrm{TeV}$.
  The upper panels compare data with statistical errors to the nominal $W$ and remaining SM yields.
  The lower panels show the prefit Poisson, dataset-systematic and PDF4LHC21\_40 uncertainties relative to the SM yield.}
  \label{fig:cms-lnu-run2-spectrum}
\end{figure}

We take the observed counts and total SM background expectations from \href{https://www.hepdata.net/record/ins2618188?version=1}{HEPData} Tables~8 and~9, which keep electrons and muons separate while summing lepton charges and the three Run~2 data-taking years, matching Figure~4 of Ref.~\cite{CMS:2022krd}.
Starting from the first native bin edge above $500~\mathrm{GeV}$, we merge successive native bins using a fixed SM-only rule until each merged bin has relative width at least $7\%$ of its lower edge and at least $1.5$ expected SM events, grouping the remaining sparse tail up to $7~\mathrm{TeV}$ into the terminal bin.
This produces 21 electron and 17 muon bins.
The fitted spectra and prefit uncertainty budgets are shown in Fig.~\ref{fig:cms-lnu-run2-spectrum}.
Across the entire fitted range, $W$ production dominates over all non-$W$ backgrounds.
Dataset systematics stay moderate across the electron spectrum but climb steeply in the high-$m_T$ muon tail due to the curvature-dependent muon momentum scale.
Poisson statistical uncertainties dominate at high $m_T$, and prefit PDF uncertainties exceed the electron systematic band in the terminal bin.

Since HEPData Tables~8 and~9 tabulate only the summed SM background, we extract the individual $W$, top-quark, diboson, multijet, and $Z/\gamma^\ast$ components directly from the boundaries of the five stacked histograms in the vector graphics of CMS Figure~4.
Their sum reproduces the published HEPData totals within rounding in every bin.
The $W$ fraction dominates throughout, rising above $95\%$ at high $m_T$, and is the only component rescaled by $R_I$.
This component includes an unresolved $W\to\tau\nu\to\ell+3\nu$ feed-down fraction of roughly $2\%$.
Keeping that feed-down fixed at its SM yield instead of rescaling it with the observed lepton flavour alters tested SMEFT interval widths by at most $2\%$.

To evaluate $R_I$, we integrate the CKM-stripped five-flavour Born cross sections at $\mu_F=\sqrt{\hat s}$ over each reconstructed $m_T$ bin for all six light-quark pairs.
We impose the CMS pseudorapidity acceptance, $|\eta_e|<1.40$ or $1.57<|\eta_e|<2.50$ for electrons and $|\eta_\mu|<2.4$ for muons, with $p_T^\ell=p_T^\nu=m_T/2$ and $\Delta\phi=\pi$ at Born level.
We retain the separate SM, interference, and dimension-six squared terms with full bilinear two-beam PDF dependence, sum over both lepton charges and all three neutrino flavours, and form the ratio to the central Born SM rate in the same bin.
Applying this Born ratio directly to the reconstructed CMS $W$ yield assumes that hadronic recoil, selection efficiencies, and detector migration factorise.
To estimate the effect of muon momentum resolution, we smeared the curvature $q/p_T$ with a Gaussian of relative width $\sigma(q/p_T)/|q/p_T|=0.06\,p_T/\mathrm{TeV}$.
In this illustrative model, upward migration reduces the EFT contributions to $R_I$ in the last muon bin by several percent, and for this dataset alone the single-coefficient intervals for $C_{\ell q}^{(3)[2211]}$, $C_{\ell equ}^{(3)[2211]}$, and $C_{\ell edq}^{[2211]}$ widen by $2$--$4\%$.

Systematic uncertainties in the Poisson likelihood are described by 12 independent multiplicative Gaussian nuisance parameters, replacing the CMS PDF uncertainty with the shared proton Hessian.
A common $2.4\%$ luminosity uncertainty acts on all simulated yields.
For $W$ production, we interpolate the CMS higher-order electroweak and QCD uncertainty from $4\%$ at $0.2~\mathrm{TeV}$ to $19\%$ at $6~\mathrm{TeV}$, using the $W$-weighted bin mean $m_T$ as a proxy for the invariant mass.
Each lepton flavour carries an efficiency nuisance, combining published identification and trigger errors for electrons and taken as $2\%$ for muons.
Each flavour also has a momentum-scale nuisance obtained by shifting a smooth spectrum according to the barrel and endcap electron scales or the curvature-dependent muon scale.
Subleading backgrounds receive independent normalisation uncertainties of $10\%$ each for top, diboson, and $Z/\gamma^\ast$, and $50\%$ for multijets.
Finally, to close the published HEPData SM uncertainty band in each flavour, we combine the native-bin errors in quadrature, subtract the variances of the explicit sources and of the shared $W$ PDF uncertainty, fit the remaining variance as a smooth function of $m_T$, and assign one flavour-coherent residual nuisance to all processes of that channel.
Treating this residual as fully correlated across bins is a modelling assumption.

We validated the charged-current templates against \textsc{MadGraph5\_aMC@NLO} 3.5.3~\cite{Alwall:2014hca} on both quadrature nodes and generated events.
On shared nodes across all subprocesses and SM and EFT benchmarks, our templates agree to floating-point precision.
The scalar--tensor interference is odd in the cosine of the partonic scattering angle $\theta^\ast$.
At fixed longitudinal boost, reversing the sign of $\cos\theta^\ast$ can move the charged lepton across a cut on $|\eta_\ell|$, so we retain the interference in both channels.
Because of the endcap transition gap in the electron acceptance, this interference can reach up to several percent of the charge-summed SM $W$ yield in high-$m_T$ electron bins while remaining negligible in the muon channel.
Independent ungrouped parton-level LHE samples covering the full spectrum and the high-$m_T$ tail, at the SM and at a mixed EFT point, agree with our templates within Monte Carlo statistical uncertainties.

\begin{figure}[t]
  \centering
  \CMSlnuRunII{} Validation\par\smallskip
  \includegraphics[width=0.7\linewidth]{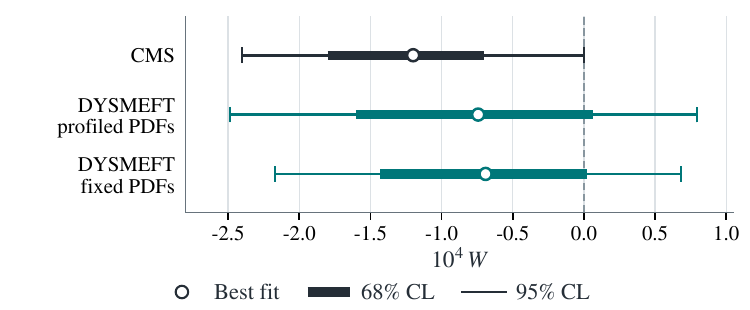}
  \caption{Observed best fits and $68\%$ and $95\%$ confidence intervals for the oblique parameter $W$ in the combined $e+\mu$ channel.
  We compare CMS~\cite{CMS:2022krd} with our reconstruction of the 2017--2018 subset ($101~\mathrm{fb}^{-1}$ at $13~\mathrm{TeV}$), first profiling the PDF4LHC21\_40 directions and then fixing them at their central values.}
  \label{fig:cms-lnu-run2-w}
\end{figure}

Against published experimental results we performed two checks.
First, in Section~7.6 of Ref.~\cite{CMS:2022krd}, CMS constrains the universal oblique parameter $W$ using only the 2017--2018 data, corresponding to $101~\mathrm{fb}^{-1}$.
We reconstruct this subset from the ordinal bin labels of HEPData Table~26, which are exact for muons and inferred to within $\pm10~\mathrm{GeV}$ for electrons.
We apply the all-year background composition and the CMS $1\%$ uncertainty for neglected neutral-current effects, and map the energy-growing term of CMS Eq.~(6) to $C_{\ell q}^{(3)[ppii]}=-g^2 W/(4m_W^2)$ in the down basis with dimension-six squares included.
As shown in Fig.~\ref{fig:cms-lnu-run2-w}, profiling the 12 non-PDF nuisances and PDF4LHC21\_40 gives a lower $95\%$ endpoint close to CMS, while our interval is wider and centred closer to the SM across all tested electron bin alignments, even when the PDFs are held fixed.

\begin{figure}[t]
  \centering
  \CMSlnuRunII{} Validation\par\smallskip
  \includegraphics[width=0.9\linewidth]{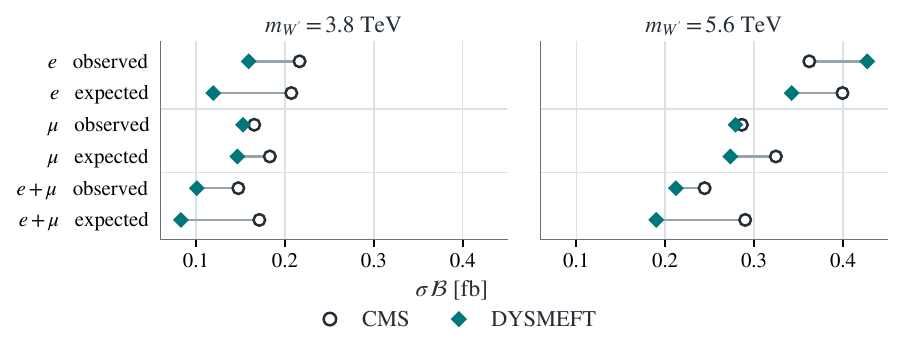}
  \caption{Observed and expected $95\%$ Bayesian upper limits on $\sigma(pp\to W')\,\mathcal{B}(W'\to\ell\nu)$ for a sequential-SM $W'$ at masses of $3.8$ and $5.6~\mathrm{TeV}$.
  The points compare CMS~\cite{CMS:2022krd} with our recast of the published signal histograms in the full $138~\mathrm{fb}^{-1}$ sample at $13~\mathrm{TeV}$.
  The expected recast limits use SM-Asimov data.}
  \label{fig:cms-lnu-run2-wprime}
\end{figure}

Second, we tested our full $138~\mathrm{fb}^{-1}$ likelihood on sequential-SM $W'$ bosons by injecting the published reconstructed $W'$ signal histograms from HEPData Tables~8--13 with luminosity, efficiency, and signal-specific lepton-scale nuisances, integrating the profiled likelihood over a nonnegative signal strength with a uniform prior.
Figure~\ref{fig:cms-lnu-run2-wprime} compares our observed and SM-Asimov expected $95\%$ upper bounds on $\sigma\times\mathcal{B}(W'\to\ell\nu)$ with the published CMS limits at $m_{W'}=3.8$ and $5.6~\mathrm{TeV}$.
Across all individual and combined cases, our expected limits are $14$--$51\%$ stronger than those of CMS.
Even a single count above $3~\mathrm{TeV}$, using the yields in Table~1 of Ref.~\cite{CMS:2022krd} with the background held fixed, gives observed upper limits $12$--$42\%$ below the published CMS limits across the two lepton channels.
The reconstructed $W'$ signal histograms already include detector resolution, so the muon smearing omitted from the Born ratio $R_I$ cannot explain this discrepancy.
The published information is insufficient to identify its origin.

%% file: analyses/ATLAS_tautau_Run2.tex
\subsection{\texorpdfstring{\ATLAStautauRunII}{ATLAS tautau Run 2}}
\label{app:atlas-tautau-run2}

High-mass $\tau^-\tau^+$ production extends neutral-current SMEFT constraints to the third lepton generation, probing $\tau$-specific semileptonic operators and tests of lepton-flavour universality.
Experimentally, hadronic $\tau$ decays carry away unobserved neutrinos, so the invariant mass of the pair is reconstructed from the visible decay products alone, $m_{\mathrm{vis}}=\sqrt{(p_{\mathrm{vis}}^{\tau^-}+p_{\mathrm{vis}}^{\tau^+})^2}$.
Since the fraction of the parent $\tau$ energy transferred to the visible hadrons depends strongly on the $\tau$ helicity, left- and right-handed vector currents, as well as scalar and tensor interactions, experience different fiducial acceptances and $m_{\mathrm{vis}}$ distributions even at the same partonic centre-of-mass energy.
Reproducing this channel faithfully therefore requires parton-showered Monte Carlo templates with polarised $\tau$ decays rather than parton-level quadrature.

\begin{figure}[t]
  \centering
  \ATLAStautauRunII\par\smallskip
  \includegraphics[width=0.9\linewidth]{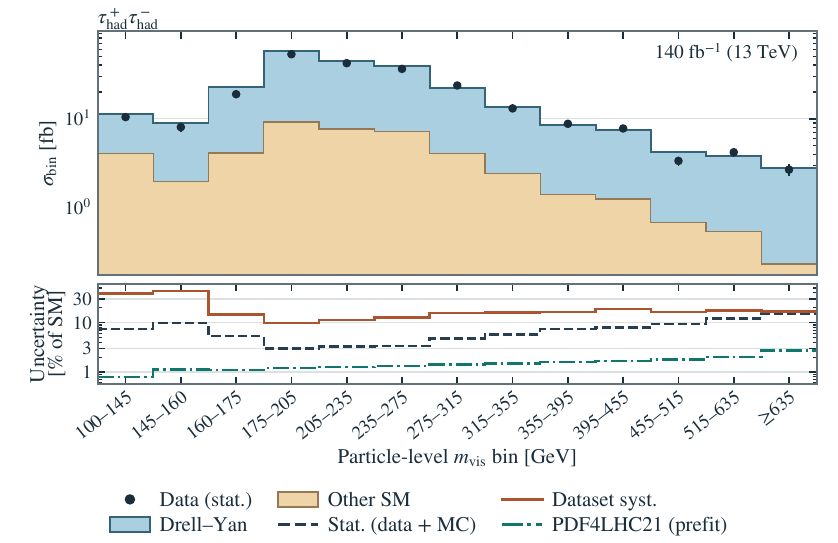}
  \caption{Unfolded particle-level $\tau_{\mathrm{had}}^+\tau_{\mathrm{had}}^-$ visible-mass spectrum in 13 bins.
  The bins are drawn at equal width and the last includes all events with $m_{\mathrm{vis}}\ge635~\mathrm{GeV}$.
  The upper panel compares data with statistical errors to the nominal MEPS@NLO prediction for Drell--Yan and other prompt processes.
  The lower panel shows the prefit statistical (data and MC), dataset-systematic and PDF4LHC21\_40 uncertainties relative to the SM cross section.}
  \label{fig:atlas-tautau-run2-spectrum}
\end{figure}

We incorporate the unfolded particle-level $\tau_{\mathrm{had}}\tau_{\mathrm{had}}$ cross-section measurement performed by ATLAS in $140~\mathrm{fb}^{-1}$ of $13~\mathrm{TeV}$ $pp$ collisions~\cite{ATLAS:2025oiy}, retaining the jet-inclusive visible-mass spectrum.
The fiducial selection requires exactly two oppositely charged prompt hadronic $\tau$ candidates with visible $p_T>20~\mathrm{GeV}$ and $|\eta|<2.47$ excluding $1.37<|\eta|<1.52$, with leading and subleading thresholds of $p_T>90$ and $60~\mathrm{GeV}$.
The spectrum spans 13 bins starting at $100~\mathrm{GeV}$, where we integrate the published differential cross sections over the 12 finite intervals and retain the reported cross-section integral for the overflow bin above $635~\mathrm{GeV}$.
Figure~\ref{fig:atlas-tautau-run2-spectrum} displays the unfolded cross sections and prefit relative uncertainties.
The spectrum peaks near $200~\mathrm{GeV}$ because of the $p_T$ thresholds, and the Drell--Yan fraction rises steadily into the overflow bin.
Dataset systematic uncertainties are largest in the first two bins and are comparable to or larger than the statistical uncertainties across the spectrum.
Prefit PDF uncertainties remain small because the overflow bin begins at $m_{\mathrm{vis}}=635~\mathrm{GeV}$ and therefore probes moderate partonic momentum fractions.

ATLAS subtracts jets misidentified as hadronic $\tau$ leptons prior to unfolding, so the measured fiducial cross section comprises all prompt $\tau_{\mathrm{had}}\tau_{\mathrm{had}}$ production mechanisms.
We take the total SM expectation from the MEPS@NLO column of \href{https://www.hepdata.net/record/ins2905252?version=2}{HEPData} Table~1, and extract the absolute \textsc{Sherpa} 2.2.11 Drell--Yan prediction from the vector graphics of Figure~6 of Ref.~\cite{ATLAS:2025oiy}.
The two total curves plotted in Figure~6 exceed their tabulated HEPData values by a common additive offset of a few percent.
Taking the absolute Drell--Yan curve directly avoids propagating that plotting offset into $M_I^{\mathrm{DY}}$.
The difference between the Table~1 total and the Drell--Yan curve defines $M_I^{\mathrm{other}}$, consisting mainly of top-quark production with smaller diboson and Higgs contributions.
Only the Drell--Yan component is multiplied by $R_I$.

Default helicity-summed event generation can introduce percent-level biases in generator helicity labels.
To avoid relying on those labels, we produce five-flavour $q\bar q\to\tau^-\tau^+$ hard events with \textsc{MadGraph5\_aMC@NLO} 3.5.3~\cite{Alwall:2014hca} and shower, hadronise, and decay every event four times in \textsc{Pythia} 8.312~\cite{Bierlich:2022pfr}, once for each of the four $(\tau^-,\tau^+)$ helicity configurations.
Each decayed configuration is weighted analytically by the corresponding tree-level squared helicity amplitude and by the product of the two beam PDFs at $\mu_F=m_{\tau\tau}$.
To remove backward-angle unweighting losses in the generated sample, we normalise the helicity-summed generation density to the exact analytic Born cross section in strata of $m_{\tau\tau}$, quark channel, partonic scattering angle, and absolute pair rapidity.
Each event passing the fiducial selection then contributes a quadratic polynomial in the mass-basis $\tau$-sector contact coordinates, keeping left- and right-handed chiral combinations separate because their visible acceptances differ, with numerator and reference denominator of $R_I$ sharing identical phase-space points.
This construction neglects transverse $\tau$-pair spin correlations and assumes that both higher-order corrections to the ATLAS Drell--Yan prediction and the experimental unfolding remain valid for EFT-deformed spectra.

\begin{figure}[t]
  \centering
  \ATLAStautauRunII{} Validation\par\smallskip
  \includegraphics[width=0.8\linewidth]{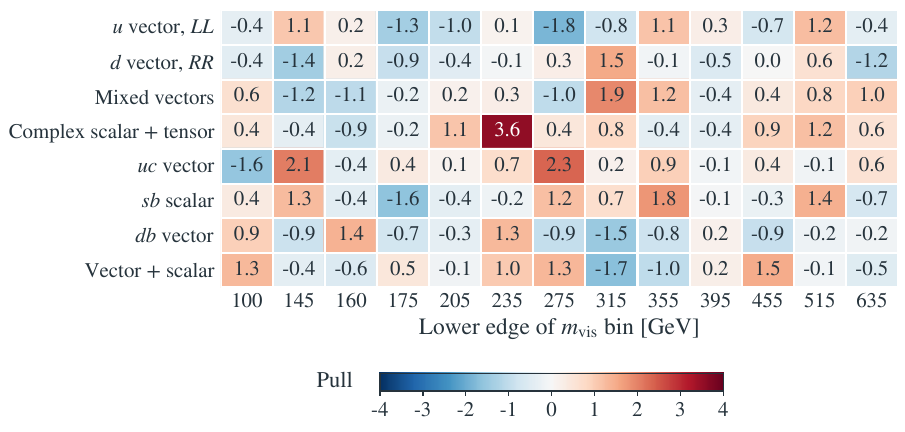}
  \caption{Closure of the fiducial templates against direct event generation at eight EFT points at $13~\mathrm{TeV}$ for central PDF4LHC21\_40.
  Each cell gives $(\sigma_{\mathrm{template}}-\sigma_{\mathrm{direct}})/\delta_{\mathrm{MC}}$, with the two Monte Carlo errors added in quadrature.
  Columns give the lower edge of each visible-mass bin, including the overflow bin starting at $635~\mathrm{GeV}$.
  The squared pulls sum to $97.9$ across 104 cells.
  The eight template predictions share events.}
  \label{fig:atlas-tautau-run2-closure}
\end{figure}

Following ATLAS's own construction of the goodness-of-fit statistic, we fit the 13 bin-integrated cross sections with a multivariate Gaussian likelihood.
Its diagonal covariance sums the experimental statistical variances from HEPData Table~3 and the Monte Carlo statistical variance of the nominal SM prediction.
Systematic uncertainties are introduced through 55 independent Gaussian nuisance parameters.
Fifty-three of these correspond to the individual experimental systematic sources listed in HEPData Table~1, implemented as additive cross-section shifts correlated across all 13 bins, see Eq.~\eqref{eq:gaussian-mu}.
Since HEPData lists unsigned magnitudes, we assign a common sign across bins for each source.
This can overestimate bin-to-bin correlations for shape uncertainties that migrate events between bins, but the sum of squared shifts reproduces the diagonal of the systematic covariance in Table~4 accurately while preserving the multi-source structure used by ATLAS.
One coherent MEPS@NLO scale nuisance, taken as the average magnitude of the up and down shifts, and the $0.83\%$ luminosity uncertainty complete the 55 coordinates, while the shared proton Hessian supplies the Drell--Yan PDF dependence.

On a test sample, our fiducial selector reproduces the official ATLAS \textsc{Rivet} routine bin by bin, differing from the fiducial wording in the paper in only $0.5\%$ of events.
After stratum normalisation, the weighted template sample reproduces the analytic Born SM cross section within Monte Carlo uncertainty.
Comparing our fixed-helicity decay weighting against an exact spin-density-matrix calculation for unshowered $\tau\to\pi\nu$ decays shows that neglecting transverse spin correlations shifts the SM and EFT fiducial rates by less than $1\%$.
Direct event-by-event LHAPDF evaluations match the packed bilinear PDF contraction to floating-point precision, and a jackknife check shows that template Monte Carlo statistics have a negligible effect on the fitted $95\%$ interval widths.
Figure~\ref{fig:atlas-tautau-run2-closure} shows the bin-by-bin pull matrix comparing our reweighted templates against eight independently generated and showered EFT samples spanning chiral vectors, complex scalar--tensor combinations, and quark-flavour-changing interactions.
The pulls scatter cleanly without systematic drift across mass or operator type, consistent with Monte Carlo errors alone.
Additional vector samples decayed using explicit helicity sampling in \textsc{MadGraph5\_aMC@NLO} show the same level of closure.

\begin{figure}[t]
  \centering
  \ATLAStautauRunII{} Validation\par\smallskip
  \includegraphics{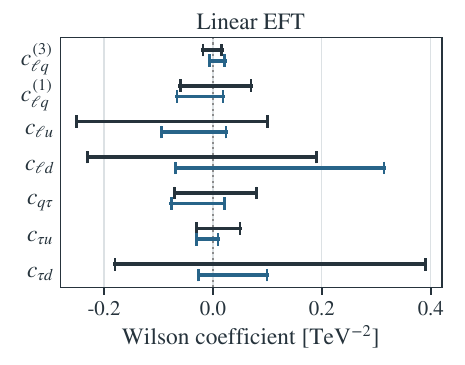} \hfill
  \includegraphics{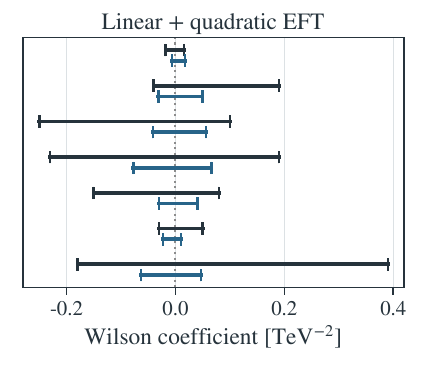}\par\smallskip
  \includegraphics[width=0.8\linewidth]{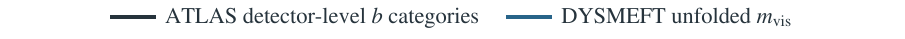}
  \caption{Observed $68\%$ confidence intervals for seven $\tau$-sector Wilson coefficients, varied one at a time with equal values for the first two quark generations in the down basis, using $140~\mathrm{fb}^{-1}$ at $13~\mathrm{TeV}$.
  The ATLAS fit uses detector-level $b$-jet categories~\cite{ATLAS:2025oiy} and our fit uses the 13 unfolded $m_{\mathrm{vis}}$ bins.
  The panels show the linear and linear-plus-quadratic EFT predictions.}
  \label{fig:atlas-tautau-run2-intervals}
\end{figure}

On the experimental side, substituting ATLAS's published MEPS@NLO PDF error into our 13-bin Gaussian model reproduces the collaboration's published SM goodness of fit ($p=0.78$).
Profiling our PDF4LHC21\_40 Hessian gives essentially the same $\chi^2$.
Finally, we compared against the $68\%$ EFT intervals published in Table~3 of Ref.~\cite{ATLAS:2025oiy}, where ATLAS performs a detector-level fit across three $b$-jet multiplicity categories with floating Drell--Yan and top-quark normalisations.
Turning on one real coefficient at a time, set equal across the first two diagonal quark generations in the down basis, and profiling PDF4LHC21\_40 and all 55 nuisances at $\Delta\chi^2=1$ yields the comparison in Fig.~\ref{fig:atlas-tautau-run2-intervals}.
Across all seven operators and both linear and linear-plus-quadratic truncations, our unfolded inclusive intervals are narrower than ATLAS's published bounds by factors of $1.1$--$5.2$.
In addition, the published ATLAS widths span an unexpectedly large factor of about $17$ across the seven chiral vector operators, and five of the seven intervals print identical $68\%$ endpoints in the linear and quadratic fits.
While the two fits rely on different observables and background normalisations, the origin of this large operator-to-operator hierarchy in Table~3 remains open.

%% file: analyses/CMS_taunu_Run2.tex
\subsection{\texorpdfstring{\CMStaunuRunII}{CMS taunu Run 2}}
\label{app:cms-taunu-run2}

The CMS Run~2 search for a hadronically decaying $\tau$ lepton ($\tau_h$) recoiling against missing transverse momentum~\cite{CMS:2022ncp}, based on $138~\mathrm{fb}^{-1}$ of $13~\mathrm{TeV}$ $pp$ data, completes our third-generation dataset by constraining high-$m_T$ charged-current $\tau\nu$ production.
In a global SMEFT fit it provides the leading high-energy reach on third-generation $SU(2)_L$-triplet ($O_{\ell q}^{(3)}$), scalar ($O_{\ell edq},O_{\ell equ}^{(1)}$), and tensor ($O_{\ell equ}^{(3)}$) operators, including $bc\to\tau\nu$ contact interactions relevant to semileptonic $B$-meson decays~\cite{Greljo:2018tzh}, together with $\tau$-coupled lepton-flavour-violating interactions summed incoherently over the unobserved neutrino flavours.
Just as in $\tau^-\tau^+$, the $\tau$ chirality plays a major role in the experimental acceptance: in the massless limit, SM and dimension-six vector currents produce left-handed $\tau^-$ leptons whose decays yield a softer visible $\tau_h$ and harder neutrino, whereas scalar and tensor currents produce right-handed $\tau^-$ leptons with a significantly harder visible $\tau_h$ momentum spectrum, raising their efficiency under the tight $p_T(\tau_h)$ and transverse-balance selections.

\begin{figure}[tbp]
  \centering
  \CMStaunuRunII\par\smallskip
  \includegraphics{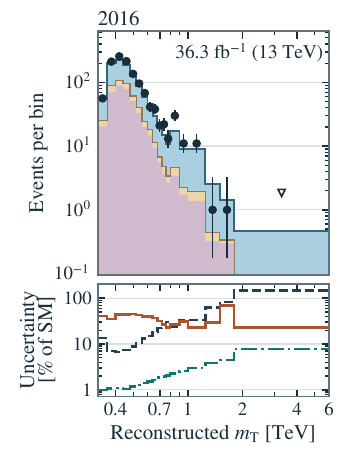}\hfill
  \includegraphics{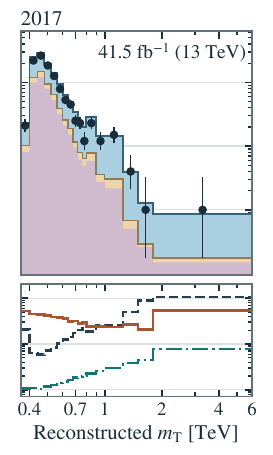}\hfill
  \includegraphics{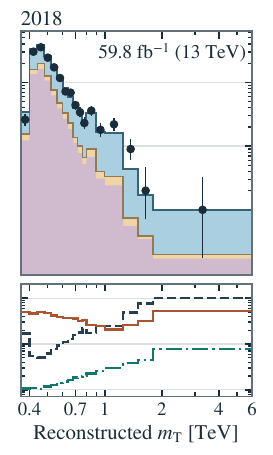}\par\smallskip
  \includegraphics{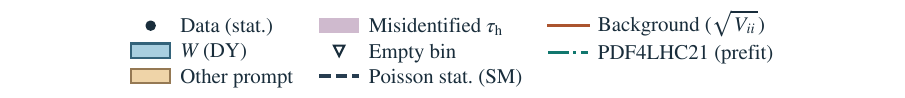}
  \caption{Reconstructed $\tau_h+p_T^{\mathrm{miss}}$ transverse-mass spectra by year.
  The 2016 selection has 18 bins starting at $320~\mathrm{GeV}$, and the 2017 and 2018 selections each have 17 bins from $360~\mathrm{GeV}$.
  The stack separates $W\to\tau\nu$, other prompt backgrounds and jets misidentified as $\tau_h$.
  Points carry statistical errors.
  The open triangle gives the upper endpoint of the central $68.27\%$ Poisson interval in the empty 2016 bin.
  The lower panels show prefit Poisson, background covariance and PDF4LHC21\_40 uncertainties relative to the SM yield.}
  \label{fig:cms-taunu-run2-spectrum}
\end{figure}

CMS selects jet-inclusive, charge-summed events with $|\eta(\tau_h)|<2.1$, $p_T^{\mathrm{miss}}>200~\mathrm{GeV}$, transverse balance $0.7 < p_T(\tau_h)/p_T^{\mathrm{miss}} < 1.3$, azimuthal separation $\Delta\phi(\tau_h,\vec p_T^{\,\mathrm{miss}}) > 2.4$, and a veto on additional loosely identified electrons and muons.
Since the trigger and offline $p_T(\tau_h)$ threshold was tightened from $130~\mathrm{GeV}$ in 2016 to $190~\mathrm{GeV}$ in 2017 and 2018, we keep the three data-taking years separate, exactly following the CMS simplified likelihood in \href{https://www.hepdata.net/record/ins2626189?version=1}{HEPData} Tables~13 and~14.
The observable is the reconstructed transverse mass $m_T=\sqrt{2p_T(\tau_h)p_T^{\mathrm{miss}}(1-\cos\Delta\phi)}$, binned from $320~\mathrm{GeV}$ to $6~\mathrm{TeV}$ in 2016 and from $360~\mathrm{GeV}$ to $6~\mathrm{TeV}$ in 2017 and 2018.
This gives 52 Poisson bins in total, including one empty high-$m_T$ bin in 2016.
Figure~\ref{fig:cms-taunu-run2-spectrum} displays the three yearly spectra and their prefit relative uncertainties.
Misidentified-$\tau_h$ jets account for a large fraction of the background at low $m_T$ before giving way to $W\to\tau\nu$ above $1~\mathrm{TeV}$.
The background covariance uncertainty dominates below $1~\mathrm{TeV}$, Poisson statistical errors dominate the high-$m_T$ tail, and prefit PDF uncertainties remain comparatively small throughout.

HEPData Table~13 provides the observed counts and total SM background per year, whereas the process breakdown into $W\to\tau\nu$, misidentified-$\tau_h$ jets, neutral-current Drell--Yan, top-quark, and diboson production is published only for the three-year sum in Table~1 and Figure~4 of Ref.~\cite{CMS:2022ncp}.
We apply those binwise process fractions to each year's total expectation.
Summing the resulting per-year yields reproduces the tabulated three-year data exactly and the total SM background within $1\%$.
Only the $W\to\tau\nu$ component, which grows to dominate the expectation above $1~\mathrm{TeV}$, receives the rescaling factor $R_I$.
Correlated systematic uncertainties are modelled with 52 independent Gaussian nuisance parameters mapped through the $52\times52$ covariance submatrix of HEPData Table~14 into multiplicative log-normal variations of the total bin expectations, taking the published per-year yields as medians.
This covariance retains the small cross-year correlations together with both the $100\%$ normalisation uncertainty on misidentified-$\tau_h$ jets and simulated-background PDF uncertainties.
Since Table~14 does not resolve individual processes, an EFT shift in the $W$ yield inherits the fractional uncertainty of the full background, and some $W$ PDF uncertainty remains alongside the shared Hessian.
Testing alternative process-resolved decompositions of the covariance shifts profiled $95\%$ interval widths by up to $7\%$ across representative $\tau$-sector coefficients.

To capture polarised $\tau_h$ decay kinematics and initial-state QCD recoil, we generate $q\bar q'\to\tau\nu$ template events in \textsc{MadGraph5\_aMC@NLO} 3.5.3~\cite{Alwall:2014hca} showered and decayed with \textsc{Pythia} 8.312~\cite{Bierlich:2022pfr}.
Because mixed-structure samples can suffer percent-level helicity mislabelling in the generator, we build dedicated single-structure contact samples covering all six initial quark pairs, the two $\tau$ helicity classes (left-handed $\tau^-$ for SM/vector and right-handed $\tau^-$ for scalar/tensor), and overlapping $m_{\tau\nu}$ windows.
Normalising the generated events to the exact analytic LO spectrum in strata of $\tau$ charge and $m_{\tau\nu}$ removes a small low-mass unweighting deficit.
Each event is then reweighted by the exact Born angular and energy polynomial, including scalar--tensor interference, and by the two beam PDFs at $\mu_F=m_{\tau\nu}$, and filtered through each year's particle-level cuts on the visible $\tau_h$ and total neutrino transverse momentum, omitting detector smearing and additional-object vetoes.
In the collinear Born limit, the $p_T^{\mathrm{miss}}>200~\mathrm{GeV}$ cut enforces $m_T>400~\mathrm{GeV}$, so bins below $400~\mathrm{GeV}$ are populated only through shower recoil and detector migration.
Switching off the EFT deformation in the two 2016 bins below $400~\mathrm{GeV}$ shifts the $95\%$ interval width for $C_{\ell q}^{(3)[3311]}$ by $2.6\%$ and other tested widths by less than $0.5\%$.

At parton level, the templates agree with integrated \textsc{MadGraph5\_aMC@NLO} cross sections, and above $m_T=400~\mathrm{GeV}$ an independent Born quadrature convolved with the helicity-dependent $\tau_h$ momentum-fraction spectrum reproduces the unshowered templates within $2\%$.
Event-level LHAPDF contractions match the packed PDF polynomials to floating-point precision.
Against independently generated and showered EFT samples, decayed with amplitude-sampled $\tau$ helicities and the same analytic stratum normalisation, our templates close within Monte Carlo statistical uncertainties across all bins.
Jackknife and half-sample checks confirm that template Monte Carlo statistics shift any observed interval endpoint by less than $1\%$ of its width.

\begin{figure}[t]
  \centering
  \CMStaunuRunII{} Validation\par\smallskip
  \includegraphics[width=0.7\linewidth]{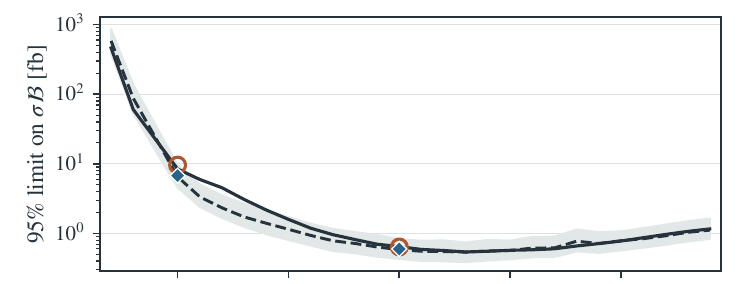}\par\nointerlineskip
  \includegraphics[width=0.7\linewidth]{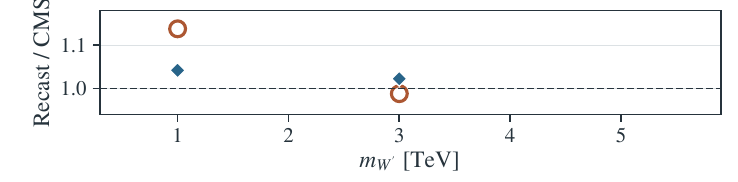}\par\smallskip
  \includegraphics[width=0.8\linewidth]{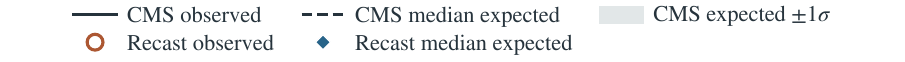}
  \caption{Bayesian $95\%$ upper limits on $\sigma(pp\to W')\,\mathcal{B}(W'\to\tau\nu)$ for a sequential-SM $W'$ using $138~\mathrm{fb}^{-1}$ at $13~\mathrm{TeV}$.
  The curves and band give the observed limit, median expected limit and central $68\%$ expected range from CMS HEPData Table~2.
  Our 52-bin recast uses the published CMS 2017 cutflow efficiencies at $m_{W'}=1$ and $3~\mathrm{TeV}$.
  The lower panel shows each recast limit divided by the corresponding CMS limit.}
  \label{fig:cms-taunu-run2-wprime}
\end{figure}

To validate our per-year binning, $m_T$ shapes, and statistical treatment on an experimental benchmark free of EFT-convention ambiguities, we computed Bayesian $95\%$ upper bounds on sequential-SM $\sigma(pp\to W')\,\mathcal{B}(W'\to\tau\nu)$ at $m_{W'}=1$ and $3~\mathrm{TeV}$, the two masses where CMS publishes a 2017 cutflow efficiency in HEPData Table~15, which we scale across years by our particle-level acceptance.
Marginalising the 52 background nuisances with a uniform prior on the nonnegative signal cross section yields the comparison in Fig.~\ref{fig:cms-taunu-run2-wprime}.
Our median expected limits agree with CMS within $4\%$ at $1~\mathrm{TeV}$ and $2\%$ at $3~\mathrm{TeV}$, and the observed limits show a similar level of agreement.

\begin{figure}[t]
  \centering
  \CMStaunuRunII{} Validation\par\smallskip
  \includegraphics[width=0.9\linewidth]{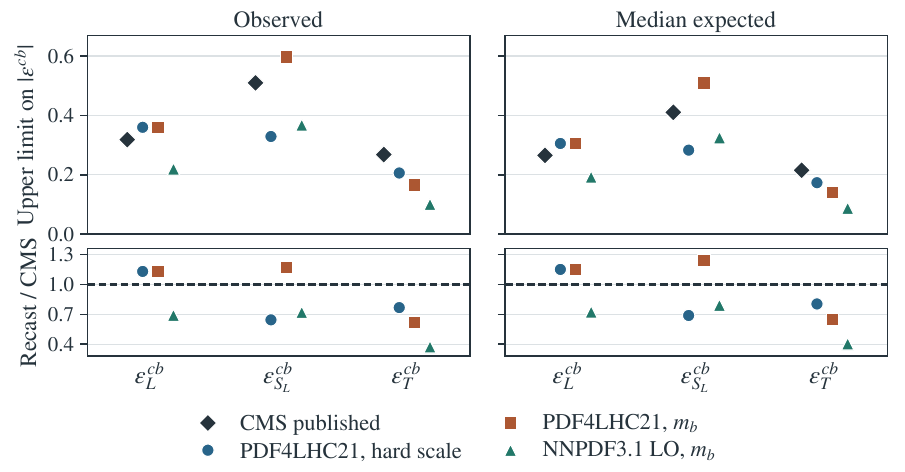}
  \caption{Observed and median expected $95\%$ Bayesian upper limits on the individual $cb\tau\nu$ couplings $|\epsilon_L^{cb}|$, $|\epsilon_{S_L}^{cb}|$ and $|\epsilon_T^{cb}|$ using $138~\mathrm{fb}^{-1}$ at $13~\mathrm{TeV}$.
  CMS leaves the coefficient scale unspecified.
  Our recast uses PDF4LHC21\_40 at the hard scale, or defines the coefficients at $\mu=m_b$ and evolves them with three-loop QCD using either PDF4LHC21\_40 or the NNPDF3.1 LO signal PDF ($\alpha_s(m_Z)=0.130$).
  The lower panels show each recast limit divided by the published CMS limit.}
  \label{fig:cms-taunu-run2-contact}
\end{figure}

Finally, we examined the Bayesian $95\%$ upper limits published by CMS in HEPData Tables~11--12 on individual $cb\tau\nu$ contact couplings $\epsilon_L$, $\epsilon_{S_L}$, and $\epsilon_T$ defined in the low-energy basis of Ref.~\cite{Greljo:2018tzh}.
Since those charged currents are the Hermitian conjugates of Eq.~\eqref{eq:cc-lagrangian}, the matching for $(p,r,i,j)=(\tau,\tau,b,c)$ reads
\begin{equation}
  (\varepsilon_V,\,\varepsilon_{S_R},\,\varepsilon_T)
  = -\frac{2V_{cb}^\ast}{v^2}\,(\epsilon_L^\ast,\,\epsilon_{S_L}^\ast,\,\epsilon_T^\ast) .
\end{equation}
We use a flat prior in $|\epsilon_i|^2$, fixed central PDFs, and importance-sampled marginalisation over the 52 background nuisances, taking expected limits as medians of background-only pseudo-experiments.
Table~\ref{tab:cms-taunu-eft} and Fig.~\ref{fig:cms-taunu-run2-contact} compare the CMS bounds against our recast under three signal prescriptions.
Evaluating constant couplings at the hard scale with PDF4LHC21\_40 yields a vector limit slightly weaker than CMS, while the scalar and tensor limits are noticeably stronger.
Two physics effects account for much of this behaviour.
First, although CMS leaves the renormalisation scale of $\epsilon_i$ unspecified, Ref.~\cite{Greljo:2018tzh} quotes its bounds at $\mu=m_b$.
Evolving $\epsilon_{S_L}(m_b)$ and $\epsilon_T(m_b)$ event by event to $\mu=m_{\tau\nu}$ at three-loop QCD~\cite{Gonzalez-Alonso:2017iyc} moves our scalar limit above CMS in line with the vector offset and brings the scalar-to-vector ratio close to the CMS value.
This running is applied only to this benchmark, since all DYSMEFT fits quote Wilson coefficients directly at the high-energy scale.
Second, the heavy-flavour $cb$ luminosity is sensitive to the signal PDF.
Reweighting the $cb$ signal to the leading-order NNPDF3.1 set with $\alpha_s(m_Z)=0.130$, tied to the CMS CP2 generator tune, substantially boosts the $cb$ yield at fixed reference $W$ background, reproduces the published CMS tensor tail shape above $800~\mathrm{GeV}$, and brings our 2016-only $\mu=m_b$ limits close to the independent $35.9~\mathrm{fb}^{-1}$ recast in Ref.~\cite{Greljo:2018tzh}.
What remains unresolved, because the CMS generator model and EFT signal efficiencies are unpublished, is an overall signal-rate offset relative to the LO PDF prediction together with the relative tensor normalisation.
At $\mu=m_b$, the ratio $|\epsilon_T/\epsilon_L|$ is $0.46$ in our recast and $0.48$ in Ref.~\cite{Greljo:2018tzh}, versus $0.84$ in CMS, which would be consistent with a factor-of-two convention difference in the CMS tensor coefficient.

\begin{table}[t]
  \centering
  \begin{tabular}{lccc}
  \toprule
  Coupling & CMS & Recast, hard scale & Recast, $\mu=m_b$\\
  \midrule
  $|\epsilon_L|$     & $0.318\ (0.265)$ & $0.360\ (0.306)$ & $0.360\ (0.306)$\\
  $|\epsilon_{S_L}|$ & $0.510\ (0.411)$ & $0.329\ (0.283)$ & $0.597\ (0.509)$\\
  $|\epsilon_T|$     & $0.268\ (0.215)$ & $0.206\ (0.173)$ & $0.166\ (0.140)$\\
  \bottomrule
  \end{tabular}
  \caption{CMS $\tau\nu$ observed (median expected) $95\%$ CL upper limits on individual $cb\tau\nu$ couplings from HEPData Tables~11--12, compared with our Bayesian recast using the central PDF4LHC21\_40 prediction under a fixed hard-scale assignment and at $\mu=m_b$ after three-loop QCD evolution.}
  \label{tab:cms-taunu-eft}
\end{table}